\PassOptionsToPackage{unicode}{hyperref}
\PassOptionsToPackage{hyphens}{url}
\PassOptionsToPackage{dvipsnames,svgnames,x11names}{xcolor}

\documentclass[12pt,letterpaper,oneside]{article}

\usepackage{amsmath,amssymb}
\usepackage{iftex}
\usepackage[T1]{fontenc}
\usepackage{textcomp}
\usepackage{lmodern}

\usepackage[normalem]{ulem}

\IfFileExists{upquote.sty}{\usepackage{upquote}}{}

\IfFileExists{microtype.sty}{%
  \usepackage[]{microtype}
  \UseMicrotypeSet[protrusion]{basicmath}
}{}

\makeatletter
\@ifundefined{KOMAClassName}{%
  \IfFileExists{parskip.sty}{%
    \usepackage{parskip}
  }{%
    \setlength{\parindent}{0pt}
    \setlength{\parskip}{6pt plus 2pt minus 1pt}
  }
}{%
  \KOMAoptions{parskip=half}
}
\makeatother

\usepackage{xcolor}

\makeatletter

\ifx\paragraph\undefined\else
  \let\oldparagraph\paragraph
  \renewcommand{\paragraph}{%
    \@ifstar
      \xxxParagraphStar
      \xxxParagraphNoStar
  }
  \newcommand{\xxxParagraphStar}[1]{%
    \oldparagraph*{#1}\mbox{}%
  }
  \newcommand{\xxxParagraphNoStar}[1]{%
    \oldparagraph{#1}\mbox{}%
  }
\fi

\ifx\subparagraph\undefined\else
  \let\oldsubparagraph\subparagraph
  \renewcommand{\subparagraph}{%
    \@ifstar
      \xxxSubParagraphStar
      \xxxSubParagraphNoStar
  }
  \newcommand{\xxxSubParagraphStar}[1]{%
    \oldsubparagraph*{#1}\mbox{}%
  }
  \newcommand{\xxxSubParagraphNoStar}[1]{%
    \oldsubparagraph{#1}\mbox{}%
  }
\fi

\makeatother

\usepackage{longtable,booktabs,array}
\usepackage{calc}
\usepackage{etoolbox}

\makeatletter
\patchcmd\longtable{\par}
  {\if@noskipsec\mbox{}\fi\par}{}{}
\makeatother

\IfFileExists{footnotehyper.sty}
  {\usepackage{footnotehyper}}
  {\usepackage{footnote}}

\makesavenoteenv{longtable}

\usepackage{graphicx}

\makeatletter
\def\maxwidth{%
  \ifdim\Gin@nat@width>\linewidth
    \linewidth
  \else
    \Gin@nat@width
  \fi}
\def\maxheight{%
  \ifdim\Gin@nat@height>\textheight
    \textheight
  \else
    \Gin@nat@height
  \fi}
\makeatother

\setkeys{Gin}{width=\maxwidth,height=\maxheight,keepaspectratio}

\makeatletter
\def\fps@figure{htbp}
\makeatother

\makeatletter

\@ifpackageloaded{caption}{}{\usepackage{caption}}

\AtBeginDocument{%
  \ifdefined\contentsname
    \renewcommand*{\contentsname}{Table of contents}
  \else
    \newcommand*\contentsname{Table of contents}
  \fi

  \ifdefined\listfigurename
    \renewcommand*{\listfigurename}{List of Figures}
  \else
    \newcommand*\listfigurename{List of Figures}
  \fi

  \ifdefined\listtablename
    \renewcommand*{\listtablename}{List of Tables}
  \else
    \newcommand*\listtablename{List of Tables}
  \fi

  \ifdefined\figurename
    \renewcommand*{\figurename}{Figure}
  \else
    \newcommand*\figurename{Figure}
  \fi

  \ifdefined\tablename
    \renewcommand*{\tablename}{Table}
  \else
    \newcommand*\tablename{Table}
  \fi
}

\@ifpackageloaded{float}{}{\usepackage{float}}

\floatstyle{ruled}

\@ifundefined{c@chapter}
  {\newfloat{codelisting}{h}{lop}}
  {\newfloat{codelisting}{h}{lop}[chapter]}

\floatname{codelisting}{Listing}

\makeatother

\makeatletter
\@ifpackageloaded{caption}{}{\usepackage{caption}}
\@ifpackageloaded{subcaption}{}{\usepackage{subcaption}}
\makeatother

\ifLuaTeX
  \usepackage{selnolig}
\fi

\usepackage{amsthm,amsfonts,mathrsfs,bm,mathabx}

\usepackage{epsfig,multirow,makecell}
\usepackage{lscape,placeins}

\usepackage{algorithm}

\usepackage{enumerate,authblk,setspace}
\usepackage{verbatim,comment}

\usepackage[]{natbib}
\setcitestyle{authoryear,round,aysep={},citesep={;}}

\usepackage{bookmark}

\IfFileExists{xurl.sty}{\usepackage{xurl}}{}

\hypersetup{
  colorlinks=true,
  linkcolor={blue},
  filecolor={Maroon},
  citecolor={Blue},
  urlcolor={Blue}
}



\def\1{\mathbf{1}}
\newcommand{\Ab}{\mathbf{A}}
\newcommand{\Abinf}{\mathbf{A}^{\infty}}
\newcommand{\sfk}{\mathsf{k}}

\def\F{\mathrm F}

\newcommand{\Cb}{\mathbf{C}}
\newcommand{\Gb}{\mathbf{G}}

\def\yb{\mathbf y}
\def\ri{\mathrm i}
\def\xb{\mathbf x}

\def\rO{\mathrm O}
\def\ro{\mathrm o}
\def\rF{\mathrm F}

\newcommand{\sfC}{\mathsf{C}}

\def\tbe_t{\tilde{\bm{\epsilon}}_t}

\def\Cov{{\rm Cov}}
\newcommand{\OO}{\mathrm{O}}
\newcommand{\ub}{\mathbf{u}}
\newcommand{\Ub}{\mathbf{U}}

\newtheorem{theorem}{Theorem}[section]
\newtheorem{lemma}{Lemma}[section]
\newtheorem{remark}{Remark}[section]
\newtheorem{proposition}{Proposition}[section]
\newtheorem{corollary}{Corollary}[section]

\newtheorem{definition}{Definition}[section]
\newtheorem{assumption}{Assumption}[section]

\def\beq{\begin{equation}}
\def\eeq{\end{equation}}
\def\ben{\begin{equation*}}
\def\een{\end{equation*}}
\def\bea{\begin{eqnarray}}
\def\eea{\end{eqnarray}}
\def\bda{\begin{eqnarray*}}
\def\eda{\end{eqnarray*}}

\def\bet{\begin{theorem}}
\def\eet{\end{theorem}}
\def\bel{\begin{lemma}}
\def\eel{\end{lemma}}
\def\bep{\begin{proposition}}
\def\eep{\end{proposition}}
\def\bec{\begin{corollary}}
\def\eec{\end{corollary}}
\def\bc{\begin{center}}
\def\ec{\end{center}}

\numberwithin{equation}{section}
\newcommand{\papertitle}{Structural Approximations for Multivariate Locally Stationary
Time Series with Applications to Seizure Detection in Multichannel EEG}

\hypersetup{
  pdftitle={\papertitle},
  pdfauthor={Xiucai Ding; Chen Qian; Jeffrey Wang},
  pdfkeywords={electroencephalography; multivariate time series classification;
    vector autoregressive approximation}
}

\begin{document}
\def\spacingset#1{\renewcommand{\baselinestretch}%
	{#1}\small\normalsize} \spacingset{1}

{
  \title{\bfseries \papertitle}
  \author[1]{Xiucai Ding\thanks{Email: \texttt{xcading@ucdavis.edu}. The author is partially supported by NSF DMS-2515104.}}
  \author[2]{Chen Qian\thanks{Email: \texttt{mrcqian@ucdavis.edu}. }}
  \author[1]{Jeffrey Wang\thanks{Email: \texttt{jfywang@ucdavis.edu}. }}
  \affil[1]{Department of Statistics and Data Science, University of California, Davis}
  \affil[2]{Department of Mathematics, University of California, Davis}
  \renewcommand*{\Affilfont}{\small}
  \renewcommand*{\Authands}{ and }
  \date{}
  \maketitle
}

\bigskip

\begin{abstract}
Distinguishing seizure from non-seizure events in multichannel scalp electroencephalography (EEG) requires methods that capture evolving relationships within and across channels. These relationships can change over short intervals, while limited labeled events and unequal class sizes complicate classification. Motivated by this problem, we develop a framework that connects multivariate time series approximation, coefficient estimation, and feature-based classification. We first establish that a general class of multivariate locally stationary processes admits a time-varying vector autoregressive (VAR) approximation with smoothly varying coefficient matrices and a lag order that grows logarithmically with the series length. We then develop sieve-based estimators for the VAR coefficient matrices and establish their consistency. Building on these results, we construct discriminative classification features that summarize temporal changes in the estimated coefficient matrices, with the matrix norm and classification threshold selected from labeled training data. Numerical simulations demonstrate strong performance under class imbalance and temporally localized differences in dependence, together with robustness over the noise levels considered. Across 100 random event-level splits of the Siena Scalp EEG
Database, the proposed method achieves the highest mean accuracy
(90.8\%), F1 score ({0.812}), and seizure sensitivity ({79.4\%})
among the twelve methods evaluated. An examination of the
estimated coefficient matrices further suggests that seizure
events exhibit more pronounced temporal changes in dependence
across a broad range of EEG channels, providing an interpretable
basis for distinguishing seizure from non-seizure activity.
\end{abstract}

\noindent%

\vfill
\newpage
\spacingset{1.75} %

\section{Introduction}
\vspace*{-5pt}
Distinguishing seizure from non-seizure activity in scalp electroencephalography (EEG) is an important task in the clinical assessment of epilepsy and the quantitative study of seizure dynamics. Multichannel EEG provides a noninvasive record of electrical activity measured at multiple scalp locations, allowing changes within individual signals and relationships among signals to be examined together. However, interpreting these recordings requires considerable expertise, and seizure activity can be difficult to distinguish from other rhythmic or abnormal patterns. Recent work on automated EEG interpretation highlights both the clinical need for reliable classification and the difficulty of achieving consistent performance across diverse recordings \citep{Jing2023Development}. These challenges motivate statistical methods that extract informative features while retaining a clear connection to the dynamics of the observed signals.

\begin{figure}[!ht]
\centering
\includegraphics[width=\textwidth]{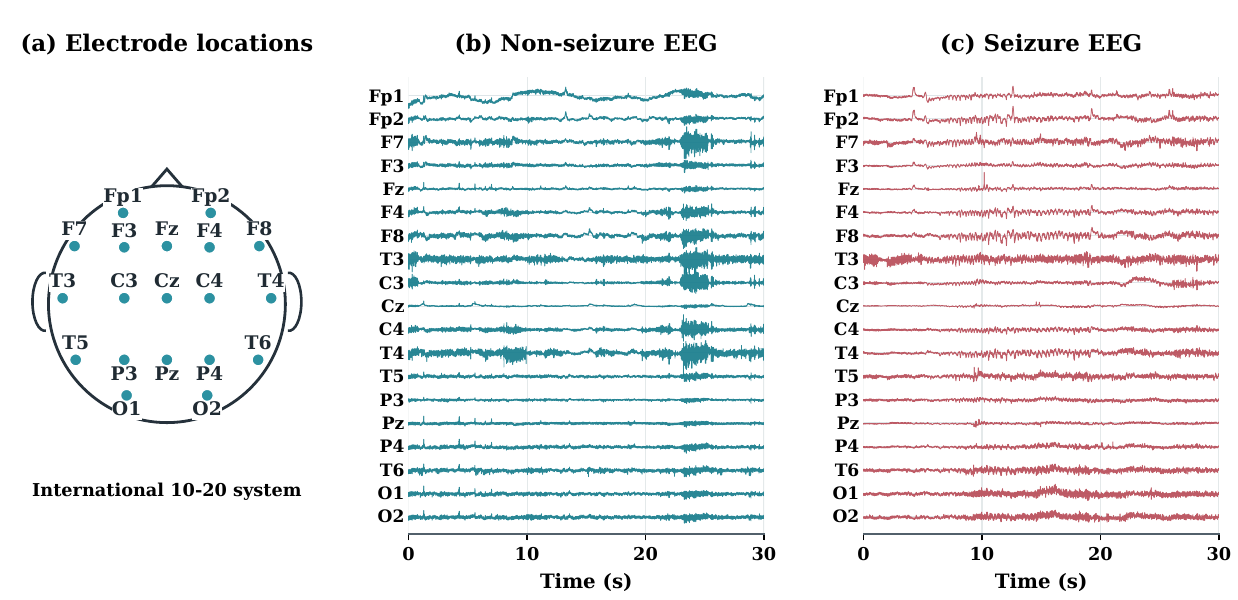}
\caption{Electrode locations and examples of multichannel scalp EEG:
(a) locations of the 19 electrodes in the international 10--20 system;
(b) a 30-second non-seizure segment; and (c) a 30-second seizure
segment. Traces are labeled by channel and vertically offset
for readability. The evolving signal patterns motivate the use
of multivariate locally stationary time series as a natural
framework for modeling these recordings.}
\label{fig:original-eeg} \vspace*{-3pt}
\end{figure}

To collect scalp EEG data, electrodes are placed at standardized locations, commonly following the international 10--20 system, which determines their positions relative to anatomical landmarks and head size \citep{klem1999tentwenty}. Figure~\ref{fig:original-eeg}(a) illustrates the 19 scalp locations used in the recordings. Each EEG channel measures a voltage difference, either relative to a reference or between electrodes, depending on the recording montage. These voltage differences are amplified and sampled repeatedly to produce a multivariate time series. The measurements reflect the combined electrical fields generated by neuronal populations, rather than the activity of a single neuron or an isolated brain region \citep{buzsaki2012origin}. Consequently, the electrode map provides spatial context, but does not imply a one-to-one correspondence between channels and independent neural sources.

Our application is motivated by the Siena Scalp EEG Database, a publicly available collection of recordings acquired at the University of Siena \citep{EEG,detti2020eeg}. The database contains approximately 128 hours of recordings from 14 patients, including 47 annotated seizure events. The signals were acquired through video-EEG monitoring at 512 Hz with electrodes arranged according to the international 10--20 system. Figure~\ref{fig:original-eeg}(b)--(c) shows that both non-seizure and seizure EEG activity can exhibit patterns that evolve over time. Our objective is to distinguish these events by characterizing temporal variation within individual channels and changes in cross-channel dependence. These aspects of multichannel EEG dynamics may reveal differences that are difficult to discern through visual inspection.

The scientific motivation for studying these dynamics extends beyond differences in signal amplitude. Seizures evolve over time, and their development can involve changes in the relationships among recorded signals. Using scalp and intracranial recordings, \citet{schiff2005neuronal} identified distinct patterns during seizure initiation and termination. In an intracranial EEG study, \citet{kramer2008emergent} documented changes in the organization of interelectrode dependence around seizure onset. Extending this perspective beyond seizure onset, \citet{kramer2010coalescence} found that functional networks constructed from intracranial recordings underwent substantial reorganization throughout focal seizures, even when overall synchronization changed relatively little. Together, these findings suggest that tracking how relationships among signals change over time can reveal information that a single summary of dependence may miss, complementing the information available from individual waveforms. These findings motivate two related questions. First, can temporal
changes in within-channel and cross-channel dependence help
distinguish seizure from non-seizure events? Second, are the
differences in these dynamics concentrated in a small number of
channels, or are they distributed across the multichannel
recording? Addressing these questions requires a statistical
framework that can both characterize evolving dependence and
provide an interpretable representation of its variation across
channels.

Several aspects of EEG acquisition and seizure dynamics make these questions statistically challenging. Electrical activity spreads through the conducting tissues of the head, allowing a single neural source to contribute to several scalp channels. This phenomenon, known as volume conduction, can produce cross-channel associations that do not reflect interactions between distinct neural sources \citep{nolte2004identifying,buzsaki2012origin}. The reference choice also affects the observed channel relationships. In addition, recordings can contain non-neural contributions, such as eye-movement and cardiac artifacts, that complicate signal interpretation and preprocessing \citet{GramfortEtAl2013a}. Thus, dependence among channels contains potentially useful information, but cannot automatically be interpreted as a direct anatomical or causal connection. Our focus is on characterizing statistical relationships in the recordings and assessing their value for classification.

In addition, temporal variation introduces a further challenge \cite{xu2024eeg}. A single dependence structure fitted over an entire event can obscure changes occurring within it, whereas estimating an unrestricted structure separately at every time point is unstable. This tradeoff becomes more pronounced when multiple channels and lags must be considered jointly. Moreover, long recordings do not necessarily provide many distinct seizure events, and the class imbalance in our application means that high overall accuracy can coexist with poor seizure identification. The statistical task is therefore to obtain a manageable representation of evolving multichannel dependence that can be estimated reliably and used to distinguish the two classes.

These considerations motivate a multivariate locally stationary framework, in which the dependence structure evolves over time but admits an approximately stationary description over sufficiently short intervals \citep{DAHLHAUS2012351,dahlhaus2019towards}. This framework accommodates smoothly changing signal characteristics without requiring a single stationary model to describe the entire recording. However, local stationarity alone does not provide a directly usable representation for estimation or classification. Our first task is therefore to establish a structural approximation that turns this general framework into a tractable statistical model.

Specifically, we consider the general class of multivariate locally stationary processes defined by the physical representation in \eqref{eq_timeseriesform}, rather than assuming that the observations follow specific parametric models \citep{tsay2013multivariate, wei2019multivariate}. Under the dependence, smoothness, and nondegeneracy conditions in Assumption~\ref{assumption_basic}, Theorem~\ref{thm_approximationtheory} establishes the time-varying vector autoregressive (VAR) approximation in \eqref{eq_approximationstructral}. The coefficient matrices vary smoothly over time and decay exponentially with the lag, as described in \eqref{eq_decayproperties}. Consequently, a lag order of $\mathrm{O}(\log n)$ suffices to obtain a vanishing approximation error. This result provides a common autoregressive representation for a broad class of processes, with coefficient matrices that describe lagged relationships both within and across coordinates.

Building on this approximation, we develop a sieve-based method for estimating the coefficient functions in Section~\ref{sec_matrixcoefficients}. We approximate each matrix-valued function by a finite basis expansion, reducing functional estimation to the matrix regression problem in \eqref{eq_regressionequation}. The resulting OLS and ridge estimators are given in \eqref{eq:Ajhat-def} and \eqref{eq:ridge-Ahat}, respectively. Theorem~\ref{thm_consistency} provides estimation error bounds that establish consistency under suitable choices of the sieve dimension and regularization parameter. For practical implementation, Section~\ref{sec:lag-basis-cv} describes how to select the lag order, sieve dimension, and ridge parameter using expanding-window cross-validation.

We then use the estimated coefficient functions to construct a classification procedure in Section~\ref{sec_classification}. Rather than comparing raw waveforms directly, we summarize how the estimated lagged relationships change over time. The features in \eqref{eq:Dj} and \eqref{eq:agg_feature} measure the largest temporal changes in the coefficient matrices, allowing changes confined to short intervals to contribute to the classification. Different matrix norms emphasize different patterns of variation, and the norm is selected using the labeled training sample. Finally, the threshold rule in \eqref{eq:yhat_new} assigns a new series to one of the two classes. For the EEG application, this construction connects seizure classification to an explicit description of evolving within-channel and cross-channel dependence.

The numerical experiments in Section~\ref{sec_neumreicalsimulations} demonstrate that the proposed method performs consistently well across balanced and imbalanced classification settings, including cases where the differences in dependence are localized in time. Additional experiments in the supplement show that it remains comparatively robust as the noise level increases. In the Siena EEG application in Section~\ref{sec:siena-eeg},
we evaluate all methods over 100 random training and test splits
of {184} EEG events. The proposed method achieves the highest
mean accuracy, F1 score, and seizure detection rate among the
methods considered, with values of 0.908, {0.812}, and {0.794},
respectively. On average, it correctly identifies approximately
13 of the 16 seizure events in each test set. Beyond classification performance, our analysis provides insight
into how multichannel EEG dynamics differ between seizure and
non-seizure events. In an illustrative training sample, seizure
events exhibit larger median absolute changes in the estimated
VAR coefficients for all 19 within-channel relationships and
{312} of the 342 cross-channel relationships. These differences
are therefore distributed across the recording rather than
confined to a few individual channels. This finding highlights
the value of jointly modeling multiple EEG channels and suggests
that temporal variation in their dependence structure provides
an informative and interpretable feature for seizure
classification.

We point out that our classification approach extends the literature on modeling and analyzing nonstationary signals. \citet{ombao2005slex} developed a multivariate SLEX framework to describe time-varying spectra and coherence, with an application to recordings obtained during an epileptic seizure. Focusing on changes in seizure activity, \citet{schroder2019fresped} proposed a frequency-specific change-point detection method for multichannel EEG. Autoregressive models have also been used to study brain signals. For example, \citet{ombao2018statistical} considered a Markov-switching VAR model to capture changes in dependence within and across experimental trials. A closely related literature uses second-order structure to distinguish groups of time series. \citet{huang2004discrimination} proposed a classifier based on localized SLEX spectral features, while \citet{fryzlewicz2009consistent} developed a consistent classifier using evolutionary wavelet spectra. For multivariate nonstationary signals, \citet{bohm2010classification} combined SLEX features with shrinkage estimation of time-varying spectral matrices and applied their method to EEG classification. Our work shares this focus on dependence structure but takes a different approach. We establish a structural VAR approximation for a general class of multivariate locally stationary processes, develop estimators of the coefficient functions, and use their temporal variation to construct classification features. The simulations and EEG application demonstrate the effectiveness of this approach relative to the competing methods evaluated in this paper.

The remainder of the paper is organized as follows. Section~\ref{sec_2} introduces the multivariate locally stationary framework and establishes the structural VAR approximation. Section~\ref{sec_matrixcoefficients} develops the coefficient estimators, presents their theoretical guarantees, and describes tuning parameter selection. Section~\ref{sec_classification} introduces the classification procedure based on temporal variation in the estimated coefficient matrices. Section~\ref{sec_neumreicalsimulations} reports simulation results, and Section~\ref{sec:siena-eeg} presents the application to multichannel EEG. Additional numerical results and details, further discussion, and technical proofs are provided in the supplement.

\section{Multivariate Locally Stationary Time Series and the Vector Autoregressive Approximations}\label{sec_2}

\vspace*{-5pt}
In this section, we introduce the framework of multivariate locally stationary  time series and establish a structural vector autoregressive approximation. We begin by introducing the necessary notation. For ease of reference, Table~A.1 in the supplement summarizes the notation used throughout the paper. For concreteness and notational simplicity, throughout the paper we adopt and extend the physical representation framework for locally stationary time series \citep{Wu2005,dahlhaus2019towards} to the multivariate setting.

More explicitly, throughout the paper, we assume that \vspace*{-5pt}
\begin{equation}\label{eq_timeseriesform}
\small \mathbf{x}_i
=
\Gb\left(\frac{i}{n},\mathcal{F}_i\right),
\qquad
\mathcal{F}_i=(\ldots,\varepsilon_{i-1},\varepsilon_i), \vspace*{-5pt}
\end{equation}
where $\{\varepsilon_i\}_{i\in\mathbb{Z}}$ are i.i.d. random variables and $\Gb:[0,1]\times\mathbb{R}^{\infty}\to\mathbb{R}^r, $ is a measurable function such that
$\Gb(t):=\Gb(t,\mathcal{F}_i),$ is a properly defined random vector for all $t\in[0,1]$. Moreover, we assume that for some $q>2$, \vspace*{-5pt}
\begin{equation}\label{eq_momementassumption}
\small \|\Gb(t_1,\mathcal{F}_i)-\Gb(t_2,\mathcal{F}_i)\|_q= \OO(|t_1-t_2|),
\qquad
\sup_{t\in[0,1]}
\max_{1\le i\le n}
\|\Gb(t,\mathcal{F}_i)\|_q<\infty. \vspace*{-5pt}
\end{equation}
Here we used the convention that for any random vector $\mathbf{z}=(z_1,z_2, \cdots, z_r) \in \mathbb{R}^r,$  we denote $\|\bm{z} \|_q:=\left( \mathbb{E}\sum_{j=1}^r |z_j|^q \right)^{1/q}.$ Throughout this paper, we assume that the process is centered,
that is, $\mathbb{E}\mathbf{G}(t,\mathcal F_0)=\mathbf{0}$
for all $t\in[0,1]$.

To quantify the short-range dependence of the multivariate locally stationary time series in \eqref{eq_timeseriesform}, we employ and generalize the physical dependence measure \citep{Wu2005,dahlhaus2019towards}, which provides a convenient framework for characterizing temporal dependence in multivariate time series.

\begin{definition}\label{defn_physcialdependencemeasure}
 For $j\ge 0$, we define the coupled filtration $\mathcal{F}_{0,j}
=
(\mathcal{F}_{-j-1},\varepsilon_{-j}^{\prime},
\varepsilon_{-j+1},\ldots,\varepsilon_0), $ where $\{\varepsilon_i^{\prime}\}$ is an i.i.d. copy of $\{\varepsilon_i\}$. The physical dependence measure of the multivariate locally stationary process in \eqref{eq_timeseriesform} is defined by \vspace*{-5pt}
\begin{equation}
\small \delta_q(j)
=
\sup_{t\in[0,1]}
\left\|
\Gb(t,\mathcal{F}_0)-\Gb(t,\mathcal{F}_{0,j})
\right\|_q.  \vspace*{-5pt}
\end{equation}
For $j<0$, we define that $\delta_q(j)=0$.
\end{definition}

The quantity $\delta_q(j)$ measures the influence of an innovation $j$
lags in the past on the current observation by replacing that innovation
with an independent copy while keeping all others unchanged.
Since temporal dependence arises from shared past innovations, the
decay of $\delta_q(j)$ quantifies how rapidly the process loses memory
of the distant past, thereby characterizing temporal dependence. To avoid repetition, we maintain the following assumptions throughout
the remainder of the paper.
\begin{assumption}\label{assumption_basic}
Throughout the paper, we assume the following assumptions hold.
\begin{enumerate}
\item Suppose (\ref{eq_momementassumption}) holds for some $q>4.$ Moreover,  for some constant $0<\rho<1$, \vspace*{-5pt}
\begin{equation}\label{eq_physicaldependence}
\small \delta_q(j)=\OO(\rho^j). \vspace*{-8pt}
\end{equation}
\item For each $t\in[0,1]$ and $h\in\mathbb Z$, define \vspace*{-5pt}
\begin{equation}\label{eq_Gammatdefinition}
 \Gamma(t,h) \equiv (\gamma_{\alpha,\beta}(t,h))_{\alpha,\beta=1}^{r}
:=
\Cov\!\bigl(\Gb(t,\mathcal F_0),\,\Gb(t,\mathcal F_h)\bigr) \in \mathbb{R}^{r \times r} . \vspace*{-8pt}
\end{equation}
We assume that there exists some constant $d>0$ such that, for every
$1\le \alpha,\beta\le r$ and $h\in\mathbb Z$, the component function
$\gamma_{\alpha,\beta}(\cdot,h)$ belongs to $C^d([0,1])$, where $C^d([0,1])$ denotes the function space on $[0,1]$ consisting of all functions whose first $d$ derivatives are continuous.
\item For each $n\ge 1$, define \vspace*{-5pt}
\[
\small \Xi^{(n)}
:=
\Cov\!\left[
\left(
\xb_1^\top,\xb_2^\top,\ldots,\xb_n^\top
\right)^\top
\right]
\in\mathbb R^{rn\times rn}. \vspace*{-5pt}
\]
We assume that there exists a universal constant $\kappa>0$ such that \vspace*{-5pt}
\begin{equation}\label{eq_matrixlowerboundhahaha}
\small \lambda_{\min}\bigl(\Xi^{(n)}\bigr)\ge\kappa,
\qquad n\ge1, \vspace*{-5pt}
\end{equation}
where $\lambda_{\min}(\cdot)$ denotes the smallest eigenvalue of a matrix.
\end{enumerate}
\end{assumption}

Assumption \ref{assumption_basic} imposes three fundamental structural properties. It is mild and extends assumptions commonly adopted in the analysis of scalar locally stationary time series \citep{DZar,dahlhaus2019towards,DAHLHAUS2012351,Wu2005,nason2013test,MR3097614}.
Indeed, as discussed in Remark~D.1 of the supplement, many commonly used multivariate time-varying time series models, including time-varying vector autoregressive models and time-varying vector moving average models, satisfy these conditions.

\begin{remark}
Several remarks on Assumption~\ref{assumption_basic} are in order. First, the decay condition (\ref{eq_physicaldependence}) on the physical dependence measure $\delta_q(j)$ ensures short-range temporal dependence and provides quantitative control of the dependence strength across time. We note that the exponential decay assumption is mainly imposed for technical convenience and can potentially be relaxed. In particular, following the framework of \cite{DZar,ding2024partial}, it is possible to consider polynomially decaying physical dependence measures of the form $\delta_q(j)=\mathrm{O}(j^{-\alpha})$ for some large $\alpha>0$.
Second, the smoothness assumption on the covariance matrix $\Gamma(t,h)$ characterizes the process as locally stationary in the
second-order sense. In particular, it ensures that the local covariance
structure varies smoothly with rescaled time $t$, so that the process can
be locally approximated by a stationary process with covariance sequence
$\{\Gamma(t,h)\}_{h\in\mathbb Z}$. This condition extends smoothness
assumptions commonly imposed in scalar locally stationary time series
analysis; see, for example,
\citep{dahlhaus2019towards,DZar,nason2000wavelet}.
We point out that, together with the exponential
physical-dependence condition \eqref{eq_physicaldependence}, it implies that
the local covariance matrices decay exponentially with the lag (see Lemma~E.1 of the supplement).

Third, the uniform positive-definiteness condition in
\eqref{eq_matrixlowerboundhahaha} rules out degeneracy of the
second-order structure. More precisely, it requires the covariance
matrix of every finite segment of the observed process to have its
smallest eigenvalue bounded below by a universal positive constant.
Together with the local covariance approximation in Lemma~E.2 of the supplement, this condition implies that
the corresponding frozen local block covariance matrices remain
uniformly well conditioned. This property is essential for the stability of the local
autoregressive approximation and for the subsequent estimation and
inference procedures. These conditions are natural multivariate generalizations of the
regularity conditions commonly imposed in covariance-based time series
methods; see, for example,
\citep{XW,chen2013,Yuan2010,cai2016,DZ1}.

\end{remark}

The main structural approximation result of this section is stated below.
For notational convenience, let $\{\mathbf{a}_n\}$ and
$\{\mathbf{b}_n\}$ be sequences of random vectors in $\mathbb{R}^r$,
and let $\{s_n\}$ be a positive deterministic sequence. We write
$\mathbf{a}_n=\mathbf{b}_n+\mathrm{O}_{\mathbb{P}}(s_n)$ if
$|\mathbf{a}_n-\mathbf{b}_n|_2/s_n$ is bounded in probability, where
$|\cdot|_2$ denotes the Euclidean norm. For a square matrix $\mathbf{B}$, let $\|\mathbf{B}\|$ denote its spectral norm, defined by $\|\mathbf{B}\|=\sqrt{\lambda_{\max}(\mathbf{B}\mathbf{B}^{\top})}$.

\begin{theorem}\label{thm_approximationtheory}
Suppose Assumption \ref{assumption_basic} holds.  There exist some matrix functions $\Ab_j(\cdot) \in (C^d([0,1]))^{r \times r}$ satisfying that for some constant $0<\rho_1<1$ and some large constant $\sfC>1$ \vspace*{-5pt}
\begin{equation}\label{eq_decayproperties}
\small \sup_{t \in [0,1]} \| \Ab_j(t) \|=\rO(\rho_1^j), \vspace*{-5pt}
\end{equation}
so that the following approximation holds for all $i > \lfloor \mathsf{C}\log n \rfloor$: \vspace*{-1pt}
\begin{equation}\label{eq_approximationstructral}
\small \xb_i=\sum_{j=1}^{ \min\{ i-1, \lfloor \sfC \log n \rfloor\}} \Ab_j(i/n) \xb_{i-j}+\bm{\epsilon}_i+\mathrm{O}_{\mathbb{P}}\left(\frac{\log^3n}{n}\right), \vspace*{-1pt}
\end{equation}
where $\bm{\epsilon}_i=\xb_i-\widehat{\xb}_i$ denotes the
one-step-ahead linear prediction error, with $\widehat{\xb}_i$
being the best linear predictor of $\xb_i$ based on
$\xb_{i-1},\ldots,\xb_1$. In particular, $\mathbb{E}\bigl(\bm{\epsilon}_i\xb_{i-k}^{\top}\bigr)
=\bm{0},\  1\leq k\leq i-1.$
\end{theorem}

Theorem~\ref{thm_approximationtheory} establishes a vector autoregressive
(VAR) approximation of slowly diverging order, with coefficient matrices
that vary smoothly over time and decay exponentially with the lag,
uniformly in time. In particular, up to a negligible approximation error,
the dynamics of $\{\xb_i\}$ are captured by a local VAR model with lag
order $\rO(\log n)$.

\begin{remark}
Several remarks on Theorem~\ref{thm_approximationtheory} are in order. First, for notational simplicity, we suppress the possible dependence of the coefficient functions $\Ab_j(t)$ on the approximation order
$\lfloor \mathsf{C}\log n\rfloor$. As established in (F.22) of the supplement,
these functions converge to their infinite-order population
counterparts at an exponential rate in the approximation order,
uniformly over time and the retained lags. Second, the  VAR
approximation in (\ref{eq_approximationstructral}) can be used for prediction. Given observations up to time
$i-1$, the fitted coefficient matrices
$\{\Ab_j(i/n)\}_{j\geq1}$ specify a one-step-ahead predictor of
$\xb_i$, while the innovation $\epsilon_i$ represents the associated
one-step prediction error. The exponential decay in
\eqref{eq_decayproperties} implies that, up to a negligible error, only
$\rO(\log n)$ recent observations are needed for this prediction task. Finally, the time-varying coefficient matrices provide interpretable
features for comparing and classifying multivariate time series. In
particular, differences in the functions $\{\Ab_j(\cdot)\}_{j\geq1}$
reflect differences in the underlying temporal dependence structure,
including both its lag-specific and time-varying components. The
smoothness of these coefficient functions permits their efficient
estimation through basis expansions, as developed in Section~\ref{sec_matrixcoefficients}, and
their subsequent use in the classification procedure of Section~\ref{sec_classification}.
\end{remark}

\section{VAR Matrix Coefficients Estimation}\label{sec_matrixcoefficients}

\subsection{Sieve-Based Consistent Estimation}\label{sec_seiveestimate}
In this section, we develop sieve-based estimators of the
time-varying VAR coefficient matrices in
Theorem~\ref{thm_approximationtheory}. To establish the
uniform convergence of the proposed estimators, we impose
an additional smoothness condition on the local covariance
matrices. Specifically, following the approach of
\citet{DZar}, we assume that
\begin{equation}
\label{eq:covariance-derivative-summability}
\small \sup_{t\in[0,1]}
\sum_{h\in\mathbb Z}
\left\|
\frac{\partial^d}{\partial t^d}\Gamma(t,h)
\right\|<\infty.
\end{equation}
This condition extends the corresponding assumption for
univariate locally stationary time series in \citet{DZar}
to the multivariate setting. It ensures that the smoothness
of the VAR coefficient functions is controlled uniformly
over the growing lag range, which is essential for the
sieve approximation below.

To exploit this smoothness, we approximate the coefficient
functions using an orthonormal sieve basis
$\{\phi_k\}_{k=1}^{\infty}$ in $L^2[0,1]$. Throughout this section, we consider orthonormal sieve bases
with standard uniform approximation properties, including
orthogonal polynomials and orthonormalized spline bases
of sufficiently high order. The approximation results in
\citet[Section~2.3.1]{CXH} yield, since $r$ is fixed, \vspace*{-5pt}
\begin{equation}\label{eq_AJCdefinition}
\small \max_{1\leq j\leq b}
\sup_{t\in[0,1]}
\|\Ab_j(t)-\Ab_{j,c}(t)\|
=
\mathrm{O}(c^{-d}),
\qquad
\Ab_{j,c}(t):=
\sum_{k=1}^{c}\mathbf{C}_{j,k}\phi_k(t), \vspace*{-5pt}
\end{equation}
where $b=\lfloor \mathsf{C}\log n\rfloor$ and $c=c(n)$ denotes
the number of basis functions. Consequently, together with Theorem \ref{thm_approximationtheory}, for $i=\sfC \log n+1,\ldots,n$ \vspace*{-1pt}
\begin{equation}\label{eq:tvar-main}
\small \xb_i=\sum_{j=1}^{\sfC \log n} \sum_{k=1}^c \mathbf{C}_{j,k} \phi_k(i/n) \xb_{i-j}+\bm{\epsilon}_i+\mathrm{O}_{\mathbb{P}} \left( (\log n) c^{-d}+(\log^3n) n^{-1}\right).  \vspace*{-1pt}
\end{equation}
Then the goal is to estimate those coefficients matrices $\mathbf{C}_{j,k} \in \mathbb{R}^{r \times r}, \ 1 \leq j \leq \mathsf{C} \log n,  \ 1 \leq k \leq c,$ based on the regression in (\ref{eq:tvar-main}). For notational convenience, we denote \vspace*{-5pt}
\begin{equation}\label{eq_defnitionb}
\small b=\lfloor \sfC \log n \rfloor. \vspace*{-5pt}
\end{equation}
\paragraph*{Matrix Regression Formulation.} To ease the understanding, we first provide a matrix formulation for (\ref{eq:tvar-main}). For $b+1 \leq i \leq n,$ we define the regress vector as
\vspace*{-5pt}
\begin{equation}\label{eq:Zi-def}
\small \bm{Z}_i
=
\left(
\bigl(\Phi(i/n)\otimes\mathbf{x}_{i-1}\bigr)^\top,
\ldots,
\bigl(\Phi(i/n)\otimes\mathbf{x}_{i-b}\bigr)^\top
\right)^\top
\in\mathbb{R}^{rbc}. \vspace*{-5pt}
\end{equation}
where $\otimes$ is the Kronecker product and we denote $\Phi(t)= (
\phi_1(t),
\cdots,
\phi_{c}(t) )^\top
\in\mathbb{R}^{c}. $ Stacking over \(i=b+1,\ldots,n\),  we define \vspace*{-5pt}
\begin{equation}\label{eq_dataform}
\small \bm{Y}
=
\bigl(\mathbf{x}_{b+1},\ldots,\mathbf{x}_n\bigr)^\top
\in\mathbb{R}^{(n-b)\times r},
\quad
\bm{Z}
=
\bigl(\bm{Z}_{b+1},\ldots,\bm{Z}_n\bigr)^\top
\in\mathbb{R}^{(n-b)\times rbc}. \vspace*{-5pt}
\end{equation}
Then the regression in (\ref{eq:tvar-main}) becomes \vspace*{-5pt}
\begin{equation}\label{eq_regressionequation}
\small \bm{Y} = \bm{Z} \bm{B}^\top + \bm{E}, \vspace*{-5pt}
\end{equation}
where \(\bm{E} \in\mathbb{R}^{(n-b)\times r}\) is the stacked noise and error part, and  \vspace*{-5pt}
\begin{equation}\label{eq_blockmatrix}
\small \bm{B}=
\bigl(
\mathbf{C}_{1,1},\ldots,\mathbf{C}_{1,c},
\mathbf{C}_{2,1},\ldots, \mathbf{C}_{2,c}, \ldots, \ldots,
\mathbf{C}_{b,1}, \ldots, \mathbf{C}_{b,c}
\bigr)
\in\mathbb{R}^{r\times rbc}, \vspace*{-5pt}
\end{equation}
where each \(\mathbf{C}_{j,k}\in\mathbb{R}^{r\times r}, 1 \leq j \leq b, 1 \leq k \leq c,\) is defined in (\ref{eq:tvar-main}).
\paragraph*{Ordinary least squares.}
Since $r$ is fixed, $b\asymp \log n$, and $c$ is usually smaller of order $\mathrm{O}(n^{1/d})$ for smooth coefficient functions, the effective number of regressors is $q \equiv q_n:=r b c\asymp c \log n \ll n. $ In particular, when the coefficient functions admit exponentially accurate sieve approximations, it suffices to choose
$c=\mathsf{C}_1\log n$ for some sufficiently large constant $\mathsf{C}_1>0$,
yielding $q\asymp\log^2 n$. Therefore, theoretically, ordinary least squares (OLS) remains feasible and consistent under suitable regularity conditions. More specifically, with (\ref{eq_dataform}), we can estimate $\bm{B}$ in (\ref{eq_blockmatrix}) using  \vspace*{-5pt}
\begin{equation}\label{eq:ols-est}
\small \widehat{\bm{B}}^{\top}
=(\bm{Z}^\top \bm{Z})^{-1}\bm{Z}^\top \bm{Y}. \vspace*{-5pt}
\end{equation}
After obtaining $\widehat{\bm{B}}$, we extract the estimated blocks $\widehat{\bm{C}}_{j,k}$ as in the way of (\ref{eq_blockmatrix}) and reconstruct the time-varying coefficient functions by \vspace*{-5pt}
\begin{equation}\label{eq:Ajhat-def}
\small \widehat{\Ab}_j(t)=\sum_{k=1}^{c}\widehat{\mathbf{C}}_{j,k}\phi_k(t),
\qquad j=1,\ldots,b. \vspace*{-5pt}
\end{equation}

\paragraph*{Optional ridge regularization.}
In practice, the design matrix may be relatively ill-conditioned due to numerical consideration or relatively high noise terms with some correlation. In such cases, one may use ridge regularization instead of OLS and consider \vspace*{-5pt}
\begin{equation}\label{eq:ridge-est}
\small \widehat{\bm{B}}_{\mathrm{ridge}}^{\top}
=
\bigl(\bm{Z}^\top \bm{Z}+\lambda_n I_{r b c}\bigr)^{-1}\bm{Z}^\top \bm{Y}, \vspace*{-5pt}
\end{equation}
where $\lambda_n>0$ is a tuning shrinkage parameter. This yields the regularized estimator \vspace*{-5pt}
\begin{equation}\label{eq:ridge-Ahat}
\small \widehat{\Ab}^{\,\mathrm{ridge}}_j(t)
=
\sum_{k=1}^{c}\widehat{\mathbf{C}}^{\,\mathrm{ridge}}_{j,k}\phi_k(t),
\qquad j=1,\ldots,b. \vspace*{-5pt}
\end{equation}
Ridge is mainly useful for numerical stability and finite-sample performance, while OLS is typically sufficient for the asymptotic theory in the regime considered here.

\quad The following theorem establishes uniform convergence rates
for the OLS and ridge estimators. Denote \vspace*{-5pt}
\begin{equation}\label{eq_zetacdefinition}
\small \zeta_c := \sup_{t \in [0,1]} \sqrt{\sum_{k=1}^c\phi_k^2(t)}, \  \ \xi_c:=\max_{1\le k\le c}\sup_{t\in[0,1]}|\phi_k(t)|, \ \ \text{and} \ \ \varsigma_c:=\max_{1\le k\le c}\sup_{t\in[0,1]}|\phi'_k(t)|.  \vspace*{-5pt}
\end{equation}

\begin{theorem}\label{thm_consistency}
Suppose Assumption \ref{assumption_basic} and \eqref{eq:covariance-derivative-summability} hold. Moreover, we assume that \vspace*{-5pt}
\begin{equation}\label{eq_assumptioncontrol}
\small (c^2 \xi_c^2 \log^3 n)/\sqrt{n}+c \xi_c \varsigma_c/n=\ro(1).  \vspace*{-5pt}
\end{equation}
For the OLS estimators in (\ref{eq:Ajhat-def}), we have \vspace*{-5pt}
\begin{equation*}
\small \sup_{i} \left\|\Ab_j(i/n)-\widehat{\Ab}_j(i/n) \right\|=\mathrm{O}_{\mathbb{P}} \left(\zeta^2_c \sqrt{\log n} \left( n^{-1/2}
+(\log n)c^{-d}+(\log^3 n)n^{-1} \right) \right).  \vspace*{-5pt}
\end{equation*}
Moreover, for the ridge estimators in (\ref{eq:ridge-Ahat}), we have \vspace*{-5pt}
\begin{align*}
\small \sup_{i} \left\|\Ab_j(i/n)-\widehat{\Ab}^{\,\mathrm{ridge}}_j(i/n) \right\|& =\mathrm{O}_{\mathbb{P}} \Big( \zeta^2_c \sqrt{\log n} \Big( n^{-1/2} \\
&+(\log n)c^{-d}+(\log^3 n)n^{-1}+\lambda_n \|\bm B\|_\F \zeta_c^{-1} n^{-1} {\log^{-1/2} n}  \Big) \Big).   \vspace*{-8pt}
\end{align*}
\end{theorem}

\begin{remark}
A few remarks are in order regarding Theorem \ref{thm_consistency}. First, the estimation error consists of three components: a stochastic error of order $n^{-1/2}$, an approximation error of order $(\log n) c^{-d}$, and a higher-order remainder term inherited from Theorem \ref{thm_approximationtheory}. The factor $\zeta_c$ captures the complexity of the sieve basis. For commonly used bases such as B-splines, Fourier basis, or wavelets, it typically holds that $\zeta_c \asymp \sqrt{c}$ \cite{CXH}. In this case, the bound becomes $\small c\sqrt{\log n}\Big(n^{-1/2} + (\log n)c^{-d} + (\log^3 n)n^{-1}\Big). $ In particular, when the coefficient functions admit exponentially
accurate sieve approximations, as is the case for analytic functions
with suitable polynomial bases and uniform analyticity conditions,
one may choose $c \asymp \log n$. Under this choice, the resulting
convergence rate is $n^{-1/2}$ up to logarithmic factors.  Second, combining Theorem \ref{thm_consistency} with the approximation result in Theorem \ref{thm_approximationtheory}, the estimated coefficient matrices can be
directly used for one-step-ahead prediction. The accuracy of
the resulting predictor relative to the optimal linear predictor
is governed by the coefficient estimation error and the
structural approximation error.
Finally, compared with the OLS estimator, the ridge estimator introduces an additional bias term due to shrinkage. As long as this term is dominated by the OLS estimation error---by appropriately choosing the regularization parameter $\lambda_n$---ridge achieves the same asymptotic rate as OLS. In practice, ridge is particularly useful in high-dimensional settings, when the coefficient functions are not sufficiently smooth so that a large number of basis terms $c$ is required (and hence $rbc$ becomes large), or equivalently when $\bm{Z}^\top \bm{Z}$ is numerically ill-conditioned. In such cases, ridge stabilizes the estimation at the cost of a controllable bias.
\end{remark}

In practice, computing the estimators in \eqref{eq:Ajhat-def} and
\eqref{eq:ridge-est} requires selecting three tuning parameters:
the lag order $b$, the number of basis functions $c$, and the ridge
parameter $\lambda_n$. We discuss their selection in
Section~\ref{sec:lag-basis-cv}.

\subsection{Practical Tuning Parameter Selection}\label{sec:lag-basis-cv}

We select the lag order $b$, the number of basis functions $c$, and
the ridge parameter $\lambda_n$ jointly using expanding-window
cross-validation. Specifically, we adapt the rolling-origin evaluation
framework discussed in \cite{tashman2000out} and
\cite[Section~5.10]{hyndman2021forecasting} to the proposed sieve-based
VAR estimator. We successively expand the training sample and evaluate
one-step-ahead predictions on the next validation block, using only
observations available before each prediction. For computational
efficiency, the model is refitted at the beginning of each validation
block rather than at every prediction time. The tuning parameters
are selected by minimizing the average validation error.

Write $\theta=(b,c,\lambda_n)$. Let $b_{\min}\leq b_{\max}$ and
$c_{\min}\leq c_{\max}$ be positive integers, and let
$\Lambda\subset[0,\infty)$ be a finite set of candidate ridge
parameters. We define the candidate grid as \vspace*{-5pt}
\begin{equation}\label{eq:cv-candidate-grid}
\small \mathcal G
=
\{b_{\min},\ldots,b_{\max}\}
\times
\{c_{\min},\ldots,c_{\max}\}
\times \Lambda. \vspace*{-5pt}
\end{equation}
In our implementation, we use
\textcolor{black}{$\Lambda=\{0,0.05,0.10,\ldots,\lambda_{\max}\}$,}
where $\lambda_{\max}$ is a positive integer multiple of $0.05$.
The choice $\lambda_n=0$ corresponds to OLS. To implement cross-validation, we partition the observations into
$\mathsf{K}_{\mathrm{CV}}\geq2$ consecutive blocks with endpoints \vspace*{-5pt}
\begin{equation}\label{eq:cv-block-boundaries} \small
n_k
=
\left\lfloor\frac{kn}{\mathsf{K}_{\mathrm{CV}}}\right\rfloor,
\qquad k=1,\ldots,\mathsf{K}_{\mathrm{CV}}, \vspace*{-5pt}
\end{equation}
so that the $k$th block consists of observations indexed by
$n_{k-1}+1,\ldots,n_k$ with $n_0=0.$

For each candidate $\theta\in\mathcal G$ in (\ref{eq:cv-candidate-grid}) and fold
$k=1,\ldots,\mathsf{K}_{\mathrm{CV}}-1$, we combine the first $k$
blocks to form the training sample $\xb_1,\ldots,\xb_{n_k}$ and
use block $k+1$ for validation. We fit the VAR model using the
estimation procedure in Section~\ref{sec_seiveestimate}, with regression responses
indexed by $i=b+1,\ldots,n_k$. Denote the resulting coefficient
functions by $\widehat{\Ab}_{j,k}^{(\theta)}(t)$, $1\leq j\leq b$.  For each observation in the next block, we compute the one-step-ahead
prediction \vspace*{-5pt}
\begin{equation}\label{eq:cv-one-step-prediction}
\small \widehat{\xb}_{i,k}^{(\theta)}
=
\sum_{j=1}^{b}
\widehat{\Ab}_{j,k}^{(\theta)}(i/n)\xb_{i-j},
\qquad n_k+1\leq i\leq n_{k+1}. \vspace*{-5pt}
\end{equation}
These predictions use the observed lagged values, including earlier
observations within the validation block, without refitting the
coefficient functions. Since the validation block lies beyond the
training interval, this step extrapolates the fitted basis expansions
and evaluates their predictive performance over that interval.

We evaluate each candidate $\theta$ by its mean squared prediction
error, averaged over the coordinates and observations in each
validation block: \vspace*{-5pt}
\begin{equation}\label{eq:cv-fold-error}
\small \mathrm{CV}_k(\theta)
=
\frac{1}{r(n_{k+1}-n_k)}
\sum_{i=n_k+1}^{n_{k+1}}
\left|\xb_i-\widehat{\xb}_{i,k}^{(\theta)}\right|_2^2. \vspace*{-5pt}
\end{equation}
Averaging across folds gives the overall cross-validation error \vspace*{-5pt}
\begin{equation}\label{eq:cv-average-error}
\small \mathrm{CV}(\theta)
=
\frac{1}{\mathsf{K}_{\mathrm{CV}}-1}
\sum_{k=1}^{\mathsf{K}_{\mathrm{CV}}-1}\mathrm{CV}_k(\theta). \vspace*{-5pt}
\end{equation}
We then select the tuning parameters that minimize this error: \vspace*{-5pt}
\begin{equation}\label{eq:cv-parameter-choice}
\small \widehat{\theta}
=
(\widehat b,\widehat c,\widehat\lambda_n)
\in
\operatorname*{arg\,min}_{\theta\in\mathcal G}
\mathrm{CV}(\theta). \vspace*{-5pt}
\end{equation}
If multiple candidates attain the minimum, we choose the one with
the smallest $b$, then the smallest $c$, and finally the smallest
$\lambda_n$. Using the selected tuning parameters, we refit the
model to the full series and use the resulting coefficient estimates
in the subsequent analysis.

\section{Classification of Multivariate Time Series}\label{sec_classification}
We now use the estimated time-varying VAR coefficients from Section~\ref{sec_matrixcoefficients} to construct features for classifying multivariate time series. The structural approximation in Theorem~\ref{thm_approximationtheory} motivates this representation of temporal dependence. Our classifier focuses on variation in the coefficient functions over time, with EEG classification as the motivating application.

Consider a labeled training sample consisting of two classes: \vspace*{-5pt}
\begin{equation}\label{eq_timeseriesclass}
\small \mathcal C_0=\bigl\{\{\xb_i^\ell\}_{i=1}^{n_\ell}\bigr\}_{\ell=1}^{\mathsf m_1},
\qquad
\mathcal C_1=\bigl\{\{\yb_i^\ell\}_{i=1}^{m_\ell}\bigr\}_{\ell=1}^{\mathsf m_2}. \vspace*{-5pt}
\end{equation}
Each time series is one classification observation, with values in
$\mathbb R^r$. Given a new series
$\{\mathbf z_i\}_{i=1}^{n_{\mathrm{new}}}$, our goal is to assign it
to class $0$ or class $1$. For convenience, we index the pooled
training series by $\ell=1,\ldots,\mathsf m_1+\mathsf m_2$,
write $l_\ell\in\{0,1\}$ for their class labels, and define
$\mathcal I_s=\{\ell:l_\ell=s\}$ for $s\in\{0,1\}$.

We first explain how to construct features from the VAR coefficient
estimates obtained in Section~\ref{sec_matrixcoefficients} in Section~\ref{sec_f1}.
We then use the resulting features to build a threshold-based
classifier in Section~\ref{sub_classificationprocedure}.

\subsection{Features From Coefficient Variation}\label{sec_f1}
We fit a time-varying VAR model separately to each series using
the estimators in \eqref{eq:Ajhat-def} or \eqref{eq:ridge-Ahat},
with tuning parameters selected as described in
Section~\ref{sec:lag-basis-cv}. For a generic series, write
$\widehat{\Ab}_j(t)$ for the estimated lag-$j$ coefficient function,
covering both OLS and ridge estimation, and let $b$ denote its
selected lag order. For training series $\ell$, we include the
series index and write $\widehat{\Ab}_{\ell,j}(t)$.

Our features capture the largest changes in the estimated coefficient
functions over time. Unlike an integrated measure, a maximum can
highlight a large change even when it occurs over a short interval,
making it appealing for detecting brief changes in EEG dynamics.
To quantify these changes in the coefficient matrices, we consider
the Frobenius, matrix $1$-, and matrix $\infty$-norms, indexed by
$\mathcal W=\{\F,1,\infty\}$. For each $w\in\mathcal W$ and $1 \leq j \leq b$, define \vspace*{-5pt}
\begin{equation}\label{eq:Dj}
\small D^{(w)}(j)
=
\sup_{t_1,t_2\in[0,1]}
\left\|
\widehat{\Ab}_j(t_1)-\widehat{\Ab}_j(t_2)
\right\|_w. \vspace*{-5pt}
\end{equation}
The feature $D^{(w)}(j)$ measures the largest temporal change in the
estimated lag-$j$ coefficient matrix under norm $w$.

\begin{remark}
Different matrix norms emphasize different patterns of coefficient
variation and thus enrich our feature construction. The Frobenius
norm captures changes across all entries and is useful when variation
is spread across multiple coordinates and their interactions. In
contrast, the matrix $1$-norm emphasizes the largest absolute column
sum, making it useful when changes are concentrated in the lagged
influence of one coordinate on several response coordinates. The
matrix $\infty$-norm emphasizes the largest absolute row sum and is
useful when changes are concentrated in the dependence of one response
coordinate on several lagged coordinates. These norms therefore
provide complementary summaries of changes in temporal dependence.

In practice, we select the norm automatically from $\mathcal W$
using the labeled training sample. For each candidate norm, we
compute the class medians of the resulting features and measure
within-class variability using the median absolute deviations.
The selection criterion is the absolute difference between the two
class medians divided by the root mean square of the two class-specific
median absolute deviations. We choose the norm that maximizes this
criterion, favoring features with a large between-class difference
relative to their within-class variability. This normalization also
accounts for differences in feature scale across norms, while the
use of medians reduces sensitivity to outliers. The selected norm
is kept fixed when classifying new series. The precise criterion,
including conventions for zero dispersion and ties, is given in
Section~C of our supplement.
\end{remark}

Given the features in \eqref{eq:Dj}, we aggregate them over the
upper portion of the fitted lag range: \vspace*{-20pt}
\begin{equation}\label{eq:agg_feature}
\small S^{(w)}
=
\max_{\max\{1,\lfloor b/2\rfloor\}\leq j\leq b}D^{(w)}(j). \vspace*{-1pt}
\end{equation}
This feature captures the strongest estimated temporal variation
among the selected lags. Following the feature-design strategy
in \cite{qian2025structural} for single-channel EEG analysis, we
focus on higher-order lags to capture information about the
covariance structure beyond short-lag dependence. Although the
VAR coefficients decay with the lag, their temporal variation
can still reveal differences between classes. In particular,
systematic differences that remain detectable at higher-order
lags, where the coefficients are typically smaller, may indicate
differences in temporal dependence that extend beyond the
dominant short-lag effects. This motivates the use of the upper
lag range as a source of discriminative features. Here, we
extend this construction to matrix-valued coefficient functions
and select the matrix norm using the training data.

\subsection{Threshold-Based Classification}\label{sub_classificationprocedure}

Using the features in \eqref{eq:agg_feature}, we construct a
threshold-based classifier. Let $\widehat w$ denote the norm selected
as described in Section~C of the supplement, and write
$S_\ell=S_\ell^{(\widehat w)}$ for the feature of training series
$\ell$ following (\ref{eq:agg_feature}). For each class $s\in\{0,1\}$, define \vspace*{-5pt}
\begin{equation}\label{eq_meandianfaturechoise}
\small \bar S_s=\operatorname{median}_{\ell\in\mathcal I_s}S_\ell. \vspace*{-5pt}
\end{equation}
These class medians determine the direction of the classification
rule: smaller feature values are assigned to the class with the
smaller median, and larger values to the other class. Specifically,
set $c_-=0$ if $\bar S_0\leq\bar S_1$ and $c_-=1$ otherwise, and
let $c_+=1-c_-$. This convention also resolves the case of equal
class medians.

We then choose the classification threshold using the training
sample. Let $\{\tau_m\}_{m=1}^M$ be an increasing grid of candidate
thresholds spanning the observed training-feature range. For each
candidate $\tau_m$, define \vspace*{-1pt}
\begin{equation}\label{eq:yhat_m}
\small \widehat l^{(m)}(S_\ell)
=
\begin{cases}
c_-, & S_\ell<\tau_m,\\
c_+, & S_\ell\geq\tau_m. \vspace*{-1pt}
\end{cases}
\end{equation}
We select the threshold that maximizes training classification
accuracy: \vspace*{-1pt}
\begin{equation}\label{eq:eta_hat}
\small \widehat\vartheta
\in
\operatorname*{arg\,max}_{\tau_m:\,1\leq m\leq M}
\frac{1}{\mathsf m_1+\mathsf m_2}
\sum_{\ell=1}^{\mathsf m_1+\mathsf m_2}
\mathbf 1\!\left\{\widehat l^{(m)}(S_\ell)=l_\ell\right\}. \vspace*{-1pt}
\end{equation}
If several thresholds attain the maximum, we choose the smallest
one. Thus, the class medians determine the direction of the rule,
while the training accuracy determines its cutoff.

For a new time series, we apply the same preprocessing, VAR
estimation, and feature-construction procedure, retaining the
selected input coordinates, and norm $\widehat w.$ Let $S_{\mathrm{new}}$ denote the resulting
feature. Using the classification direction and threshold learned
from the training sample, we assign the label \vspace*{-1pt}
\begin{equation}\label{eq:yhat_new}
\small \widehat l_{\mathrm{new}}
=
\begin{cases}
c_-, & S_{\mathrm{new}}<\widehat\vartheta,\\
c_+, & S_{\mathrm{new}}\geq\widehat\vartheta.
\end{cases} \vspace*{-1pt}
\end{equation}

\section{Numerical Simulations}\label{sec_neumreicalsimulations}

In this section, we use numerical simulations to evaluate the
classification procedure proposed in Section~\ref{sec_classification}.
Motivated by EEG applications, we consider several models that
generate synthetic multichannel time series. The simulation
settings are described in Section~\ref{sec_simulations}, and the
results are presented and discussed in
Section~\ref{sec_neumreicalresults}. To assess the performance of our method, denoted as
\texttt{Proposed}, we compare it with several methods for
multivariate time series classification. We compare the proposed method with 11 competing methods in three
categories: (i) convolution-based methods, including
\texttt{MultiRocket} \citep{tan2022multirocket}, the random
convolutional kernel transform (\texttt{Rocket})
\citep{dempster2020rocket}, and the \texttt{Arsenal} ensemble
\citep{middlehurst2021hivecote2}; (ii) transformation- and
feature-based methods, including the shapelet transform
(\texttt{Shapelet})
\citep{hills2014shapelet},
the discrete wavelet transform (\texttt{DWT})
\citep{mallat1989theory}, the supervised time series forest
(\texttt{STSForest}) \citep{cabello2020fast}, and feature-based
logistic regression (\texttt{FLogistic}); and (iii) deep learning
methods, including a convolutional neural network (\texttt{TimeCNN})
\citep{yang2015deepcnn},
a recurrent neural network with long short-term memory (LSTM)
units (\texttt{TimeRNN}) \citep{hochreiter1997lstm}, a multichannel
LSTM with multi-head attention (\texttt{MultiChannelLSTM}), and
a classification adaptation of \texttt{Crossformer}
\citep{zhang2023crossformer}.

\subsection{Simulation Setup}\label{sec_simulations}
In order to align with the EEG generation process, we synthetically generate 19-channel EEG recordings as epochs sampled at $256$ Hz over 4-second windows. That is, under the setup in (\ref{eq_timeseriesclass}), we set $r=19,$ $n_{\ell_1}=m_{\ell_2}=1024$ for all $1 \leq \ell_1 \leq \mathsf{m}_1$ and $1 \leq \ell_2 \leq \mathsf{m}_2.$

For the two classes of time series, we adopt a unified modeling framework with class-specific coefficients. In particular, we consider several multivariate locally stationary processes for both classes $\mathcal{C}_0$ and $\mathcal{C}_1$ in (\ref{eq_timeseriesclass}). Specifically, for $1 \leq i \leq \mathsf{n}=1024,$ all $1 \leq \ell_1 \leq \mathsf{m}_1,$ and all $1 \leq \ell_2 \leq \mathsf{m}_2,$ we consider the following four models:
\begin{enumerate}
\item[Model I]: \vspace*{-5pt}
\begin{equation}\small \label{eq_classcoefficientssetup2}
\xb_i^{\ell_1}
= \sum_{j=1}^{\mathsf{p}} \bm{A}_j^{(0)}(i/\mathsf{n}) \, \bm{\epsilon}_{i-j}^{\ell_1} + \bm{\epsilon}^{\ell_1}_i,
\quad \text{and} \quad
\yb_i^{\ell_2}
= \sum_{j=1}^{\mathsf{p}} \bm{A}_j^{(1)}(i/\mathsf{n}) \, \bm{\eta}_{i-j}^{\ell_2} + \bm{\eta}^{\ell_2}_i, \vspace*{-5pt}
\end{equation}
\item[Model II]:  \vspace*{-5pt}
\begin{equation}\label{eq_classcoefficientssetup}
\small \xb_i^{\ell_1}
= \sum_{j=1}^{\mathsf{p}} \bm{A}_j^{(0)}(i/\mathsf{n}) \, \xb_{i-j}^{\ell_1} + \bm{\epsilon}^{\ell_1}_i,
\quad \text{and} \quad
\yb_i^{\ell_2}
= \sum_{j=1}^{\mathsf{p}} \bm{A}_j^{(1)}(i/\mathsf{n}) \, \yb_{i-j}^{\ell_2} + \bm{\eta}^{\ell_2}_i, \vspace*{-5pt}
\end{equation}
\item[Model III]:  \vspace*{-5pt}
\begin{equation}\label{eq_classcoefficientssetup3}
\small \xb_i^{\ell_1}
= \sum_{j=1}^{\mathsf{p}} \bm{A}_j^{(0)}(i/\mathsf{n}) \, \xb_{i-j}^{\ell_1} + \bm{\epsilon}^{\ell_1}_i,
\quad \text{and} \quad
\yb_i^{\ell_2}
= \sum_{j=1}^{\mathsf{p}} \bm{A}_j^{(1)}(i/\mathsf{n}) \, \bm{\eta}_{i-j}^{\ell_2} + \bm{\eta}^{\ell_2}_i, \vspace*{-5pt}
\end{equation}
\item[Model IV]:  \vspace*{-5pt}
\begin{equation}\label{eq_classcoefficientssetup4}
\small \xb_i^{\ell_1}
= \sum_{j=1}^{\mathsf{p}} \bm{A}_j^{(0)}(i/\mathsf{n}) \, (\mathrm{g}_j \circ \xb_{i-j}^{\ell_1}) + \bm{\epsilon}^{\ell_1}_i,
\quad \text{and} \quad
\yb_i^{\ell_2}
= \sum_{j=1}^{\mathsf{p}} \bm{A}_j^{(1)}(i/\mathsf{n}) \, (\mathrm{g}_j \circ \yb_{i-j}^{\ell_2}) + \bm{\eta}^{\ell_2}_i. \vspace*{-5pt}
\end{equation}
\end{enumerate}
where $\mathrm{g}_j$, $1 \leq j \leq \mathsf{p}$, are real-valued functions, and $\circ$ denotes the function being applied entrywise to the vector.

In other words, both classes follow 19-dimensional locally stationary processes with distinct matrix-valued coefficient functions and potentially different dependence structures, where the differences between the two classes are driven by $\mathsf{p}$ different components. In particular,
Model I considers two time-varying MA processes, Model II considers two time-varying VAR processes,  Model III considers one time-varying VAR process and one time-varying MA process, and Model IV considers two time-varying nonlinear VAR processes.

Throughout the simulations, we choose $\mathsf{p}=3.$ To construct these coefficients in (\ref{eq_classcoefficientssetup2})--(\ref{eq_classcoefficientssetup4}) and better match the data-generating process of multichannel EEG signals, we adopt the following setup for concreteness. For $s=0,1$, we set
$\bm{A}_j^{(s)}(t) := \bm{C}_j(t) + \bm{C}_j^{(s)}(t),$
where $\bm{C}_j$ represents the component shared across different events, modeling the common EEG dynamics, and $\bm{C}_j^{(s)}$ captures the class-specific component that characterizes whether the event is an annotated seizure event. To characterize the class-specific components, we consider the following two scenarios:
\begin{enumerate}
\item[Scenario (1)] {The class-specific component is constant over time for non-seizure events and varies sinusoidally for seizure events.}
\item[Scenario (2)] {The class-specific component varies throughout the recording for non-seizure events and is localized around the midpoint for seizure events.}
\end{enumerate}
 All results are based on 500 repetitions. Section~B.3 of the supplement gives the innovation distributions, the coefficient functions for both scenarios, and the parameter values.

\subsection{Numerical Results}\label{sec_neumreicalresults}
In this section, we report the simulation results based on the setup described in Section~\ref{sec_simulations}. To generate different classes of time series as in (\ref{eq_timeseriesclass}), we simulate $3000$ time series according to (\ref{eq_classcoefficientssetup2})--(\ref{eq_classcoefficientssetup4}). For training and testing, we adopt the standard 70--30 split, with $70\%$ used for training and $30\%$ for testing. We consider the following two setups in terms of balancing.
\begin{enumerate}
\item[(1).] Balanced setup. For the training dataset in (\ref{eq_timeseriesclass}), we set $\mathsf{m}_1 = \mathsf{m}_2 = 1050$. For the testing dataset, 450 observations are drawn from class zero and 450 from class one.
\item[(2).] Unbalanced setup. For the training dataset in (\ref{eq_timeseriesclass}), we set $\mathsf{m}_1 =1575,  \mathsf{m}_2 = 525$. Similarly, for the testing dataset, 675 observations are drawn from class zero and 225 from class one.
\end{enumerate}

We report the results for Model~I in
\eqref{eq_classcoefficientssetup2} under both scenarios, considering
balanced and unbalanced class sizes. Results for the remaining
settings are provided in
Section~B of the supplement
and lead to similar conclusions. For our proposed method, we use Legendre polynomials as the
orthogonal sieve basis. Other choices of basis yield similar results.

Table~\ref{tab:simulation-model-II} compares all methods under
balanced and unbalanced class sizes for Scenario (1). \texttt{STSForest} and
\texttt{TimeCNN} achieve nearly perfect accuracy and F1 scores
in both settings. \texttt{Proposed} also performs strongly,
with accuracy and F1 scores of 0.991 and 0.991 in the balanced
setting, and 0.993 and 0.986 in the unbalanced setting, placing
it ahead of all remaining competitors. \texttt{Arsenal} is the
closest competitor, maintaining high accuracy in both settings,
although its F1 score decreases from 0.984 to {0.971} under class
imbalance. \texttt{MultiRocket} achieves accuracy above 0.92
in both settings, but its F1 score falls from 0.928 to 0.853.
\texttt{Rocket} and \texttt{DWT} perform less well overall;
their accuracy increases under class imbalance, while their
F1 scores decrease to 0.579 and 0.657, respectively.
\texttt{TimeRNN}, \texttt{Crossformer}, and
\texttt{MultiChannelLSTM} achieve accuracy close to 0.50 in
the balanced setting and 0.750 in the unbalanced setting,
but all three have an F1 score of zero in the latter.
This contrast highlights the importance of considering F1
alongside accuracy when class sizes are unequal. In addition, \texttt{Shapelet} performs poorly in both settings, with an
accuracy of 0.527 and an F1 score of 0.522 in the balanced
setting. Under class imbalance, its accuracy increases to
0.739, but its F1 score drops to 0.071, indicating limited
ability to identify the positive class. \texttt{FLogistic}
performs better, achieving accuracy and F1 scores
of 0.877 in the balanced setting, and 0.901 and 0.791,
respectively, in the unbalanced setting. Overall,
\texttt{Proposed} delivers consistently high performance with
small standard deviations across repetitions in both settings.

\begin{table}[!ht]
\centering
\caption{Simulation results for Model~I under Scenario~(1): mean accuracy and F1 score over 500 replications, with their standard deviations (in parentheses).}
\label{tab:simulation-model-II}
\small
\begin{tabular}{@{}lcccc@{}}
\toprule
& \multicolumn{2}{c}{Balanced} & \multicolumn{2}{c}{Unbalanced} \\
\cmidrule(lr){2-3}\cmidrule(l){4-5}
Method & Accuracy & F1 & Accuracy & F1 \\
\midrule
\texttt{Proposed} & 0.991 (0.003) & 0.991 (0.003) & 0.993 (0.003) & 0.986 (0.005) \\
\texttt{Shapelet} & 0.527 (0.022) & 0.522 (0.025) & 0.739 (0.007) & 0.071 (0.035)\\
\texttt{FLogistic} & 0.877 (0.011) & 0.877 (0.011) & 0.901 (0.009) & 0.791 (0.021)\\
\texttt{STSForest} & 1.000 (0.000) & 1.000 (0.000) & 1.000 (0.001) & 0.999 (0.001) \\
\texttt{MultiRocket} & 0.922 (0.012) & 0.928 (0.010) & 0.924 (0.012) & 0.853 (0.019) \\
\texttt{Arsenal} & 0.984 (0.004) & 0.984 (0.004) & {0.986} (0.004) & {0.971} ({0.009}) \\
\texttt{TimeCNN} & 1.000 (0.002) & 1.000 (0.001) & 0.997 ({0.013}) & {0.992} ({0.047}) \\
\texttt{Rocket} & 0.751 (0.025) & 0.753 (0.028) & 0.802 (0.019) & 0.579 (0.040) \\
\texttt{DWT} & 0.799 (0.014) & 0.802 (0.012) & 0.843 (0.010) & 0.657 (0.024) \\
\texttt{TimeRNN} & 0.503 (0.015) & 0.496 (0.146) & 0.750 (0.000) & 0.000 (0.000) \\
\texttt{Crossformer} & 0.500 (0.003) & 0.309 (0.334) & 0.750 (0.000) & 0.000 (0.000) \\
\texttt{MultiChannelLSTM} & 0.500 ({0.003}) & {0.323} ({0.334}) & 0.750 (0.000) & 0.000 (0.000) \\
\bottomrule
\end{tabular}
\end{table}

Table~\ref{tab:simulation2-model-II} shows that \texttt{Proposed}
achieves the highest mean accuracy and F1 score in both settings
under Scenario~(2). In the balanced setting, its accuracy and F1
score are both 0.978, compared with 0.955 for both measures
for \texttt{TimeCNN}, the closest competitor. Under class
imbalance, \texttt{Proposed} maintains an accuracy of 0.971 and
an F1 score of 0.938, exceeding the corresponding values of
0.967 and 0.926 for \texttt{TimeCNN}, with smaller standard
deviations on both metrics.

The remaining methods perform substantially less well. In the
balanced setting, \texttt{STSForest}, \texttt{MultiRocket},
\texttt{Arsenal}, and \texttt{TimeRNN} achieve accuracies between
0.577 and 0.619, while \texttt{Rocket}, \texttt{DWT},
\texttt{Crossformer}, \texttt{Shapelet}, \texttt{FLogistic}, and \texttt{MultiChannelLSTM} remain close
to 0.50. Under class imbalance, these ten methods attain
accuracies between 0.672 and 0.752 but F1 scores no higher than
0.329, highlighting their limited ability to identify the
positive class. Although \texttt{TimeCNN} remains competitive,
the additional experiments in
Section~B.2 of the supplement
show that its performance deteriorates rapidly as noise increases,
whereas \texttt{Proposed} remains comparatively robust over the
noise levels considered.

\begin{table}[!ht]
\centering
\caption{Simulation results for Model~I under Scenario~(2): mean accuracy and F1 score over 500 replications, with their standard deviations (in parentheses).}
\label{tab:simulation2-model-II}
\small
\begin{tabular}{@{}lcccc@{}}
\toprule
& \multicolumn{2}{c}{Balanced} & \multicolumn{2}{c}{Unbalanced} \\
\cmidrule(lr){2-3}\cmidrule(l){4-5}
Method & Accuracy & F1 & Accuracy & F1 \\
\midrule
\texttt{Proposed} & 0.978 (0.008) & 0.978 (0.008) & 0.971 (0.011) & 0.938 (0.024) \\
\texttt{Shapelet}  & 0.500 (0.017) & 0.501 (0.019) & 0.738 (0.005) & 0.038 (0.019) \\
\texttt{FLogistic} & 0.541 (0.022) & 0.540 (0.024) & 0.750 (0.001) & 0.002 (0.007) \\
\texttt{STSForest} & 0.619 (0.021) & 0.614 (0.022) & 0.752 (0.003) & 0.030 (0.039) \\
\texttt{MultiRocket} & 0.590 (0.023) & 0.589 (0.025) & 0.736 (0.011) & 0.202 (0.041) \\
\texttt{Arsenal} & 0.577 (0.022) & 0.577 (0.024) & 0.718 (0.012) & 0.235 (0.037) \\
\texttt{TimeCNN} & 0.955 (0.007) & 0.955 (0.007) & 0.967 (0.026) & 0.926 (0.065) \\
\texttt{Rocket} & 0.520 (0.017) & 0.520 (0.019) & 0.693 (0.011) & 0.183 (0.031) \\
\texttt{DWT} & 0.502 (0.016) & 0.500 (0.019) & 0.733 (0.007) & 0.063 (0.024) \\
\texttt{TimeRNN} & 0.577 (0.075) & 0.578 (0.076) & 0.672 (0.048) & 0.329 (0.088) \\
\texttt{Crossformer} & 0.500 (0.002) & 0.357 (0.333) & 0.750 (0.000) & 0.000 (0.000) \\
\texttt{MultiChannelLSTM} & 0.511 (0.031) & 0.414 (0.276) & 0.734 (0.026) & 0.105 (0.127) \\
\bottomrule
\end{tabular}
\end{table}

Taken together, the results across both scenarios demonstrate
the consistently strong performance of \texttt{Proposed}.
While some competitors perform better under Scenario~(1),
\texttt{Proposed} achieves the best mean results under
Scenario~(2) in both balanced and unbalanced settings.
Its performance under class imbalance and increased noise
further supports the usefulness of time-varying VAR coefficient
features for multivariate time series classification.

\section{Applications to Multichannel EEG Classification}
\label{sec:siena-eeg}

In this section, we apply the VAR classification method described
in Section~\ref{sec_classification} to distinguish seizure from
non-seizure events in a highly imbalanced multichannel scalp EEG
dataset. We describe the dataset and preprocessing in
Section~\ref{subsec:data}, then present the classification results
and comparisons with other methods in Section~\ref{sub_results}.
{Section~\ref{subsec:eeg-dynamics} interprets EEG dynamics.}

\subsection{Description of the Datasets}
\label{subsec:data}

We use the Siena Scalp EEG Database, a publicly available dataset hosted by PhysioNet \citep{EEG,detti2020eeg}. The data were collected by the Unit of Neurology and Neurophysiology at the University of Siena, Italy, for the development of noninvasive monitoring systems for epileptic seizure prediction. The dataset contains approximately 128 hours of continuous EEG recordings from 14 epilepsy patients, with 47 clinically annotated seizure events. For consistency across recordings, we focus on the 19 EEG
channels common to all 14 patients. These channels correspond
to the electrode locations in the international 10--20 system,
as illustrated in Figure~\ref{fig:original-eeg}, and were
recorded at a sampling rate of 512~Hz.

For the classification task, we construct a binary label for each time segment: class~1 denotes seizure events and class~0 denotes non-seizure events. Since all subjects are epilepsy patients, the goal is not to distinguish healthy versus diseased individuals. Instead, we aim to determine whether a given multichannel EEG
segment corresponds to a seizure or a non-seizure event.

We initially identify 47 annotated seizure events {and exclude one in \texttt{PN00-3}
because its annotated end time falls beyond the end of the
recording, likely due to a typographical error in the annotation.
For each of the remaining 46 seizure events, we randomly select three non-seizure events from the same EEG recording and matched to the annotated seizure duration.} {We include the minute before onset only in seizure events,
as changes in EEG patterns may be detectable before clinical seizure onset
\citep{minasyan2010patient}.} Our scientific interest extends beyond characterizing EEG
dynamics during seizures to understanding how these dynamics
evolve as the recording transitions into ictal activity.
Including the preictal interval allows our method to capture
changes in both temporal and cross-channel dependence during
this transition. The analysis thus includes {46} seizure events and {138} non-seizure events. Each event is
represented as a 19-dimensional multivariate time series with
a duration ranging from 5 to {211} seconds.
{Further details on event construction and
sampling are provided in Section~C.2 of the supplement.}

During preprocessing, each EEG recording is downsampled from 512 to 256~Hz using FFT-based resampling with anti-aliasing filtering in MNE-Python \cite{GramfortEtAl2013a}. Amplitudes are then clipped to $\pm800\,\mu\mathrm{V}$, and each event is resampled to a common length of {512 observations per channel} using the Fourier method implemented in SciPy \cite{2020SciPy-NMeth}. Finally, each channel within each event is normalized by subtracting its mean and dividing by its standard deviation.

\subsection{Analysis Results and Comparisons with Existing Methods}\label{sub_results}

\begingroup
\renewcommand{\ULthickness}{0.7pt}
\setlength{\intextsep}{13pt plus 2pt minus 2pt}

In this section, we evaluate the proposed method for distinguishing
seizure from non-seizure events and compare its performance with
that of competing methods across 100 random event-level splits of
the Siena EEG data into training and test sets. Further details
on the evaluation procedure are provided in Section~C.2 of the
supplement.

\begin{table}[!htbp]
\centering
\captionsetup{font={small}}
\caption[Classification performance over 100 random splits of the Siena EEG data]{Classification performance over 100 random splits of the Siena EEG
data. Entries are means (sample standard deviations), with the
highest means in bold. F1 scores treat seizure events as the positive class.}
\label{tab:methods}
\small
\begin{tabular*}{\linewidth}{@{\extracolsep{\fill}}lccc@{}}
\toprule
Method & Accuracy & F1 score & Seizure detection rate \\
\midrule
\texttt{Proposed}         & \textbf{0.908} (0.023) & \textbf{0.812} (0.047) & \textbf{0.794} (0.081) \\
\texttt{STSForest}        & 0.876 (0.028) & 0.691 (0.092) & 0.570 (0.117) \\
\texttt{MultiRocket}      & 0.842 (0.041) & 0.668 (0.092) & 0.643 (0.123) \\
\texttt{TimeCNN}          & 0.802 (0.039) & 0.346 (0.232) & 0.246 (0.185) \\
\texttt{Arsenal}          & 0.785 (0.035) & 0.490 (0.087) & 0.418 (0.095) \\
\texttt{Rocket}           & 0.713 (0.045) & 0.401 (0.104) & 0.397 (0.135) \\
\texttt{Shapelet}         & 0.722 (0.035) & 0.166 (0.112) & 0.118 (0.087) \\
\texttt{DWT}              & 0.736 (0.041) & 0.302 (0.106) & 0.235 (0.096) \\
\texttt{FLogistic}        & 0.746 (0.020) & 0.153 (0.101) & 0.098 (0.070) \\
\texttt{TimeRNN}          & 0.750 (0.000) & 0.000 (0.000) & 0.000 (0.000) \\
\texttt{Crossformer}      & 0.750 (0.002) & 0.003 (0.023) & 0.002 (0.014) \\
\texttt{MultiChannelLSTM} & 0.750 (0.000) & 0.000 (0.000) & 0.000 (0.000) \\
\bottomrule
\end{tabular*}
\end{table}

\begingroup
\clubpenalties 3 10000 10000 0
\widowpenalties 2 10000 0
{Table~\ref{tab:methods} shows that \texttt{Proposed} achieves
the highest mean accuracy, F1 score, and seizure detection rate
across the 100 random splits, at 0.908, {0.812}, and {0.794},
respectively. On average, it correctly classifies {58.13} of the
64 test events, including {12.71} of the 16 seizure events.
\texttt{STSForest} achieves the second-highest mean accuracy
of {0.876} and detects an average of {9.12} of the 16 seizure
events, resulting in a mean F1 score of {0.691}.} {\texttt{MultiRocket} detects an average of {10.29} seizure
events, compared with the {9.12} detected by \texttt{STSForest}.
However, it misclassifies an average of {4.39} non-seizure
events as seizures, resulting in a lower mean accuracy of {0.842} and a lower
mean F1 score of {0.668}.}

{\texttt{TimeCNN} achieves a mean accuracy of {0.802}, higher
than the {0.785} achieved by \texttt{Arsenal}. In contrast,
\texttt{Arsenal} achieves a mean seizure detection rate
of {0.418}, substantially higher than the {0.246} achieved
by \texttt{TimeCNN}.
The remaining methods perform substantially less well.
\texttt{Rocket} and \texttt{DWT} detect an average of {39.7}\% and {23.5}\% of seizure events, respectively, while
\texttt{Shapelet} and \texttt{FLogistic} detect only {11.8}\% and {9.8}\%.
\texttt{MultiChannelLSTM} and \texttt{TimeRNN} classify
every test event as non-seizure across all 100 random splits,
achieving a mean accuracy of 0.750 but zero F1 scores and
seizure detection rates. \texttt{Crossformer} exhibits
a similar pattern, classifying every test event as
non-seizure in {98} of the 100 random splits.}

\begin{figure}[!ht]
\centering
\captionsetup{font={small},width=0.88\linewidth,skip=3pt}
\includegraphics[height=350pt,trim=0 5bp 0 0,clip,keepaspectratio]%
  {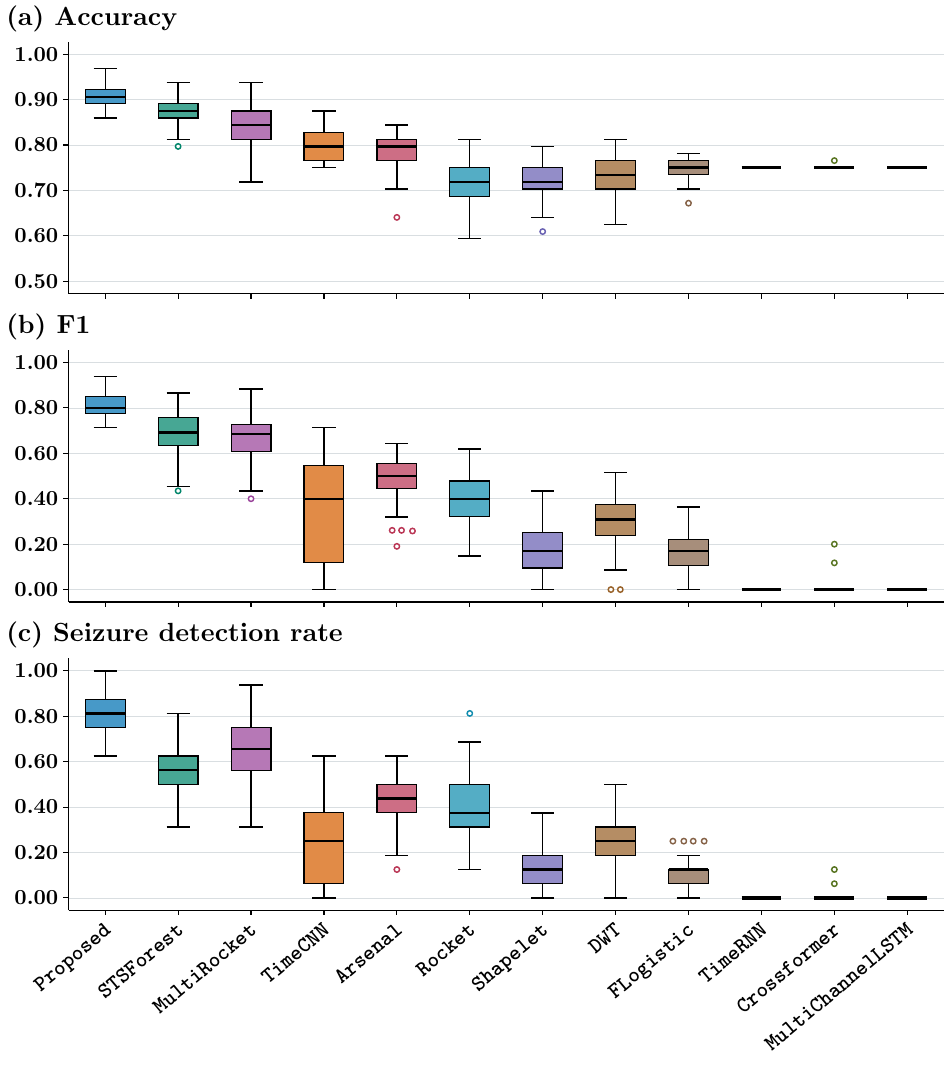}
\caption[Boxplots of classification performance across 100 random splits of the Siena EEG data]{{Boxplots of classification performance across 100 random splits
of the {184} Siena EEG events: (a) accuracy; (b) F1 score; and
(c) seizure detection rate.}}
\label{fig:siena-splits}
\end{figure}

\hyphenpenalty=1000
{Figure~\ref{fig:siena-splits} presents the distributions of
(a) classification accuracy, (b) F1 score, and (c) seizure
detection rate for all 12 methods across the 100 random splits.
As shown in Figure~\ref{fig:siena-splits}(a), \texttt{Proposed}
maintains high classification accuracy with relatively little
variation across splits. It achieves the highest accuracy
among all methods in {70} of the 100 random splits and ties
for first place in another {15}. Moreover, its accuracy has
a standard deviation of {0.023}, smaller than the {0.028} of
\texttt{STSForest}, which achieves the second-highest mean
accuracy.}

{Figure~\ref{fig:siena-splits}(b) shows that \texttt{Proposed} maintains consistently high F1 scores across the 100 random splits. It achieves the highest F1 score in {84} splits and ties for first place in another {three}. Moreover, its F1
score has a standard deviation of {0.047}, substantially smaller
than the {0.092} of \texttt{STSForest}, which achieves the
second-highest mean F1 score. Particularly noteworthy is
that the first quartile of the F1 scores for \texttt{Proposed}
is 0.774, exceeding the third quartile of every competing
method, the highest of which is {0.759} for \texttt{STSForest}. Figure~\ref{fig:siena-splits}(c) demonstrates the
advantage of \texttt{Proposed} in seizure detection. Specifically, it
achieves the highest seizure detection rate in {76} splits and ties for first place in another {17}. In particular,
\texttt{Proposed} correctly identifies at least 12 of the
16 seizure events in {81} splits, whereas \texttt{MultiRocket}
and \texttt{STSForest} achieve this level of detection in
{31} and {10} splits, respectively. Moreover, the median number
of seizure events detected by \texttt{Proposed} is 13, { exceeding the highest
median among all competing methods, which is 10.5 for
\texttt{MultiRocket}.}
}

{These results highlight the importance of evaluating seizure
detection alongside overall classification accuracy in an
imbalanced dataset. Across the 100 random splits,
\texttt{Proposed} combines high classification accuracy with
strong seizure detection performance, correctly identifying
approximately 13 of the 16 seizure events on average while {averaging 2.58 false positives per test set.} For further discussion, see Remarks D.2 and D.3 of the supplement. }

{These findings are encouraging, although further validation
on larger, independent datasets is needed before broader
clinical conclusions can be drawn. We next examine which
aspects of the multichannel EEG recordings help distinguish
seizure from non-seizure events.}

\par\endgroup

\endgroup

\FloatBarrier

\subsection[Interpreting Multichannel EEG Dynamics]{Interpreting Multichannel EEG Dynamics}
\label{subsec:eeg-dynamics}

In this section, we examine how changes in lagged dependence
help distinguish seizure from non-seizure events. We use one of the 100 random splits for illustration.

\begin{figure}[H]
\centering
\captionsetup{font={small},skip=4pt}
\includegraphics[width=\linewidth]{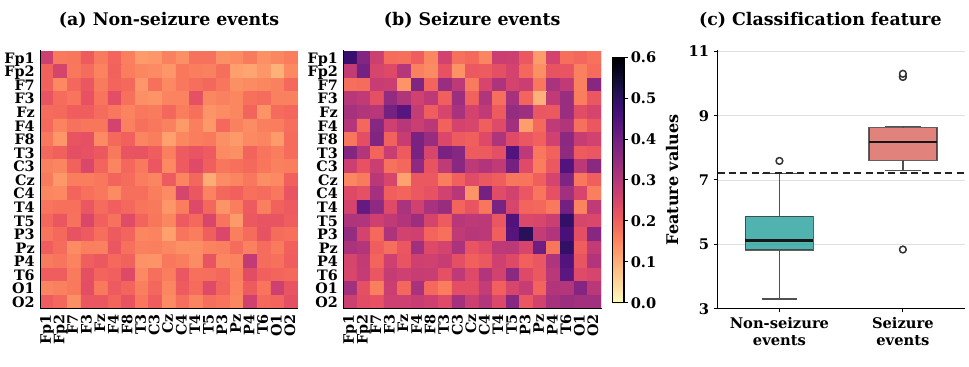}
\caption[Multichannel EEG dynamics and classification features in split 63]{%
Siena EEG dynamics in one split. Median absolute changes in VAR
coefficients across (a) {90} non-seizure and (b) {30} seizure events
in the training set. Darker colors indicate larger changes on a
common scale. (c) Boxplots of $S$ for 48 non-seizure and 16 seizure
events in the test set. The dashed line marks the training
threshold of {$7.207$}.}
\label{fig:eeg-dynamics}
\end{figure}

Figure~\ref{fig:eeg-dynamics}(a) and Figure~\ref{fig:eeg-dynamics}(b)
summarize changes in the estimated VAR coefficients for
non-seizure and seizure events in the training set, respectively.
For each training event, we select the lag and pair of time
points that maximize the Frobenius norm of the difference
between the corresponding estimated VAR coefficient matrices,
as in \eqref{eq:agg_feature}. This allows the timing and temporal scale of the most pronounced changes in dependence to vary across events. The Frobenius norm is selected
by the training criterion in (C.2) of the supplement.
Each entry represents the median absolute change in the
corresponding coefficient across events in the same class.
The diagonal entries summarize changes in how each channel
depends on its own past, whereas the off-diagonal entries
summarize changes in its dependence on the past of other
channels. Median absolute changes in VAR coefficients are
larger for seizure events in all 19 diagonal entries and {312} of the 342 off-diagonal entries.

\setlength{\intextsep}{5pt}

The feature $S$ in \eqref{eq:agg_feature} combines these
changes across all channel pairs and measures the largest
temporal variation in the estimated VAR coefficient matrices.
Figure~\ref{fig:eeg-dynamics}(c) shows that seizure events
generally have larger feature values than non-seizure events
in the test set, with some overlap between the two distributions.
The median of $S$ is {8.17} for seizure events and {5.12} for
non-seizure events. The classification threshold of {7.207}
lies between the upper quartile of {5.87} for non-seizure
events and the lower quartile of {7.60} for seizure events. These findings suggest that the distinction between seizure and
non-seizure events extends beyond changes in the temporal dynamics
of individual EEG channels. In particular, the larger coefficient
changes observed across most channel pairs suggest that seizure
events also exhibit more pronounced variation in cross-channel
dependence. The widespread nature of these differences is consistent
with the selection of the Frobenius norm, which aggregates changes
across the entire coefficient matrix. Although these statistical
relationships should not be interpreted as direct physiological
connections between brain regions, they provide an interpretable
description of how multichannel EEG dynamics differ between seizure
and non-seizure events.

\FloatBarrier

\section*{Disclosure statement}\label{sec_disclosure}

The authors declare no conflicts of interest.

\section*{Declaration of generative AI use} \label{sec_ai_use}

\begin{spacing}{1.75}
\noindent
The authors developed the methodology and underlying technical ideas
presented in this paper. They used ChatGPT (OpenAI, GPT-6.2) to assist
with proofreading, language editing, and formatting, as well as to check
mathematical derivations and develop code for the numerical experiments.
The authors reviewed and verified all AI-assisted content and code for
originality and accuracy and examined the applicable terms of use to
ensure their suitability for publication. The authors take full
responsibility for the entire manuscript, including its references.
\end{spacing}

\clearpage
\appendix
\numberwithin{table}{section}
\numberwithin{figure}{section}
\renewcommand*{\theHtable}{supp.\Alph{section}.\arabic{table}}
\renewcommand*{\theHfigure}{supp.\Alph{section}.\arabic{figure}}
\pdfbookmark[0]{Supplementary Material}{supplement}
\begingroup
\spacingset{1}
\begin{center}
  {\LARGE\bfseries Supplementary Material for\\
  ``\papertitle''\par}
  \bigskip
  {\large Xiucai Ding\textsuperscript{1}, Chen Qian\textsuperscript{2}
  and Jeffrey Wang\textsuperscript{1}\par}
  \medskip
  {\small
  \textsuperscript{1}Department of Statistics and Data Science,
  University of California, Davis, Davis, CA 95616\par
  \textsuperscript{2}Department of Mathematics,
  University of California, Davis, Davis, CA 95616\par}
\end{center}
\endgroup
\bigskip

\spacingset{1.8}

{
This supplement presents a summary of commonly used notation
in Section~\ref{sec_summaryofnotations},
additional numerical results in
Section~\ref{sec_appedix_additionaresultsnuemeical},
further implementation details in
Section~\ref{sec_append_additionalsimu},
and additional discussion in
Section~\ref{sec_additionaldiscussion}.
Technical preliminaries and proofs are provided in
Sections~\ref{sec_techinicalpreparation}--\ref{sec_proof31}.
}

\section{Summary of Commonly Used Notations}\label{sec_summaryofnotations}

\begin{longtable}{@{}p{0.30\textwidth}p{0.66\textwidth}@{}}
\caption{Commonly used notation.}\label{tab:general-notation}\\
\toprule
Notation & Meaning \\
\midrule
\endfirsthead
\toprule
Notation & Meaning \\
\midrule
\endhead
\bottomrule
\endfoot
$n$, $r$ & Number of observations in a series and number of coordinates, respectively. \\
$i$, $\ell$ & Time index within a series and index of a series in the classification sample, respectively. \\
$j$, $h$, $t$ & Autoregressive lag, covariance lag, and rescaled time $t\in[0,1]$, respectively. \\
$\xb_i$, $\mathbf{G}(t,\mathcal F_i)$ & Observed vector at time $i$ and its physical representation, with $\xb_i=\mathbf{G}(i/n,\mathcal F_i)$ in (2.1). \\
$\varepsilon_i$, $\mathcal F_i$ & I.i.d.\ driving innovation and innovation history $\mathcal F_i=(\ldots,\varepsilon_{i-1},\varepsilon_i)$ in (2.1). \\
$\bm{\epsilon}_i$ & Prediction error appearing in the VAR approximation in (2.8). \\
$\Gamma(t,h)$, $\gamma_{\alpha,\beta}(t,h)$ & Local lag-$h$ covariance matrix and its $(\alpha,\beta)$ entry in (2.5). \\
$d$, $C^d([0,1])$ & Smoothness order and the space of functions with continuous derivatives through order $d$. \\
$|\mathbf v|_2$, $\|\mathbf v\|_q$ & Euclidean norm and random-vector moment norm $\bigl(\mathbb E\sum_{\alpha=1}^r|v_\alpha|^q\bigr)^{1/q}$, respectively. \\
$\|\mathbf B\|$, $\|\mathbf B\|_\rF$ & Spectral norm and Frobenius norm of a matrix, respectively. \\
$\|\mathbf B\|_1$, $\|\mathbf B\|_\infty$ & Maximum absolute column sum and maximum absolute row sum, respectively. \\
$\lambda_{\min}(\mathbf B)$, $\lambda_{\max}(\mathbf B)$ & Smallest and largest eigenvalues of a symmetric or Hermitian matrix. \\
$I_p$, $\otimes$ & The $p\times p$ identity matrix and the Kronecker product. \\
$\Ab_j(t)$ & Time-varying lag-$j$ coefficient matrix in the structural VAR approximation in (2.8). \\
$b$, $c$, $\lambda_n$ & Fitted lag order, number of sieve basis functions, and ridge regularization parameter. \\
$\phi_k(t)$, $\Phi(t)$ & The $k$th sieve basis function and the basis vector $\Phi(t)=(\phi_1(t),\ldots,\phi_c(t))^\top$. \\
$\mathbf C_{j,k}$, $\Ab_{j,c}(t)$ & Sieve coefficient matrix and approximation $\Ab_{j,c}(t)=\sum_{k=1}^c\mathbf C_{j,k}\phi_k(t)$ in (3.2). \\
$\bm B$ & Block matrix collecting the sieve coefficients $\mathbf C_{j,k}$ over all fitted lags and basis functions in (3.8). \\
$\bm Z_i$, $\bm Z$ & Lagged sieve regressor vector and the design matrix with rows $\bm Z_i^\top$ in (3.5) and (3.6), respectively. \\
$\bm Y$, $\bm E$ & Response matrix and combined prediction-error and approximation-error matrix in $\bm Y=\bm Z\bm B^\top+\bm E$ in (3.7). \\
$\widehat{\Ab}_j(t)$, $\widehat{\Ab}^{\mathrm{ridge}}_j(t)$ & OLS and ridge estimates of the lag-$j$ coefficient function in (3.10) and (3.12), respectively. \\
$\theta$, $\mathcal G$, $\Lambda$ & Tuning triple $\theta=(b,c,\lambda_n)$, candidate grid, and candidate set of ridge parameters. \\
$\mathsf K_{\mathrm{CV}}$, $n_k$ & Number of consecutive cross-validation blocks and endpoint of block $k$. \\
$\mathrm{CV}_k(\theta)$, $\mathrm{CV}(\theta)$ & Prediction error for fold $k$ and its average across folds. \\
$\mathcal C_0$, $\mathcal C_1$, $\mathsf m_1$, $\mathsf m_2$ & The two labeled training classes and their respective numbers of series. \\
$l_\ell$, $\mathcal I_s$ & Label of training series $\ell$ and index set $\mathcal I_s=\{\ell:l_\ell=s\}$ for class $s$. \\
$\mathcal W$, $\widehat w$ & Candidate matrix norms $\mathcal W=\{\rF,1,\infty\}$ and the norm selected from training data. \\
$D^{(w)}(j)$ & Largest temporal difference between estimated lag-$j$ coefficient matrices, measured using norm $w$ as in (4.2). \\
$S^{(w)}$, $S_\ell$ & Maximum of $D^{(w)}(j)$ over the upper fitted lag range, and the feature of series $\ell$ under the selected norm in (4.3). \\
$v_w$, $J_w$ & Combined within-class dispersion and standardized difference between the two class medians used for norm selection. \\
$c_-$, $c_+$ & Classes assigned to feature values below and at or above the classification threshold, respectively. \\
$\tau_m$, $\widehat\vartheta$ & Candidate classification threshold and threshold selected from training data in (4.6). \\
$S_{\mathrm{new}}$, $\widehat l_{\mathrm{new}}$ & Feature and predicted label of a new time series in (4.7). \\
\end{longtable}

\section{Additional Numerical Results}\label{sec_appedix_additionaresultsnuemeical}

\subsection{Additional Simulation Results for Section~5.2}

In this section, we supplement the results in
Section~5.2 with those for Models~II--IV
in (5.2)--(5.4).
These additional results lead to conclusions consistent with
the findings in the main text.
\begin{table}[p]
\centering
\caption{Simulation results for Model~II under Scenario~(1): mean accuracy and F1 score over 500 replications, with their standard deviations (in parentheses).}
\label{tab:simulation-model-I}
\small
\begin{tabular}{@{}lcccc@{}}
\toprule
& \multicolumn{2}{c}{Balanced} & \multicolumn{2}{c}{Unbalanced} \\
\cmidrule(lr){2-3}\cmidrule(l){4-5}
Method & Accuracy & F1 & Accuracy & F1 \\
\midrule
\texttt{Proposed} & 0.992 (0.003) & 0.992 (0.003) & {0.997} ({0.002}) & {0.994} ({0.004}) \\
\texttt{Shapelet} & 0.529 (0.022) & 0.525 (0.024) & 0.739 (0.007) & 0.073 (0.036)\\
\texttt{FLogistic} & 0.898 (0.010) & 0.898 (0.010) & 0.918 (0.009) & 0.829 (0.019)\\
\texttt{STSForest} & 1.000 (0.000) & 1.000 (0.000) & 1.000 (0.001) & 1.000 (0.001) \\
\texttt{MultiRocket} & 0.922 (0.012) & 0.924 (0.011) & 0.924 (0.011) & 0.856 (0.019) \\
\texttt{Arsenal} & 0.988 (0.004) & 0.988 (0.003) & 0.987 (0.004) & 0.973 (0.008) \\
\texttt{TimeCNN} & {1.000} ({0.003}) & 1.000 ({0.003}) & 0.998 (0.004) & 0.997 (0.008) \\
\texttt{Rocket} & 0.752 (0.027) & 0.748 (0.029) & 0.803 (0.020) & 0.583 (0.048) \\
\texttt{DWT} & 0.787 (0.014) & 0.783 (0.015) & 0.834 (0.012) & 0.624 (0.026) \\
\texttt{TimeRNN} & 0.503 (0.016) & 0.480 (0.146) & 0.750 (0.000) & 0.000 (0.000) \\
\texttt{Crossformer} & 0.501 (0.006) & 0.320 (0.335) & 0.750 (0.000) & 0.000 (0.000) \\
\texttt{MultiChannelLSTM} & 0.500 (0.001) & 0.396 (0.328) & 0.750 (0.000) & 0.000 (0.000) \\
\bottomrule
\end{tabular}
\end{table}

\begin{table}[p]
\centering
\caption{Simulation results for Model~III under Scenario~(1): mean accuracy and F1 score over 500 replications, with their standard deviations (in parentheses).}
\label{tab:simulation-model-III}
\small
\begin{tabular}{@{}lcccc@{}}
\toprule
& \multicolumn{2}{c}{Balanced} & \multicolumn{2}{c}{Unbalanced} \\
\cmidrule(lr){2-3}\cmidrule(l){4-5}
Method & Accuracy & F1 & Accuracy & F1 \\
\midrule
\texttt{Proposed} & 0.986 (0.004) & 0.986 (0.004) & 0.987 (0.004) & 0.973 (0.008) \\
\texttt{Shapelet} & 0.528 (0.020) & 0.524 (0.022) & 0.739 (0.007) & 0.068 (0.034)\\
\texttt{FLogistic} & 0.870 (0.011) & 0.869 (0.011) & 0.896 (0.010) & 0.781 (0.022)\\
\texttt{STSForest} & 1.000 (0.000) & 1.000 (0.000) & 1.000 (0.000) & 1.000 (0.001) \\
\texttt{MultiRocket} & 0.930 (0.010) & 0.932 (0.011) & 0.932 (0.010) & 0.875 (0.016) \\
\texttt{Arsenal} & 0.987 (0.004) & 0.987 (0.003) & 0.986 (0.004) & 0.971 (0.009) \\
\texttt{TimeCNN} & 1.000 (0.001) & 1.000 (0.001) & 0.997 ({0.013}) & {0.992} ({0.046}) \\
\texttt{Rocket} & 0.770 (0.025) & 0.767 (0.027) & 0.814 (0.018) & 0.604 (0.039) \\
\texttt{DWT} & 0.810 (0.013) & 0.807 (0.015) & 0.850 (0.011) & 0.679 (0.028) \\
\texttt{TimeRNN} & 0.502 (0.015) & 0.499 (0.139) & 0.750 (0.000) & 0.000 (0.000) \\
\texttt{Crossformer} & 0.501 (0.011) & 0.373 (0.334) & 0.750 (0.000) & 0.000 (0.000) \\
\texttt{MultiChannelLSTM} & 0.500 ({0.003}) & {0.332} ({0.333}) & 0.750 (0.000) & 0.000 (0.000) \\
\bottomrule
\end{tabular}
\end{table}

\begin{table}[p]
\centering
\caption{Simulation results for Model~IV under Scenario~(1): mean accuracy and F1 score over 500 replications, with their standard deviations (in parentheses).}
\label{tab:simulation-model-IV}
\small
\begin{tabular}{@{}lcccc@{}}
\toprule
& \multicolumn{2}{c}{Balanced} & \multicolumn{2}{c}{Unbalanced} \\
\cmidrule(lr){2-3}\cmidrule(l){4-5}
Method & Accuracy & F1 & Accuracy & F1 \\
\midrule
\texttt{Proposed} & {0.993} (0.003) & {0.993} (0.003) & {0.994} ({0.002}) & {0.988} ({0.005}) \\
\texttt{Shapelet} & 0.529 (0.021) & 0.525 (0.023) & 0.739 (0.006) & 0.068 (0.033)\\
\texttt{FLogistic} & 1.000 (0.000) & 1.000 (0.000) & 1.000 (0.000) & 1.000 (0.000)\\
\texttt{STSForest} & 1.000 (0.000) & 1.000 (0.000) & 1.000 (0.000) & 1.000 (0.000) \\
\texttt{MultiRocket} & 1.000 (0.000) & 1.000 (0.000) & 1.000 (0.000) & 1.000 (0.000) \\
\texttt{Arsenal} & 1.000 (0.000) & 1.000 (0.000) & 1.000 (0.000) & 1.000 (0.000) \\
\texttt{TimeCNN} & 1.000 (0.000) & 1.000 (0.000) & 1.000 (0.000) & 1.000 (0.000) \\
\texttt{Rocket} & 1.000 (0.000) & 1.000 (0.000) & 1.000 (0.000) & 1.000 (0.000) \\
\texttt{DWT} & 1.000 (0.000) & 1.000 (0.000) & 1.000 (0.000) & 1.000 (0.000) \\
\texttt{TimeRNN} & 0.991 (0.036) & 0.989 (0.039) & {0.961} ({0.086}) & {0.864} ({0.313}) \\
\texttt{Crossformer} & 1.000 (0.000) & 1.000 (0.000) & 1.000 (0.000) & 1.000 (0.000) \\
\texttt{MultiChannelLSTM} & 0.938 (0.162) & 0.908 (0.248) & {0.993} ({0.041}) & {0.973} ({0.162}) \\
\bottomrule
\end{tabular}
\end{table}

\begin{table}[p]
\centering
\caption{Simulation results for Model~II under Scenario~(2): mean accuracy and F1 score over 500 replications, with their standard deviations (in parentheses).}
\label{tab:simulation2-model-I}
\small
\begin{tabular}{@{}lcccc@{}}
\toprule
& \multicolumn{2}{c}{Balanced} & \multicolumn{2}{c}{Unbalanced} \\
\cmidrule(lr){2-3}\cmidrule(l){4-5}
Method & Accuracy & F1 & Accuracy & F1 \\
\midrule
\texttt{Proposed} & 0.983 (0.009) & 0.983 (0.009) & 0.976 (0.009) & 0.949 (0.020) \\
\texttt{Shapelet}  & 0.502 (0.015) & 0.502 (0.017) & 0.738 (0.005) & 0.040 (0.020) \\
\texttt{FLogistic} & 0.541 (0.024) & 0.541 (0.024) & 0.750 (0.000) & 0.001 (0.004) \\
\texttt{STSForest} & 0.625 (0.022) & 0.621 (0.024) & 0.753 (0.005) & 0.041 (0.047) \\
\texttt{MultiRocket} & 0.609 (0.025) & 0.609 (0.026) & 0.740 (0.012) & 0.218 (0.049) \\
\texttt{Arsenal} & 0.593 (0.024) & 0.594 (0.025) & 0.725 (0.013) & 0.258 (0.042) \\
\texttt{TimeCNN} & 0.989 (0.063) & 0.992 (0.042) & 0.972 (0.024) & 0.937 (0.059) \\
\texttt{Rocket} & 0.525 (0.017) & 0.525 (0.020) & 0.695 (0.012) & 0.189 (0.031) \\
\texttt{DWT} & 0.505 (0.017) & 0.503 (0.019) & 0.734 (0.006) & 0.064 (0.023) \\
\texttt{TimeRNN} & 0.589 (0.082) & 0.588 (0.083) & 0.670 (0.053) & 0.321 (0.103) \\
\texttt{Crossformer} & 0.499 (0.003) & 0.288 (0.330) & 0.750 (0.000) & 0.000 (0.000) \\
\texttt{MultiChannelLSTM} & 0.512 (0.035) & 0.383 (0.292) & 0.733 (0.028) & 0.146 (0.159) \\
\bottomrule
\end{tabular}
\end{table}

\begin{table}[p]
\centering
\caption{Simulation results for Model~III under Scenario~(2): mean accuracy and F1 score over 500 replications, with their standard deviations (in parentheses).}
\label{tab:simulation2-model-III}
\small
\begin{tabular}{@{}lcccc@{}}
\toprule
& \multicolumn{2}{c}{Balanced} & \multicolumn{2}{c}{Unbalanced} \\
\cmidrule(lr){2-3}\cmidrule(l){4-5}
Method & Accuracy & F1 & Accuracy & F1 \\
\midrule
\texttt{Proposed} & 0.981 (0.008) & 0.981 (0.008) & 0.973 (0.010) & 0.943 (0.022) \\
\texttt{Shapelet}  & 0.498 (0.016) & 0.500 (0.018) & 0.740 (0.005) & 0.041 (0.023) \\
\texttt{FLogistic} & 0.537 (0.023) & 0.536 (0.026) & 0.750 (0.001) & 0.001 (0.006) \\
\texttt{STSForest} & 0.627 (0.021) & 0.624 (0.022) & 0.752 (0.004) & 0.033 (0.044) \\
\texttt{MultiRocket} & 0.621 (0.027) & 0.620 (0.029) & 0.744 (0.012) & 0.243 (0.045) \\
\texttt{Arsenal} & 0.602 (0.025) & 0.603 (0.026) & 0.728 (0.013) & 0.267 (0.043) \\
\texttt{TimeCNN} & 0.994 (0.032) & 0.995 (0.021) & 0.966 (0.030) & 0.923 (0.076) \\
\texttt{Rocket} & 0.527 (0.017) & 0.527 (0.019) & 0.698 (0.011) & 0.197 (0.030) \\
\texttt{DWT} & 0.509 (0.018) & 0.508 (0.020) & 0.733 (0.007) & 0.070 (0.024) \\
\texttt{TimeRNN} & 0.598 (0.099) & 0.596 (0.099) & 0.664 (0.042) & 0.314 (0.078) \\
\texttt{Crossformer} & 0.500 (0.000) & {0.344} ({0.333}) & 0.750 (0.000) & 0.000 (0.000) \\
\texttt{MultiChannelLSTM} & 0.510 (0.026) & 0.380 (0.296) & 0.728 (0.032) & 0.144 (0.156) \\
\bottomrule
\end{tabular}
\end{table}

\begin{table}[p]
\centering
\caption{Simulation results for Model~IV under Scenario~(2): mean accuracy and F1 score over 500 replications, with their standard deviations (in parentheses).}
\label{tab:simulation2-model-IV}
\small
\begin{tabular}{@{}lcccc@{}}
\toprule
& \multicolumn{2}{c}{Balanced} & \multicolumn{2}{c}{Unbalanced} \\
\cmidrule(lr){2-3}\cmidrule(l){4-5}
Method & Accuracy & F1 & Accuracy & F1 \\
\midrule
\texttt{Proposed} & 1.000 (0.001) & 1.000 (0.001) & 1.000 (0.001) & 0.999 (0.002) \\
\texttt{Shapelet}  & 0.524 (0.025) & 0.527 (0.028) & 0.739 (0.005) & 0.051 (0.025) \\
\texttt{FLogistic} & 0.708 (0.078) & 0.708 (0.078) & 0.794 (0.042) & 0.394 (0.221) \\
\texttt{STSForest} & 1.000 (0.000) & 1.000 (0.000) & 1.000 (0.000) & 1.000 (0.000) \\
\texttt{MultiRocket} & 1.000 (0.000) & 1.000 (0.000) & 1.000 (0.000) & 1.000 (0.000) \\
\texttt{Arsenal} & 1.000 (0.000) & 1.000 (0.000) & 1.000 (0.000) & 1.000 (0.000) \\
\texttt{TimeCNN} & 1.000 (0.000) & 1.000 (0.000) & 1.000 (0.000) & 1.000 (0.000) \\
\texttt{Rocket} & 1.000 (0.000) & 1.000 (0.000) & 1.000 (0.000) & 1.000 (0.000) \\
\texttt{DWT} & 0.682 (0.121) & 0.685 (0.120) & 0.785 (0.062) & 0.414 (0.244) \\
\texttt{TimeRNN} & 0.987 (0.041) & 0.987 (0.041) & 0.982 (0.044) & 0.950 (0.161) \\
\texttt{Crossformer} & 0.854 (0.087) & 0.843 (0.144) & 0.913 (0.051) & 0.817 (0.107) \\
\texttt{MultiChannelLSTM} & 0.966 (0.120) & 0.963 (0.154) & 0.981 (0.060) & 0.932 (0.238) \\
\bottomrule
\end{tabular}
\end{table}

\FloatBarrier
\subsection{Robustness to Noise: \texttt{Proposed} Versus \texttt{TimeCNN}}\label{sec_noiseccnandproposed}

\begin{figure}[!ht]
\centering
\begin{subfigure}[t]{0.48\textwidth}
    \centering
    \includegraphics[width=\linewidth]{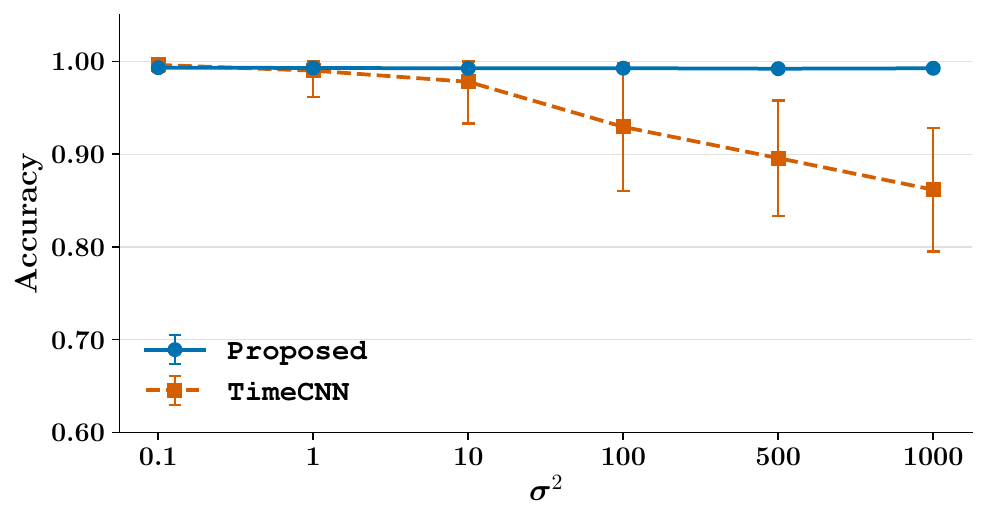}
    \caption{Classification accuracy.}
    \label{fig:noise-accuracy}
\end{subfigure}
\hfill
\begin{subfigure}[t]{0.48\textwidth}
    \centering
    \includegraphics[width=\linewidth]{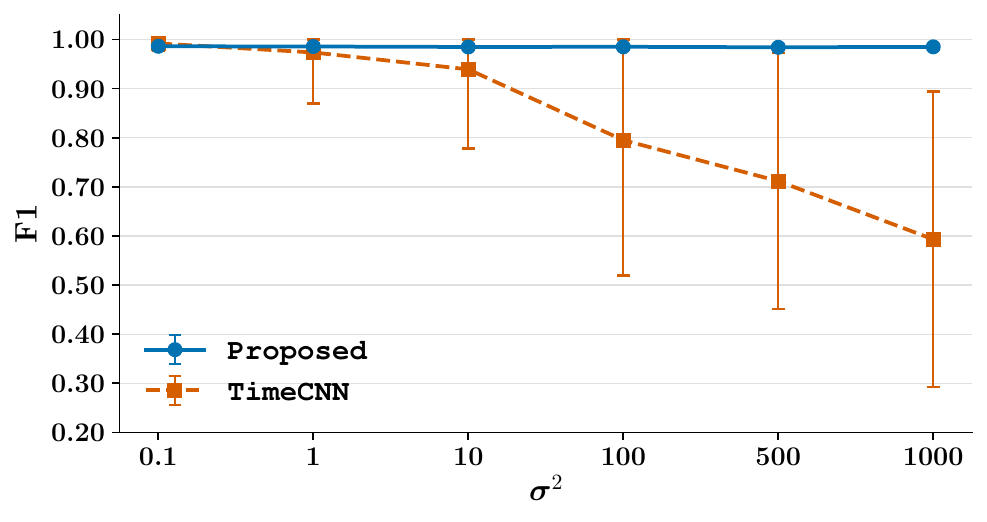}
    \caption{F1 score.}
    \label{fig:noise-f1}
\end{subfigure}
\caption{Performance of \texttt{Proposed} and \texttt{TimeCNN}
in the unbalanced setting of Scenario~(1), Model~I, as the
innovation variance $\sigma^2$ increases:
(a) classification accuracy and (b) F1 score.}
\label{fig:noise-robustness}
\end{figure}

The results in Tables~1
and~2, together with
Tables~\ref{tab:simulation-model-I}--\ref{tab:simulation2-model-IV},
show that \texttt{TimeCNN} is competitive with \texttt{Proposed}
in several simulation settings. In this section, we examine
whether this performance is maintained under increased noise.
Specifically, as in Figure \ref{fig:noise-robustness}, we increase the variance of the $\bm{\epsilon}$ and $\bm{\eta}$ terms
in (5.1). The results show that
the performance of \texttt{TimeCNN} deteriorates substantially,
whereas \texttt{Proposed} remains comparatively robust.

\FloatBarrier

\begingroup

\subsection[Details of the Simulation Setup in Section~5.1]{Details of the Simulation Setup in Section~5.1}
\label{sec:simulation-setup-details}

Throughout the simulations, we choose $\mathsf{p}=3.$ The innovation terms $\bm{\epsilon}_i^{\ell_1}$ and $\bm{\eta}_i^{\ell_2}$ in Models~I--IV of Section~5.1 are generated independently from multivariate normal distributions as
$\bm{\epsilon}_i^{\ell_1} \sim \mathcal{N}(\bm{0}, \bm{\Sigma}_\epsilon), \quad
\bm{\eta}_i^{\ell_2} \sim \mathcal{N}(\bm{0}, \bm{\Sigma}_\eta),$
where $\bm{\Sigma}_\epsilon = \bm{\Sigma}_\eta = \sigma^2 \mathbf{I}_{19}$ with $\sigma^2 = 0.1$ throughout. For the functions in (5.4), we choose $\mathrm{g}_1(x)=\mathrm{g}_2(x)=x, \ \mathrm{g}_3(x)=\exp(-x^2).$
Other choices of parameters yield similar results.

For $s=0,1$, we set
$\bm{A}_j^{(s)}(t) := \bm{C}_j(t) + \bm{C}_j^{(s)}(t),$
where $\bm{C}_j$ represents the component shared across different events, modeling the common EEG dynamics, and $\bm{C}_j^{(s)}$ captures the class-specific component that characterizes whether the event is an annotated seizure event. We construct these matrices following the procedure outlined below. Let $U \in \mathbb{R}^{19 \times 19}$
be some fixed orthogonal matrix. We construct  $\bm{C}_j(t) = U \, \bm{D}_j(t) \, U^\top, \ \
    \bm{C}_j^{(s)}(t) = U \, \bm{D}_j^{(s)}(t) \, U^\top,$
where $\bm{D}_j(t)$ and $\bm{D}_j^{(s)}(t)$ are $19 \times 19$ real diagonal matrices whose entries are smooth functions of $t$. Specifically, the shared component is given by $\bigl[\bm{D}_j(t)\bigr]_{\sfk \sfk} = \delta_j \sin(2\pi \omega_{j,\sfk} t), \ 1 \leq \sfk \leq 19, $ where $\omega_{j,\sfk} > 0$ are channel-specific frequencies, and $\delta_j > 0$ are scaling factors. In the simulations, we set $\delta_j = 0.04 / j$, and the $\omega_{j,\sfk}$ are sampled uniformly from the interval $[0.8, 2.2]$.

To characterize the class-specific components, we consider the following two scenarios:
\begin{enumerate}
\item[Scenario (1)] For $1 \leq \sfk \leq 19,$ \vspace*{-5pt}
\begin{equation*}
\small [\bm{D}_j^{(0)}(t)]_{\sfk \sfk} = \alpha_{\sfk \sfk} \varrho_j, \  \
[\bm{D}_j^{(1)}(t)]_{\sfk \sfk} = \beta_{\sfk \sfk} \sin(2\pi \upsilon_{j} t), \vspace*{-5pt}
\end{equation*}
where $\alpha_{\sfk\sfk}, \beta_{\sfk\sfk} > 0$ are amplitude parameters, $\varrho_j$ is the modulation amplitude, and ${\upsilon_j}$ denote the frequencies.
\item[Scenario (2)]  For $1 \leq \sfk \leq 19,$ \vspace*{-5pt}
\begin{equation*}
\small
\begin{aligned}\relax
[\bm{D}_j^{(0)}(t)]_{\sfk \sfk} &= \alpha_{\sfk \sfk} \sin(2\pi \omega_{0,j} t)\cdot (1+\rho \cos(2\pi c t)), \\
[\bm{D}_j^{(1)}(t)]_{\sfk \sfk} &= \beta_{\sfk \sfk} \sin(2\pi \omega_{1,j} t)\cdot \exp\bigg(-\frac{(t-\mu)^2}{2\mathsf{h}^2}\bigg)
\end{aligned}
\vspace*{-5pt}
\end{equation*}
where $\alpha_{\sfk\sfk}, \beta_{\sfk\sfk} > 0$ are amplitude parameters, ${\omega_{0,j}}$ and  ${\omega_{1,j}}$ denote the frequencies, $\rho$ is the modulation amplitude, $c$ is the modulation frequency, and $\mathsf{h} > 0$ controls the temporal spread of the seizure-specific activation.

This construction ensures that the non-seizure class ($s=0$) captures global dynamics representing general human activity, while the seizure class ($s=1$) exhibits a localized, smooth bump centered around $\mu$ with duration $\mathsf{h}$, consistent with the typical morphology of ictal events, which often occur over a short period of time.
\end{enumerate}

In the simulations, $\alpha_{\sfk\sfk}$ are sampled uniformly from $[0.04, 0.08]$, $\beta_{\sfk\sfk}$ are sampled uniformly from $[0.10, 0.18]$, $c = 2$ and $\rho=0.25$. Moreover, we set $\varrho_j=1/j$ and $\upsilon_j=j$ for
Scenario~(1), and $\mathsf{h}=0.15$ and $\mu=0.5$ for Scenario~(2).
Other parameter choices lead to similar comparative results and
are omitted for brevity.
\par\endgroup

\FloatBarrier

\section[Additional Implementation Details]{{Additional Implementation Details}}
\label{sec_append_additionalsimu}

\subsection[Selection of the Matrix Norm in (4.2)]{{Selection of the Matrix Norm in (4.2)}}
\label{subsec:norm-selection}

In this section, we describe how to select the norm in
(4.2) for feature construction in practice. For each
candidate norm $w\in\mathcal W$, we compute the feature
$S_\ell^{(w)}$ in (4.3) for every training series
$\ell=1,\ldots,\mathsf m_1+\mathsf m_2$, and the class medians
$\bar S_s^{(w)}$, $s\in\{0,1\}$, as defined in
(4.4). We measure feature variability
within each class using the median absolute deviation:
\[
\operatorname{MAD}_{s,w}
=
\operatorname{median}_{\ell\in\mathcal I_s}
\left|S_\ell^{(w)}-\bar S_s^{(w)}\right|.
\]
We then combine the two class-specific measures into an overall
measure of within-class dispersion
\begin{equation}\label{eq:within-class-dispersion}
v_w
=
\left\{
\frac{
\operatorname{MAD}_{0,w}^{\,2}
+
\operatorname{MAD}_{1,w}^{\,2}
}{2}
\right\}^{1/2}.
\end{equation}

In our classification procedure, we select the norm by comparing how well its features separate
the two classes relative to their within-class variability.
For each $w\in\mathcal W$, define
\begin{equation}\label{eq:norm-indicator}
J_w
=
\frac{|\bar S_1^{(w)}-\bar S_0^{(w)}|}{v_w},
\qquad v_w>0.
\end{equation}
The numerator measures the separation between the class medians,
while the denominator measures the dispersion of features within
the classes. A large $J_w$ therefore favors features whose class
centers are far apart relative to their within-class spread,
making them promising candidates for threshold-based classification.

We compute $J_w$ for every candidate norm and select
\[
\widehat w\in\operatorname*{arg\,max}_{w\in\mathcal W}J_w.
\]
If $v_w=0$, we set $J_w=+\infty$ when the class medians differ
and $J_w=0$ otherwise. If multiple norms attain the maximum,
we choose the Frobenius norm first, followed by the matrix
$1$-norm and then the matrix $\infty$-norm. This selection
uses only the labeled training sample; the chosen norm is
kept fixed when constructing features for new time series.

\begingroup
\renewcommand{\ULthickness}{0.7pt}
We conclude this section by illustrating norm selection for the
EEG application in Section~6. Using the training events in split~{63},
the criterion in \eqref{eq:norm-indicator} yields values
of {2.743, 1.334, and 2.558}
for the Frobenius, matrix $1$-, and
matrix $\infty$-norms, respectively. We therefore select the
Frobenius norm. {Figure~3 in the main text shows
the coefficient changes in the training set and the feature
distributions in the test set for this split.}
\par\endgroup

\FloatBarrier
\subsection[Siena EEG Annotations and Random Splits]{{Siena EEG Annotations and Random Splits}}
\label{sec:siena-annotations}

{During data extraction, we correct typographical errors
in the EEG file names listed in the seizure annotations to match the
original EEG recordings. For patient \texttt{PN10}, the annotations
provide two end times for the second seizure and two start times for
the third seizure. In both cases, we use the first listed time.
For recordings \texttt{PN05-3} and \texttt{PN14-3}, the registration
start times in the annotation files differ from those in the original
EEG recording headers. As with all other recordings, we use the
registration start times provided in the annotation files to calculate
the relative seizure start and end times.}

{
For the third seizure of patient \texttt{PN00}, the annotations for
\texttt{PN00-3} give a seizure onset of 18:28:29 and an end time of
19:29:29. The reported recording end time is 18:57:13. The annotated seizure end time exceeds the reported recording end time and may reflect a typographical error. Since the recording does not establish when the seizure ended, we exclude this event.

For each of the remaining 46 seizures, the class~1 event
includes the 60-second preictal interval and the entire
annotated ictal period. {Changes in scalp EEG can precede clinical seizure onset
by tens of seconds \citep{minasyan2010patient} and may involve
altered synchronization across channels \citep{detti2020eeg}.
We include the minute before the annotated onset to capture how
dependence within and across channels evolves during the transition
to ictal activity. Then,}
we randomly select three class~0 events from the same recording, each matched to the annotated seizure duration without the
additional 60 seconds. We redraw any window that overlaps a seizure event, including its 60-second pre-onset interval, or a previously selected non-seizure event.}

We generate 100 random splits of the {184} EEG events.
For each split, we randomly select 16 of the {46} seizure events
and 48 of the {138} non-seizure events without replacement to
form a test set of 64 events. The remaining {30} seizure events
and {90} non-seizure events form the training set of {120} events.

\section{Additional Discussions}\label{sec_additionaldiscussion}

\begin{remark}\label{rmk_assumption}
In this remark, we use two examples to illustrate how Assumption~2.1 can be satisfied. The first example is a multivariate locally stationary linear process
\citep{dahlhaus2000, wu2011gaussian}. For i.i.d.\ $r$-dimensional random vectors $\{\bm\eta_i\}$ satisfying $\|\bm\eta_i\|_q<\infty$ and $\lambda_{\min}(\Sigma_\eta)>0$, where $\Sigma_\eta=\operatorname{Cov}(\bm\eta_i)$, and coefficient functions $\mathbf{B}_j\in\bigl(C^d([0,1])\bigr)^{r\times r}$, consider the linear process,
\begin{equation*}
   \mathbf G(t,\mathcal F_i)
    =\sum_{j=0}^{\infty}\mathbf B_j(t)\bm\eta_{i-j}.
\end{equation*}
Such a form includes time-varying vector MA,
VAR, and VARMA~\citep{lutkepohl2005} models as examples. Suppose
$\mathbf B_0=I_r$ and, for some $0<\rho<1$,
\[
\begin{aligned}
    \sup_{t\in[0,1]}\|\mathbf B_j^{(k)}(t)\|
    &\le C_k\rho^j, \quad 0\le k\le d; \
    a:=\sum_{j\ge1}\sup_{t\in[0,1]}
       \|\mathbf B_j(t)\|<1.
\end{aligned}
\]
For this process, it is easy to see that (2.2) holds and $\delta_q(j)=\mathrm{O}\!\left(
    \sup_{t\in[0,1]}\|\mathbf B_j(t)\|\right)$. Moreover, $\gamma_{\alpha,\beta}(\cdot,h)\in C^d([0,1])$ for every $1\le\alpha,\beta\le r$ and $h\in\mathbb Z$. Finally, (2.6) holds with $\kappa=\lambda_{\min}(\Sigma_\eta)(1-a)^2>0$.

The second example is a class of multivariate locally stationary
nonlinear processes~\citep{wu2011gaussian}. For i.i.d.\ $r$-dimensional random vectors $\{\bm\eta_i\}$ with $\|\bm\eta_i\|_q<\infty$ for some $q$ and $\lambda_{\min}(\Sigma_\eta)>0$, where $\Sigma_\eta=\operatorname{Cov}(\bm\eta_i)$, and some measurable function $\mathbf{R}$, consider the nonlinear process,
\begin{equation*}
    \mathbf{G}(t,\mathcal{F}_i)
    =
    \mathbf{R}\big(t,\mathbf{G}(t,\mathcal{F}_{i-1}),
    \bm\eta_i\big),
\end{equation*}
where $\mathbf{R}(t,\mathbf{x},\bm\eta) =\bm\eta+\mathbf{f}(t,\mathbf{x})$
for some nonlinear smooth function $\mathbf{f}:[0,1]\times\mathbb{R}^r\rightarrow\mathbb{R}^r$ whose partial derivatives of orders one through $d$,
including mixed derivatives, are continuous and uniformly bounded. Such a form includes time-varying nonlinear VAR models. For this process, it is easy to see that (2.2) holds and $\delta_q(j)=\mathrm{O}(\chi^j)$ when $0<\chi<1$, where
\begin{equation*}
    \chi=
    \sup_{t\in[0,1]}
    \sup_{\substack{\mathbf{x},\mathbf{x}'\in\mathbb{R}^r\\
                    \mathbf{x}\neq\mathbf{x}'}}
    \frac{
        |\mathbf{R}(t,\mathbf{x},\bm\eta_0)
        -\mathbf{R}(t,\mathbf{x}',\bm\eta_0)|_2
    }{
        |\mathbf{x}-\mathbf{x}'|_2
    }.
\end{equation*}
Moreover, $\gamma_{\alpha,\beta}(\cdot,h)\in C^d([0,1])$ for every $1\leq\alpha,\beta\leq r$ and $h\in\mathbb{Z}$. Finally, under suitable regularity conditions on the density of $\{\bm\eta_i\}$, (2.6) holds with
$\kappa \asymp \lambda_{\min}(\Sigma_\eta)>0$.

\end{remark}

\begin{remark}
In this remark, we discuss some existing methods for time series classification. Among the convolution-based methods, MultiRocket
\citep{tan2022multirocket} applies convolutional kernels to both
the original series and its first-order differences, extracts
features using multiple pooling operators, and uses a regularized
linear classifier.
The random convolutional kernel transform
\citep{dempster2020rocket} extracts features using randomly
generated convolutional kernels and classifies them with a
regularized linear model.
The Arsenal ensemble \citep{middlehurst2021hivecote2} combines
multiple ROCKET-based classifiers to produce ensemble predictions.

We also consider methods based on subsequences, temporal scales,
intervals, and summary features. The shapelet transform
\citep{ye2009shapelets,lines2012shapelet,hills2014shapelet,bostrom2017binaryshapelet}
represents each series by its distances to discriminative
subsequences and uses a rotation forest classifier
\citep{rodriguez2006rotationforest}.
The discrete wavelet transform \citep{mallat1989theory} provides
a multiscale representation of each series, from which features
are extracted and classified using a random forest
\citep{breiman2001random}. The supervised time series forest \citep{cabello2020fast}
uses supervised interval selection to extract informative
summary features and combines tree-based classifiers.
Feature-based logistic regression combines extracted time series
features with a logistic regression classifier, drawing on
\citet{cox1958binary} and \citet{fulcher2014featurebased}.

Finally, we include several neural network classifiers.
A convolutional neural network classifier
\citep{lecun1998gradient,zheng2014multichannelcnn,yang2015deepcnn}
learns temporal patterns through convolutional layers.
A recurrent neural network classifier with long short-term
memory units \citep{hochreiter1997lstm} learns sequential
dependencies.
A multichannel long short-term memory classifier augmented
with multi-head attention
\citep{hochreiter1997lstm,vaswani2017attention}
combines recurrent representations with attention-based
feature aggregation. A classification adaptation of Crossformer
\citep{zhang2023crossformer}, originally developed for
multivariate time series forecasting, uses attention mechanisms
\citep{vaswani2017attention} to model dependencies across
time and coordinates.

\end{remark}

\begin{remark}\label{rmk_methodcomparison}
In this remark, we further discuss the performance of existing methods in the classification experiments presented in Section~5 and Section   \ref{sec_appedix_additionaresultsnuemeical}.

First, the convolution-based methods $\mathtt{MultiRocket}, \mathtt{Rocket}, \mathtt{Arsenal}$ summarize convolutional outputs through pooling over time. When differences between the classes occur only over short intervals, this aggregation may make them less apparent in the resulting features. This offers a possible explanation for the substantial declines in accuracy observed for all three methods from Scenario~(1) to Scenario~(2) in the balanced settings of Models I--III, where Scenario~(2) introduces temporally localized seizure-specific dynamics. If the extracted features provide limited class separation, class imbalance can further hinder minority-class identification. Consistent with this interpretation, all three methods show substantially lower F1 scores in the unbalanced settings of Models I--III under Scenario~(2).

Second, the performance of the wavelet-based method $\mathtt{DWT}$ depends on how the wavelet coefficients are summarized. In our implementation, averaging across channels may obscure differences in cross-channel dependence, while summarizing wavelet coefficients by their mean absolute values may dilute changes confined to short intervals. These limitations may help explain the decline in accuracy for Models I--III in the balanced settings, from approximately $0.80$ under Scenario~(1) to $0.50$ under Scenario~(2), where seizure-specific dynamics are more localized in time. Performance also declines for Model IV in the unbalanced setting, with the F1 score falling from $1.000$ to $0.414$.

The third category includes methods based on subsequences and summary features. $\mathtt{Shapelet}$ measures distances to selected discriminative subsequences and may therefore be less effective when classes differ mainly in their dependence structures rather than recognizable waveform patterns. This interpretation is consistent with its accuracies near $0.50$ across all balanced settings and F1 scores below $0.08$ across all unbalanced settings. $\mathtt{STSForest}$ uses summary statistics computed over selected time intervals. For Models I--III, its accuracy in the balanced settings falls from nearly $1.00$ under Scenario~(1) to approximately $0.62$ under Scenario~(2), suggesting that these summaries may not adequately capture the localized changes in dependence that distinguish the classes. Finally, $\mathtt{FLogistic}$ applies logistic regression to extracted time series features. In our implementation, these features do not preserve the full temporal ordering or explicitly describe cross-channel dependence, which may limit their ability to detect localized differences in dependence. Consistent with this limitation, its accuracy for Models I--III in the balanced settings decreases from approximately $0.88$ under Scenario~(1) to $0.54$ under Scenario~(2).

The fourth category comprises deep learning methods. $\mathtt{TimeCNN}$ learns convolutional filters from labeled training data, enabling it to adapt to different temporal patterns. It achieves accuracies above $0.95$ for Models I--III under both scenarios in the balanced settings. However, its performance declines as the innovation variance increases, as shown in Figure~\ref{fig:noise-robustness} for Model I under Scenario~(1). The other three methods, \texttt{TimeRNN}, \texttt{MultiChannelLSTM}, and \texttt{Crossformer}, use recurrent units or attention mechanisms to learn temporal relationships. Although these architectures can represent complex dynamics, the learned features may not capture the particular changes in second-order dependence that distinguish the classes in our simulations. For Models I--III under Scenario~(1), all three methods achieve accuracies near $0.50$ in the balanced settings and zero F1 scores in the unbalanced settings, while their performance improves substantially for the nonlinear Model IV. {For Models~I--III in the balanced settings
under both scenarios, the F1 score of
\texttt{Crossformer} exhibits substantial variability,
with standard deviations ranging from $0.330$ to $0.335$.} These results also highlight the potential difficulty of learning discriminative features from a limited number of labeled series, particularly when class imbalance encourages predictions in favor of the majority class.

\end{remark}

\section{Some Preliminary Results}\label{sec_techinicalpreparation}
In this section, we establish several technical results that will be used in the proofs of the main theorems. We first show that the local covariance matrices in (2.5) decay exponentially.

\begin{lemma}\label{lem_covariancedecay}
Suppose Assumption~2.1 holds. Then we have that the local covariance matrices in (2.5) {satisfy} for all $h\in\mathbb Z$,
\begin{equation}\label{eq_deayratecovariace}
\sup_{t\in[0,1]}\|\Gamma(t,h)\|=\rO(\rho^{|h|}), \ \ h\in\mathbb Z.
\end{equation}
\end{lemma}

\begin{proof}
 Recall (2.1). For {notational} convenience, given some fixed $t\in[0,1]$, we write
\[
\xb_0(t):=\Gb(t,\mathcal F_0), \ \ \xb_h(t):=\Gb(t,\mathcal F_h),
\]
so that $\Gamma(t,h)=\Cov(\xb_0(t),\xb_h(t))$. Now define $\mathcal F_h^*:=(\ldots,\varepsilon_{-1}',\varepsilon_0',\varepsilon_1,\ldots,\varepsilon_h),$
where $\{\varepsilon_j'\}_{j\le0}$ is an i.i.d. copy of $\{\varepsilon_j\}_{j\le0}$,
independent of the original innovation sequence, and let $\xb_h^*(t):=\Gb(t,\mathcal F_h^*).$
Then $\xb_0(t)$ is measurable with respect to $\sigma(\varepsilon_j:j\le0)$, whereas
$\xb_h^*(t)$ is measurable with respect to $\sigma(\varepsilon_j':j\le0)\vee \sigma(\varepsilon_1,\ldots,\varepsilon_h).$
Since these sigma-fields are independent, $\xb_0(t)$ and $\xb_h^*(t)$ are independent. Therefore, we have
\[
\Gamma(t,h)
=
\Cov(\xb_0(t),\xb_h(t)-\xb_h^*(t)).
\]
Since $r$ is fixed, according to Cauchy--Schwarz inequality, we have that
\begin{equation}\label{eq_gammamatrix}
\|\Gamma(t,h)\|
\le
\|\xb_0(t)\|_2\,\|\xb_h(t)-\xb_h^*(t)\|_2.
\end{equation}

On the one hand, according to the assumption of (2.2), we have that $\| \xb_0(t) \|<\infty.$ On the other hand, to compare $\xb_h(t)$ with the fully coupled version $\xb_h^*(t)$, we replace the past
innovations one at a time. For $j=0,1,2,\ldots$, define $\widetilde{\mathcal F}_{h,0}:=\mathcal F_h$, and for $j\ge1$,
\[
\widetilde{\mathcal F}_{h,j}
:=
(\ldots,\varepsilon_{-j-1},{\varepsilon_{-j}},\varepsilon'_{-j+1},\ldots,\varepsilon'_0,\varepsilon_1,\ldots,\varepsilon_h).
\]
Let $\widetilde \xb_{h,j}(t):=\Gb(t,\widetilde{\mathcal F}_{h,j}). $ Then $\widetilde \xb_{h,0}(t)=\xb_h(t)$, and as $j\to\infty$, $\widetilde \xb_{h,j}(t)$ converges to the fully coupled version $\xb_h^*(t)$. By telescoping and the triangle inequality, we have
\begin{equation}\label{eq_telescoping}
\|\xb_h(t)-\xb_h^*(t)\|_q
\le
\sum_{j=0}^\infty
\|\widetilde \xb_{h,j}(t)-\widetilde \xb_{h,j+1}(t)\|_q.
\end{equation}

 Moreover, for each $j\ge0$, the two consecutive terms $\widetilde \xb_{h,j}(t)$ and $\widetilde \xb_{h,j+1}(t)$ differ only through the innovation at time {$-j$}. The quantity $\delta_q(j)$ in Definition 2.1 measures the effect of perturbing an innovation located $j$ lags in the past relative to the evaluation time. Since $\widetilde \xb_{h,j}(t)$
is evaluated at time $h$ and the only perturbed innovation is at time {$-j$}, the
relevant lag is {$h-(-j)=h+j$}. Therefore, by (1) of Assumption 2.1, we have
\[
\sup_{t\in[0,1]}
\|\widetilde \xb_{h,j}(t)-\widetilde \xb_{h,j+1}(t)\|_q=\rO(\rho^{{h+j}}).
\]
Consequently, together with (\ref{eq_telescoping}), we have that
\begin{equation*}
\sup_{t\in[0,1]}
\|\xb_h(t)-\xb_h^*(t)\|_q=\rO(\sum_{j=0}^\infty \rho^{{h+j}})=\rO(\rho^h).
\end{equation*}
Combining the above bounds with (\ref{eq_gammamatrix}), we obtain
\[
\sup_{t\in[0,1]}\|\Gamma(t,h)\|=\rO(\rho^h), \  h\ge0.
\]
Since $\Gamma(t,-h)=\Gamma(t,h)^\top$, the same bound holds for all $h\in\mathbb Z$,
and therefore we can conclude the proof.
\end{proof}

The following lemma quantifies the approximation of the covariance between two fixed observations by the corresponding local covariance function.

\begin{lemma}\label{lem_local_covariance_approximation}
Suppose that Assumption~2.1 holds. Then, for every
$j,k\geq 0$ and every $i\geq \max(j,k)+1$,
\begin{equation}\label{eq_hahahahahahahhahahahaha}
\left\|
\Cov(\xb_{i-j},\xb_{i-k})
-
\Gamma\left(\frac{i}{n},j-k\right)
\right\|=\rO\left(\frac{j+k}{n} \right).
\end{equation}
\end{lemma}
\begin{proof}
Using the physical representation in (2.1), we have
\[
\xb_{i-j}
=
\Gb\left(\frac{i-j}{n},\mathcal F_{i-j}\right),
\qquad
\xb_{i-k}
=
\Gb\left(\frac{i-k}{n},\mathcal F_{i-k}\right).
\]
Moreover, by stationarity of the innovation sequence,
\[
\Gamma\left(\frac{i}{n},j-k\right)
=
\Cov\left(
\Gb\left(\frac{i}{n},\mathcal F_{i-j}\right),
\Gb\left(\frac{i}{n},\mathcal F_{i-k}\right)
\right).
\]

For notational convenience, let
\[
U_j
=
\Gb\left(\frac{i-j}{n},\mathcal F_{i-j}\right),
\qquad
U_j^0
=
\Gb\left(\frac{i}{n},\mathcal F_{i-j}\right),
\]
and define $U_k$ and $U_k^0$ analogously. Then
\begin{align*}
\Cov(U_j,U_k)-\Cov(U_j^0,U_k^0)
={}&
\Cov(U_j-U_j^0,U_k) \\
&\quad+
\Cov(U_j^0,U_k-U_k^0).
\end{align*}

For any fixed coordinates $\alpha,\beta\in\{1,\ldots,r\}$, the
Cauchy--Schwarz inequality gives
\[
\left|
\Cov\left((U_j-U_j^0)_\alpha,(U_k)_\beta\right)
\right|
\le
\|U_j-U_j^0\|_2\|U_k\|_2.
\]
Since $q>2$ and $r$ is fixed, we have $\|\cdot\|_2 \lesssim \|\cdot\|_q$. By
(2.2), for some constant $C>0,$
\[
\|U_j-U_j^0\|_2
\le
\|U_j-U_j^0\|_q
\le
C\left|\frac{i-j}{n}-\frac{i}{n}\right|
=
C\frac{j}{n},
\]
whereas $\|U_k\|_2\le C$. Therefore,
\[
\left|
\Cov\left((U_j-U_j^0)_\alpha,(U_k)_\beta\right)
\right|
\le
C\frac{j}{n}.
\]
Similarly,
\[
\left|
\Cov\left((U_j^0)_\alpha,(U_k-U_k^0)_\beta\right)
\right|
\le
C\frac{k}{n}.
\]
It follows that
\[
\left|
\Cov\left((U_j)_\alpha,(U_k)_\beta\right)
-
\Cov\left((U_j^0)_\alpha,(U_k^0)_\beta\right)
\right|
\le
C\frac{j+k}{n}.
\]
Since $r$ is fixed, all norms on $\mathbb R^{r\times r}$ are equivalent and this completes the proof.
\end{proof}

The following lemma shows that the uniform positive definiteness of the
finite-dimensional covariance matrices implies a uniform lower bound for the
local spectral density matrix.

\begin{lemma}\label{lem_spectral_lower_bound}
Suppose that Assumption 2.1 holds. For each
$(t,\omega)\in[0,1]\times[-\pi,\pi]$, define
\begin{equation}\label{eq_defnsepectraldesnity}
f(t,\omega)
:=
\sum_{h\in\mathbb Z}
\Gamma(t,h)e^{-\mathrm{i}h\omega}.
\end{equation}
Then the above series converges absolutely and uniformly over
$(t,\omega)\in[0,1]\times[-\pi,\pi]$. Moreover, there exists a constant
$\kappa>0$ such that
\begin{equation}\label{eq_defnkappa}
\lambda_{\min}\bigl(f(t,\omega)\bigr)
\geq
\kappa,
\end{equation}
uniformly over $(t,\omega)\in[0,1]\times[-\pi,\pi]$.
\end{lemma}
\begin{proof}
According to Lemma \ref{lem_covariancedecay}, we have that
\[
\sum_{h\in\mathbb Z}
\sup_{t\in[0,1]}\|\Gamma(t,h)\|<\infty.
\]
Therefore, by the Weierstrass M-test, the series defining $f(t,\omega)$ converges absolutely and
uniformly over $(t,\omega)\in[0,1]\times[-\pi,\pi]$. In particular,
$f(t,\omega)$ is continuous in $(t,\omega)$.

We next prove the lower bound for the local spectral density matrix.
According to Fourier inversion {(see Chapter 4 of \cite{brockwell1991time})}, we have
\begin{equation}\label{eq_fourier_inversion_local}
\Gamma(t,h)
=
\frac{1}{2\pi}
\int_{-\pi}^{\pi}
f(t,\omega)e^{\mathrm{i}h\omega}\,\mathrm{d}\omega,
\qquad h\in\mathbb Z.
\end{equation}
Suppose, to the
contrary, that there exist $t_0\in[0,1]$ and
$\omega_0\in[-\pi,\pi]$ such that $\lambda_{\min}\bigl(f(t_0,\omega_0)\bigr)<\kappa.$ Since $f(t_0,\omega_0)$ is Hermitian, there exist a unit vector
$\mathbf v\in\mathbb C^r$ and a constant $\varepsilon>0$ such that
\[
\mathbf v^*f(t_0,\omega_0)\mathbf v
\leq
\kappa-3\varepsilon.
\]
Define the continuous and $2\pi$-periodic scalar function $g(\omega):=\mathbf v^*f(t_0,\omega)\mathbf v.$ By the Fejer approximation theorem \citep{stein2003fourier}, there exists an integer $b\geq1$
such that when $b$ is sufficiently large
\begin{equation}\label{eq_fejer_strict_bound}
\frac{1}{2\pi}
\int_{-\pi}^{\pi}
F_b(\omega-\omega_0)g(\omega)\,\mathrm{d}\omega
\leq
\kappa-2\varepsilon,
\end{equation}
where
\[
F_b(x)
:=
\frac{1}{b}
\left|
\sum_{j=0}^{b-1}e^{-\mathrm{i}jx}
\right|^2
\]
is the Fejer kernel. For this integer $b$, define
\[
\mathbf u_j
:=
\frac{1}{\sqrt b}e^{\mathrm{i}j\omega_0}\mathbf v,
\qquad
0\leq j\leq b-1,
\]
and let
\begin{equation}\label{eq_decomposevector}
\mathbf u
:=
\left(
\mathbf u_0^\top,\ldots,\mathbf u_{b-1}^\top
\right)^\top
\in\mathbb C^{rb}.
\end{equation}
Then $\|\mathbf u\|=1$. Define
\[
\mathbf U_b(\omega)
:=
\sum_{j=0}^{b-1}\mathbf u_j e^{-\mathrm{i}j\omega}.
\]
By \eqref{eq_fourier_inversion_local}, by direct calculation, we can further write
\begin{align*}
\sum_{j,k=0}^{b-1}
\mathbf u_j^*\Gamma(t_0,j-k)\mathbf u_k
&=
\frac{1}{2\pi}
\int_{-\pi}^{\pi}
\mathbf U_b(\omega)^*
f(t_0,\omega)
\mathbf U_b(\omega)\,\mathrm{d}\omega \\
&=
\frac{1}{2\pi}
\int_{-\pi}^{\pi}
F_b(\omega-\omega_0)
g(\omega)\,\mathrm{d}\omega.
\end{align*}
Hence, by \eqref{eq_fejer_strict_bound},
\begin{equation}\label{eq_frozen_quadratic_strict_bound}
\sum_{j,k=0}^{b-1}
\mathbf u_j^*\Gamma(t_0,j-k)\mathbf u_k
\leq
\kappa-2\varepsilon.
\end{equation}

For $n\geq b$, define
\[
i_n:=\max\{b,\lfloor nt_0\rfloor\}.
\]
Then $b\leq i_n\leq n$ and
\[
\left|\frac{i_n}{n}-t_0\right|
\leq
\frac{b+1}{n}.
\]
Having selected the integer $b$ in \eqref{eq_fejer_strict_bound}, we keep
this value independent of $n$. Hence, Lemma~\ref{lem_local_covariance_approximation}
and the continuity of $\Gamma(\cdot,h)$ imply that, for every
$0\leq j,k\leq b-1$,
\begin{align}\label{eq_boundboundhahahaha}
&\left\|
\Cov(\xb_{i_n-j},\xb_{i_n-k})
-
\Gamma(t_0,j-k)
\right\| \leq
\left\|
\Cov(\xb_{i_n-j},\xb_{i_n-k})
-
\Gamma\left(\frac{i_n}{n},j-k\right)
\right\| \nonumber \\
&\qquad\quad+
\left\|
\Gamma\left(\frac{i_n}{n},j-k\right)
-
\Gamma(t_0,j-k)
\right\|.
\end{align}
By Lemma~\ref{lem_local_covariance_approximation}, when $n$ is sufficiently large, the first term on the
right-hand side satisfies
\[
\left\|
\Cov(\xb_{i_n-j},\xb_{i_n-k})
-
\Gamma\left(\frac{i_n}{n},j-k\right)
\right\|
=
\mathrm{O}\left(\frac{j+k}{n}\right)
=\ro(1),
\]
because $j$ and $k$ are independent of $n$. Moreover,
\[
\left|\frac{i_n}{n}-t_0\right|
\leq
\frac{b+1}{n}=\ro(1).
\]
Since $\Gamma(\cdot,j-k)$ is continuous, we have that
\[
\left\|
\Gamma\left(\frac{i_n}{n},j-k\right)
-
\Gamma(t_0,j-k)
\right\|
=
\ro(1).
\]
Consequently, this yields that
\[
\left\|
\Cov(\xb_{i_n-j},\xb_{i_n-k})
-
\Gamma(t_0,j-k)
\right\|
=
\ro(1).
\]
Since $b$ has been selected independently of $n$, the preceding bound holds
for every $0\leq j,k\leq b-1$, and hence
\[
\max_{0\leq j,k\leq b-1}
\left\|
\Cov(\xb_{i_n-j},\xb_{i_n-k})
-
\Gamma(t_0,j-k)
\right\|
=
\ro(1).
\]
Consequently, we have that
\begin{align*}
&\left|
\sum_{j,k=0}^{b-1}
\mathbf u_j^*
\left\{
\Cov(\xb_{i_n-j},\xb_{i_n-k})
-
\Gamma(t_0,j-k)
\right\}
\mathbf u_k
\right| \\
&\quad\leq
\max_{0\leq j,k\leq b-1}
\left\|
\Cov(\xb_{i_n-j},\xb_{i_n-k})
-
\Gamma(t_0,j-k)
\right\|
\left(
\sum_{j=0}^{b-1}\|\mathbf u_j\|
\right)^2 \\
&\quad=
\ro(1).
\end{align*}

Thus, by \eqref{eq_frozen_quadratic_strict_bound}, for all sufficiently
large $n$,
\begin{equation}\label{eq_actual_quadratic_strict_bound}
\sum_{j,k=0}^{b-1}
\mathbf u_j^*
\Cov(\xb_{i_n-j},\xb_{i_n-k})
\mathbf u_k
\leq
\kappa-\varepsilon.
\end{equation}

However, on the other hand, $\left(
\xb_{i_n}^{\top},
\xb_{i_n-1}^{\top},
\ldots,
\xb_{i_n-b+1}^{\top}
\right)^\top $ is a subvector of $\left(
\xb_1^\top,\xb_2^\top,\ldots,\xb_n^\top
\right)^\top. $ Its covariance matrix is therefore a principal submatrix of
$\Xi^{(n)}$. By (3) of Assumption~2.1, and since
$\|\mathbf u\|=1$,
\[
\sum_{j,k=0}^{b-1}
\mathbf u_j^*
\Cov(\xb_{i_n-j},\xb_{i_n-k})
\mathbf u_k
\geq
\kappa.
\]
This contradicts \eqref{eq_actual_quadratic_strict_bound}. Therefore, we have shown that $\lambda_{\min}\bigl(f(t,\omega)\bigr)\geq\kappa,$
for every $(t,\omega)\in[0,1]\times[-\pi,\pi]$. Since the same constant
$\kappa$ applies at every point, the lower bound holds uniformly over
$(t,\omega)\in[0,1]\times[-\pi,\pi]$.
\end{proof}

\section{Proof of Theorem 2.1}

\subsection{Construction and Properties of Some Matrix Coefficients}

In this section, we construct some matrix-valued functions \(\Abinf_j(t)\) and establish their decay properties. These results play a key role in the proof of Theorem~2.1 in the next section.

Recall the local covariance matrix $\Gamma(t,h)$ defined in
(2.5).  For notational convenience, throughout this appendix, we adopt
the reverse lag convention for the local covariance matrices.
Specifically, with a slight abuse of notation, we write
\[
\Gamma(t,h)
:=
\operatorname{Cov}\bigl(
\mathbf{G}(t,\mathcal F_h),
\mathbf{G}(t,\mathcal F_0)
\bigr),
\]
which corresponds to $\Gamma(t,-h)$ under the convention
in (2.5). Consequently, Lemma~\ref{lem_local_covariance_approximation} yields
\[
\operatorname{Cov}(\xb_{i-j},\xb_{i-k})
=
\Gamma(i/n,k-j)
+\mathrm{O}\left(\frac{j+k}{n}\right).
\]
For each $t\in[0,1]$, let
$\{\Abinf_j(t)\}_{j\geq1}$ denote the sequence of matrix-valued functions
characterized by the infinite-dimensional Yule--Walker system
\begin{equation}\label{eq_infiniteyulewalkerequation}
\sum_{j=1}^{\infty}
\Abinf_j(t)\Gamma(t,k-j)
=
\Gamma(t,k),
\qquad k\geq1.
\end{equation}

For comparison, for each $i\geq2$, let
$\{\Ab_{ji}\}_{j=1}^{i-1}$ denote the finite-sample coefficient matrices
defined by the finite-dimensional Yule--Walker system
\begin{equation}\label{eq_truncationlevelfinite}
\sum_{j=1}^{i-1}
\Ab_{ji}
\operatorname{Cov}(\xb_{i-j},\xb_{i-k})
=
\operatorname{Cov}(\xb_i,\xb_{i-k}),
\qquad 1\leq k\leq i-1.
\end{equation}

The main result of this section is stated below.

\begin{lemma}\label{lem_decayratelemma} Under the assumptions of Theorem 2.1, we find that there exists some constant $0<\rho_1<1$ that
\begin{equation}\label{eq_decaybound}
    \sup_{t\in[0,1]}\|\Abinf_j(t)\|=\mathrm{O}\left( \rho_1^j\right).
\end{equation}
For $\Ab_{ji}$ in (\ref{eq_truncationlevelfinite}), we find that there exists some constant $0<\rho_2<1$ so that for sufficiently large $i$
\begin{equation}\label{eq_decayboundfinite}
    \sup_{i}\|\Ab_{ji}\|=\mathrm{O}\left( \rho_2^j\right).
\end{equation}
\end{lemma}

\begin{proof}
We first prove \eqref{eq_decaybound}. For each fixed $t\in[0,1]$, we define the matrix-valued Laurent series as follows
\[
f_t(z):=\sum_{h=-\infty}^{\infty}\Gamma(t,h)z^h, \ \ z\in\mathbb C.
\]
Note that the above series converges absolutely and uniformly on every compact
subset of the annulus
\[
A_\rho:=\{z\in\mathbb C:\rho<|z|<\rho^{-1}\}.
\]
Indeed, let $K\subset A_\rho$ be compact. Then there exist constants $a,b>0$ such that
\[
\rho<a\le |z|\le b<\rho^{-1},
\qquad z\in K.
\]
For $h\ge1$ and $z\in K$, we have
\[
\|\Gamma(t,h)z^h\|
\le
\|\Gamma(t,h)\|\,|z|^h=\rO(\rho^h b^h)
=\rO(\rho b)^h,
\]
and
\[
\|\Gamma(t,-h)z^{-h}\|
\le
\|\Gamma(t,-h)\|\,|z|^{-h}=
\rO(\rho/a)^h.
\]
Since $\rho b<1$ and $\rho/a<1$, both geometric series are summable. Therefore, by the Weierstrass M-test, the Laurent series defining $f_t(z)$
converges absolutely and uniformly on every compact subset $K\subset A_\rho$. {Since each partial sum is a
matrix-valued Laurent polynomial, the Weierstrass theorem implies that $f_t(z)$ is
analytic on $A_\rho$.}

We next show that $f_t(z)$ is invertible on a smaller annulus around the unit
circle. Recall $f(t,\omega)$ in (\ref{eq_defnsepectraldesnity}). Since $f_t(e^{-\mathrm{i}\omega})=f(t,-\omega),$ by Lemma \ref{lem_spectral_lower_bound}, we conclude that
\[
\lambda_{\min}(f_t(e^{-\mathrm{i}\omega}))\ge \kappa,
\]
uniformly over $t\in[0,1]$ and $\omega\in[-\pi,\pi]$. In particular,
$f_t(e^{-\mathrm{i}\omega})$ is invertible for all $t\in[0,1]$ and $\omega\in[-\pi,\pi]$. Consequently, we have that
\[
|\det f_t(e^{-\mathrm{i}\omega})|
=
\prod_{j=1}^r \lambda_j(f_t(e^{-\mathrm{i}\omega}))
\ge
\kappa^r>0,
\]
uniformly over $t\in[0,1]$ and $\omega\in[-\pi,\pi]$. Moreover, using the definition of determinant, we have that the map $(t,z)\mapsto \det f_t(z)$
is continuous on $[0,1]\times A_\rho$.  Denote
\[
\mathcal C:=\{(t,e^{-\mathrm{i}\omega}):t\in[0,1],\ \omega\in[-\pi,\pi]\}.
\]
Combining the above discussions, we can conclude that there exists an open neighborhood $\mathcal N$ of $\mathcal C$ in
$[0,1]\times A_\rho$ such that $\det f_t(z)\neq 0 $
for all $(t,z)\in\mathcal N$.

Since $\mathcal C$ is compact and $\mathcal N$ is an open neighborhood of
$\mathcal C$ in $[0,1]\times A_\rho$, there exists $\eta>0$ such that
\[
\{(t,z)\in[0,1]\times A_\rho: ||z|-1|<\eta\}\subset \mathcal N.
\]
Choose $\rho_0\in(\rho,1)$ such that
\[
{\rho_0>1-\eta
\qquad\text{and}\qquad
\rho_0^{-1}<1+\eta.}
\]
Then
\[
\rho_0<|z|<\rho_0^{-1}
\quad\Longrightarrow\quad
||z|-1|<\eta,
\]
and hence $(t,z)\in\mathcal N$ for all $t\in[0,1]$. Therefore,
\[
\det f_t(z)\neq 0,
\qquad \rho_0<|z|<\rho_0^{-1},
\]
uniformly over $t\in[0,1]$. Thus $f_t(z)$ is invertible on the smaller annulus
\begin{equation}\label{eq_setoneone}
A_{\rho_0}:=\{z\in\mathbb C:\rho_0<|z|<\rho_0^{-1}\}.
\end{equation}
Since inversion is analytic on the set of invertible matrices, it follows that
$f_t(z)^{-1}$ is analytic on $A_{\rho_0}$.

Fix
$t\in[0,1]$, based on the above discussions,  the Wiener--Masani matrix spectral factorization theorem (for example, see \cite{Ephremidze2008Analytic}) yields that there exists an outer analytic
matrix function $H_t(z)$ on $|z|<1$ such that
\[
f_t(e^{-\ri\omega})
=
H_t(e^{-\ri\omega})H_t(e^{-\ri\omega})^*,
\qquad \omega\in[-\pi,\pi].
\]
For each fixed $t\in[0,1]$, let $\{\xb_n^s\}_{n\in\mathbb Z}$ denote the stationary
process with covariance sequence $\{\Gamma(t,h)\}_{h\in\mathbb Z}$. By
\cite{brockwell1991time,tsay2013multivariate} and the exponential covariance decay in
\eqref{eq_deayratecovariace}, this process admits a causal innovation representation
\[
\xb_n^s=\sum_{\ell=0}^{\infty} \mathbf{B}_\ell(t)\nu_{n-\ell},
\]
where $\{\nu_n\}$ is the innovation sequence satisfying $\Cov(\nu_n)=I$. By straightforward calculation, the associated matrix function $H_t(z)$ can be written as
\[
H_t(z)=\sum_{\ell=0}^{\infty} \mathbf{B}_\ell(t)z^\ell,
\qquad |z|<1.
\]
Hence the innovation filter is $H_t(z)^{-1}$, and the normalized one-step ahead prediction filter is
$H_t(0)H_t(z)^{-1}.$ Since $H_t(z)$ is analytic and invertible for $|z|<1$, the matrix-valued function
$H_t(0)H_t(z)^{-1}$ is analytic for $|z|<1$. Hence, by expanding each entry in its
Taylor series about $z=0$, there exist matrices $\{\Cb_j(t)\}_{j\ge0}$ such that
\[
H_t(0)H_t(z)^{-1}
=
\sum_{j=0}^\infty \Cb_j(t)z^j,
\qquad |z|<1.
\]
Note that $\Cb_0(t)=H_t(0)H_t(0)^{-1}=I.$ Therefore, writing $\Cb_j(t)=-\Abinf_j(t)$ for $j\ge1$, we obtain
\[
H_t(0)H_t(z)^{-1}
=
I-\sum_{j=1}^\infty \Abinf_j(t)z^j,
\qquad |z|<1.
\] By the standard
characterization of the one-step prediction filter, these coefficients $\Abinf_j(t)$ are
precisely the coefficients appearing in the infinite-dimensional Yule--Walker
system \eqref{eq_infiniteyulewalkerequation}.

We now establish the exponential decay of the prediction
coefficients in \eqref{eq_decaybound}. The key observation
is that the analyticity of $f_t(z)^{-1}$ on the annulus
in \eqref{eq_setoneone} implies exponential decay of its
Laurent coefficients. This property can then be transferred
to the prediction coefficients through the spectral
factorization. More specifically, write the Laurent expansion
\[
f_t(z)^{-1}
=
\sum_{k=-\infty}^{\infty}D_k(t)z^k,
\qquad z\in\mathcal A_{\rho_0}.
\]
Fix any $1<R<\rho_0^{-1}$. Since $f_t(z)$ is jointly
continuous in $(t,z)$ and invertible on the annulus
in \eqref{eq_setoneone}, compactness implies that
\[
\sup_{t\in[0,1]}\sup_{|z|=R}
\|f_t(z)^{-1}\|<\infty.
\]
Consequently, by Cauchy's integral formula for Laurent
coefficients, for every $k\geq 0$,
\[
D_k(t)
=
\frac{1}{2\pi\mathrm{i}}
\int_{|z|=R}f_t(z)^{-1}z^{-k-1}\,dz,
\]
which yields
\[
\sup_{t\in[0,1]}\|D_k(t)\|
\leq C_R R^{-k},
\qquad k\geq 0,
\]
where $C_R>0$ is independent of $t$ and $k$.

We next relate these Laurent coefficients to the prediction
coefficients. By the spectral factorization, for almost every
$z$ on the unit circle, we have
\[
H_t(z)^{-1}=H_t(z)^*f_t(z)^{-1}.
\]
Moreover, the uniform lower bound in \eqref{eq_defnkappa}
of Lemma~\ref{lem_spectral_lower_bound} implies that
\[
\|H_t(z)^{-1}\|\leq\kappa^{-1/2}
\]
for almost every $z$ on the unit circle, uniformly over
$t\in[0,1]$.

For completeness, the outerness of $H_t$ ensures that
its boundary inverse is the boundary function of its
analytic inverse on the unit disk. Indeed, for each fixed
$t$, there exists a sequence of analytic matrix polynomials
$P_m$ such that $H_tP_m\to I_r$ in $L^2$ on the unit circle.
Since the boundary inverse of $H_t$ is essentially bounded,
it follows that
\[
P_m=H_t^{-1}(H_tP_m)\longrightarrow H_t^{-1}
\]
in $L^2$ on the unit circle. Thus, the boundary inverse
belongs to the matrix Hardy space $H^2$, and its analytic
extension to the unit disk coincides with $H_t(z)^{-1}$.

Recall that
\[
H_t(z)=\sum_{\ell=0}^{\infty}B_\ell(t)z^\ell.
\]
By Parseval's identity and \eqref{eq_deayratecovariace}
with $h=0$, we have
\[
\sup_{t\in[0,1]}
\sum_{\ell=0}^{\infty}\|B_\ell(t)\|_F^2
=
\sup_{t\in[0,1]}\operatorname{tr}\{\Gamma(t,0)\}
<\infty.
\]
In particular,
$\sup_{t\in[0,1]}\|H_t(0)\|<\infty$.

Comparing the Fourier coefficients on the unit circle
in the identity
\[
I_r-\sum_{j=1}^{\infty}\Ab_j^\infty(t)z^j
=
H_t(0)H_t(z)^*f_t(z)^{-1},
\]
we obtain, for every $j\geq 1$,
\[
\Ab_j^\infty(t)
=
-H_t(0)\sum_{\ell=0}^{\infty}
B_\ell(t)^*D_{j+\ell}(t).
\]
Therefore, by the Cauchy--Schwarz inequality and the
preceding bounds,
\begin{align*}
\|\Ab_j^\infty(t)\|
&\leq
\|H_t(0)\|
\sum_{\ell=0}^{\infty}
\|B_\ell(t)\|\|D_{j+\ell}(t)\|\\
&\leq
C R^{-j}
\left(\sum_{\ell=0}^{\infty}
\|B_\ell(t)\|_F^2\right)^{1/2}
\left(\sum_{\ell=0}^{\infty}
R^{-2\ell}\right)^{1/2}\\
&\leq C R^{-j},
\end{align*}
uniformly over $t\in[0,1]$.
Setting $\rho_1=R^{-1}\in(0,1)$, we conclude the proof
of \eqref{eq_decaybound}.

{We next prove \eqref{eq_decayboundfinite}.  We first show that the
covariance matrices of the observed process have uniformly exponentially
decaying blocks.  Let $1\leq s<t$, and let
\[
\mathcal F_t^{(s)}
:=
(\ldots,\epsilon_{s-1}',\epsilon_s',
  \epsilon_{s+1},\ldots,\epsilon_t),
\qquad
\xb_t^{(s)}
:=
\Gb\left(\frac{t}{n},\mathcal F_t^{(s)}\right),
\]
where $\{\epsilon_\ell'\}_{\ell\in\mathbb Z}$ is an independent copy of
$\{\epsilon_\ell\}_{\ell\in\mathbb Z}$. By construction,  we find that $\xb_s$ and
$\xb_t^{(s)}$ are independent. Similar to the argument of (\ref{eq_telescoping}),  by replacing the innovations
$\epsilon_s,\epsilon_{s-1},\ldots$ one at a time and using the triangle
inequality, we obtain
\[
\|\xb_t-\xb_t^{(s)}\|_2
\leq
\sum_{\ell=t-s}^{\infty}\delta_2(\ell)
\lesssim
\sum_{\ell=t-s}^{\infty}\delta_q(\ell)=\rO(\rho^{t-s}).
\]
Since $\sup_{i\geq1}\|\xb_i\|_2<\infty$ and
$\Cov(\xb_s,\xb_t^{(s)})=0$, by an argument similar to (\ref{eq_gammamatrix})
\[
\begin{aligned}
\|\Cov(\xb_s,\xb_t)\|
&=
\|\Cov(\xb_s,\xb_t-\xb_t^{(s)})\|=\rO\left(\rho^{t-s} \right).
\end{aligned}
\]
By symmetry,  we find that for all $s,t \geq 1$
\begin{equation}\label{eq_actual_covariance_decay}
\|\Cov(\xb_s,\xb_t)\|=\rO\left(\rho^{|s-t|}\right).
\end{equation}

For $i\geq1$, define the reversed block covariance matrix
\[
\Sigma_i
:=
\Cov\left[
\left(
\xb_i^\top,\xb_{i-1}^\top,\ldots,\xb_1^\top
\right)^\top
\right].
\]
The matrix $\Sigma_i$ is obtained from $\Xi^{(i)}$ by a simultaneous
permutation of its block rows and columns.  Hence, by (3) of Assumption 2.1, we obtain
\begin{equation}\label{eq_sigma_lower_bound}
\lambda_{\min}(\Sigma_i)\geq\kappa,
\qquad i\geq1.
\end{equation}
Moreover, by \eqref{eq_actual_covariance_decay} and the Gershgorin circle theorem \cite{horn2013matrix}, we find that there exists some constant $C>0$ so that
\[
\|\Sigma_i\|
\leq
C\sum_{h\in\mathbb Z}\rho^{|h|}
=:\mathsf{M}<\infty,
\qquad i\geq1.
\]
Thus, we have
\begin{equation}\label{eq_sigma_spectral_bounds}
\kappa I_{ri}
\preceq
\Sigma_i
\preceq
\mathsf{M} I_{ri},
\qquad i\geq1,
\end{equation}
where $\preceq$ stands for the Loewner order of positive definite matrices.

We now establish exponential decay for the blocks of $\Sigma_i^{-1}$.
For $a>0$, let
\[
W_i(a)
:=
\operatorname{diag}
\left(
I_r,e^aI_r,\ldots,e^{a(i-1)}I_r,
\right)
\]
and write
\[
W_i(a)\Sigma_iW_i(a)^{-1}
=
\Sigma_i+E_i(a).
\]
For $0\leq j,k\leq i-1$, it is easy to check that the $(j,k)$ block of $E_i(a)$ is
\[
[E_i(a)]_{jk}
=
\left(e^{a(j-k)}-1\right)
\Cov(\xb_{i-j},\xb_{i-k}).
\]
Therefore, by \eqref{eq_actual_covariance_decay}, we have
\[
\|[E_i(a)]_{jk}\|=\rO\left(\left(e^{a|j-k|}-1\right)\rho^{|j-k|} \right).
\]
Now we choose $a>0$ sufficiently small such that $e^a\rho<1$ and
\[
C_0\sum_{h\in\mathbb Z}
\left(e^{a|h|}-1\right)\rho^{|h|}
\leq
\frac{\kappa}{2},
\]
where $C_0>0$ is the implicit constant in the preceding bound. Applying the Gershgorin circle theorem to the symmetric matrix
of upper bounds on the block norms of $E_i(a)$, we obtain
\[
\|E_i(a)\|\leq\frac{\kappa}{2},
\qquad i\geq1.
\]
Consequently, for every $\mathbf u\in\mathbb R^{ri}$, together with (\ref{eq_sigma_spectral_bounds})
\[
\|W_i(a)\Sigma_iW_i(a)^{-1}\mathbf u\|
\geq
\|\Sigma_i\mathbf u\|-\|E_i(a)\mathbf u\|
\geq
\frac{\kappa}{2}\|\mathbf u\|.
\]
It follows that
\begin{equation}\label{eq_weighted_inverse_bound}
\left\|
W_i(a)\Sigma_i^{-1}W_i(a)^{-1}
\right\|
\leq
\frac{2}{\kappa},
\qquad i\geq1.
\end{equation}

Let $\Omega_i:=\Sigma_i^{-1}$, and denote its $(j,k)$ block by
$\Omega_{i,jk}$.  For $j\geq k$, \eqref{eq_weighted_inverse_bound}
implies
\[
e^{a(j-k)}\|\Omega_{i,jk}\|
=
\left\|
\left[
W_i(a)\Omega_iW_i(a)^{-1}
\right]_{jk}
\right\|
\leq
\frac{2}{\kappa}.
\]
For $j<k$, applying \eqref{eq_weighted_inverse_bound} with $-a$ in
place of $a$ gives
\[
\left\|
W_i(-a)\Omega_iW_i(-a)^{-1}
\right\|
\leq
\frac{2}{\kappa}.
\]
The $(j,k)$ block of the matrix on the left-hand side is $e^{a(k-j)}\Omega_{i,jk}.$ Therefore,
\[
e^{a(k-j)}\|\Omega_{i,jk}\|
\leq
\frac{2}{\kappa},
\]
and hence
\[
\|\Omega_{i,jk}\|
\leq
\frac{2}{\kappa}e^{-a(k-j)}.
\]
Hence, we have that
\begin{equation}\label{eq_precision_decay}
\|\Omega_{i,jk}\|
\leq
\frac{2}{\kappa}e^{-a|j-k|},
\qquad
0\leq j,k\leq i-1,\quad i\geq1.
\end{equation}

Finally, we partition $\Sigma_i$ and $\Omega_i$ {as follows,}
\[
\Sigma_i
=
\begin{pmatrix}
\Sigma_{i,00} & C_i \\
C_i^\top & B_i
\end{pmatrix},
\qquad
\Omega_i
=
\begin{pmatrix}
\Omega_{i,00} & \Omega_{i,0-} \\
\Omega_{i,-0} & \Omega_{i,--}
\end{pmatrix}.
\]
Let $\mathcal{A}_i
:=
\left(
\Ab_{1i},\ldots,\Ab_{i-1,i}
\right). $ By the finite-dimensional Yule--Walker equation
\eqref{eq_truncationlevelfinite}, $\mathcal{A}_i B_i=C_i.$ Applying the inverse formula to the partitioned matrix $\Sigma_i,$ we obtain that
\[
\Omega_{i,0-}
=
-\Omega_{i,00}C_iB_i^{-1}
=
-\Omega_{i,00}\mathcal{A}_i,
\]
and hence
\begin{equation}\label{eq_coefficient_precision_identity}
\mathcal{A}_i
=
-\Omega_{i,00}^{-1}\Omega_{i,0-}.
\end{equation}
Since $\Sigma_i\preceq \mathsf{M} I_{ri}$ by \eqref{eq_sigma_spectral_bounds},
we have $\Omega_i\succeq \mathsf{M}^{-1}I_{ri}$.  In particular, we have that
\[
\Omega_{i,00}\succeq \mathsf{M}^{-1}I_r, \ \
\|\Omega_{i,00}^{-1}\|\leq \mathsf{M}.
\]
Combining \eqref{eq_coefficient_precision_identity} with
\eqref{eq_precision_decay}, for every $1\leq j\leq i-1$,
\[
\|\Ab_{ji}\|
\leq
\|\Omega_{i,00}^{-1}\|
\|\Omega_{i,0j}\|
\leq
\frac{2\mathsf{M}}{\kappa}e^{-aj}.
\]
Setting $\rho_2=e^{-a}\in(0,1),$ we can prove the result.}
\end{proof}

\subsection{Proof of the Main Result}
\begin{proof}[\bf Proof of Theorem 2.1]
Denote $\widehat{\xb}_i$ be the one-step ahead best linear prediction based on its predecessors that for some matrices $\Ab_{ji} \in \mathbb{R}^{r \times r}$ that
\begin{equation*}
\widehat{\xb}_i=\sum_{j=1}^{i-1} \Ab_{ji} \xb_{i-j}.
\end{equation*}
We can then write
\begin{equation}\label{eq_allequation}
\xb_i=\sum_{j=1}^{i-1} \Ab_{ji} \xb_{i-j}+\bm{\epsilon}_i,
\end{equation}
where $\bm{\epsilon}_i=\xb_i-\widehat{\xb}_i.$ It is well-known that $\mathbb E\bigl[\bm{\epsilon}_i \xb_{i-k}^\top\bigr] = \bm{0}, \ 1\le k\le i-1$ and $\Ab_{ji}$ satisfies (\ref{eq_truncationlevelfinite}).

Given some large integer $m>0,$ we consider an approximation to (\ref{eq_infiniteyulewalkerequation}) that
\begin{equation}\label{eq_hehe1}
    \sum_{j=1}^{m}\Ab_j(t)\Gamma(t,k-j)
    =
    \Gamma(t,k), \ 1 \leq k \leq m ; \ \Ab_j(t) \equiv \Ab_j^{(m)}(t).
\end{equation}

\paragraph*{Exponential decay of $\Ab_j(t).$} To prove (2.7), in light of (\ref{eq_decaybound}), it suffices to bound the population truncation error $\|\Ab_j(t)-\Abinf_j(t)\|, \ 1\le j\le m. $
For notational convenience, we denote
\begin{equation}\label{eq_simplicationnotations}
\mathcal A^{(m)}(t):=\big(\Ab_1(t),\ldots,\Ab_m(t)\big)\in\mathbb R^{r\times rm}, \ \
\mathcal A_m(t):={\big(\Ab_1^\infty(t),\ldots,\Ab_m^\infty(t)\big)}\in\mathbb R^{r\times rm},
\end{equation}
and
\begin{equation}\label{eq_simplications2}
\Gamma^{(m)}(t):=\big(\Gamma(t,k-j)\big)_{1\le j,k\le m}\in\mathbb R^{rm\times rm}, \
\gamma^{(m)}(t):=\big(\Gamma(t,1),\ldots,\Gamma(t,m)\big)\in\mathbb R^{r\times rm}.
\end{equation}
Note that (\ref{eq_hehe1}) can be rewritten as
\begin{equation}\label{eq_sys1}
\mathcal A^{(m)}(t)\Gamma^{(m)}(t)=\gamma^{(m)}(t).
\end{equation}
Combining with (\ref{eq_infiniteyulewalkerequation}), we can further write
\begin{equation}\label{eq_sys2}
\mathcal A_m(t)\Gamma^{(m)}(t)+R^{(m)}(t)=\gamma^{(m)}(t),
\end{equation}
where
\[
R^{(m)}(t):=\big(R_1^{(m)}(t),\ldots,R_m^{(m)}(t)\big), \ \text{with} \ R_k^{(m)}(t):=\sum_{j=m+1}^\infty \Abinf_j(t)\Gamma(t,k-j), \ 1\le k\le m.
\]
Subtracting the two systems in (\ref{eq_sys1}) and (\ref{eq_sys2}), we obtain
\[
\big(\mathcal A^{(m)}(t)-\mathcal A_m(t)\big)\Gamma^{(m)}(t)=R^{(m)}(t),
\]
and hence
\[
\mathcal A^{(m)}(t)-\mathcal A_m(t)
=
R^{(m)}(t)\big(\Gamma^{(m)}(t)\big)^{-1}.
\]
We next verify that $\Gamma^{(m)}(t)$ is uniformly invertible when
$m=m_n$ satisfies $m^2/n=\ro(1)$ following a discussion similar to (\ref{eq_boundboundhahahaha}).  This will in particular apply to the
choice $m\asymp\log n$ used below. For $t\in[0,1]$, let $i(t):=\max\left\{m+1,\lceil nt\rceil\right\}.$
For all sufficiently large $n$, we have $m+1\leq i(t)\leq n$ and
\[
\left|\frac{i(t)}{n}-t\right|
\leq
\frac{m+1}{n}.
\]
Define the actual block covariance matrix
\[
\widetilde\Gamma_i^{(m)}
:=
\Cov\left[
\left(
\xb_{i-1}^{\top},\xb_{i-2}^{\top},\ldots,\xb_{i-m}^{\top}
\right)^\top
\right].
\]
Since $\widetilde\Gamma_i^{(m)}$ is a principal submatrix of
$\Xi^{(i)}$, (3) of Assumption 2.1 gives
\begin{equation}\label{eq_actual_block_lower_bound}
\lambda_{\min}\left(\widetilde\Gamma_i^{(m)}\right)
\geq
\kappa.
\end{equation}

By Lemma \ref{lem_local_covariance_approximation}, for
$1\leq j,k\leq m$,
\[
\left\|
\Cov(\xb_{i-j},\xb_{i-k})
-
\Gamma\left(\frac{i}{n},k-j\right)
\right\|=\rO\left(\frac{j+k}{n} \right)=\rO(\frac{m}{n}).
\]
Consequently, using the Gershgorin circle theorem  and the fact that $r$ is
fixed,
\begin{equation}\label{eq_actual_frozen_block_difference}
\left\|
\widetilde\Gamma_i^{(m)}
-
\Gamma^{(m)}\left(\frac{i}{n}\right)
\right\|=\rO\left(\frac{m^2}{n}\right).
\end{equation}

Moreover, by
(2.2), we have that uniformly over
$t_1,t_2\in[0,1]$ and $h\in\mathbb Z$,
\[
\begin{aligned}
\|\Gamma(t_1,h)-\Gamma(t_2,h)\|
&\leq
\left\|
\Cov\bigl(
\Gb(t_1,\mathcal F_0)-\Gb(t_2,\mathcal F_0),
\Gb(t_1,\mathcal F_h)
\bigr)
\right\| \\
&\quad+
\left\|
\Cov\bigl(
\Gb(t_2,\mathcal F_0),
\Gb(t_1,\mathcal F_h)-\Gb(t_2,\mathcal F_h)
\bigr)
\right\| \\
&=\rO(|t_1-t_2|).
\end{aligned}
\]
Therefore,
\begin{equation}\label{eq_frozen_block_smoothness}
\left\|
\Gamma^{(m)}(t)
-
\Gamma^{(m)}\left(\frac{i(t)}{n}\right)
\right\|=\rO\left(m\left|\frac{i(t)}{n}-t\right| \right)=\rO\left(\frac{m(m+1)}{n}\right).
\end{equation}

Combining \eqref{eq_actual_block_lower_bound},
\eqref{eq_actual_frozen_block_difference}, and
\eqref{eq_frozen_block_smoothness}, Weyl's inequality gives that for some constant $C>0$
\[
\lambda_{\min}\left(\Gamma^{(m)}(t)\right)
\geq
\kappa-C\frac{m^2}{n},
\qquad
t\in[0,1].
\]
Hence, if $m^2/n=\mathrm{o}(1)$, then, for all sufficiently large $n$,
\begin{equation}\label{eq_hereandthere}
\inf_{t\in[0,1]}
\lambda_{\min}\left(\Gamma^{(m)}(t)\right)
\geq
\frac{\kappa}{2}.
\end{equation}
It follows that
\[
\sup_{t\in[0,1]}
\left\|
\left(\Gamma^{(m)}(t)\right)^{-1}
\right\|
\leq
\frac{2}{\kappa}
=\rO(1).
\]
In addition, for each $1\le k\le m$,
\begin{align*}
\|R_k^{(m)}(t)\|
&\le
\sum_{j=m+1}^\infty \|\Abinf_j(t)\|\,\|\Gamma(t,k-j)\|.
\end{align*}
By Lemma \ref{lem_decayratelemma} and its proof, in particular \eqref{eq_deayratecovariace},
there exist constants $0<\rho_1<1$ and $0<\rho<1$ such that
\[
\sup_{t\in[0,1]}\|\Abinf_j(t)\|=\rO(\rho_1^j), \  \
\sup_{t\in[0,1]}\|\Gamma(t,h)\|=\rO(\rho^{|h|}).
\]
For $R_k^{(m)}(t),$ since $j>m\ge k$, we have $|k-j|=j-k$, and consequently,
\[
\|R_k^{(m)}(t)\| =\rO(\sum_{j=m+1}^\infty \rho_1^j\rho^{j-k})=\rO(\rho_1^{m+1}\rho^{\,m+1-k}).
\]
Combining the above arguments, we find that
\begin{equation}
\label{bound1}
\max_{1\leq j\leq m}
\sup_{t\in[0,1]}
\|\Ab_j(t)-\Ab_j^{\infty}(t)\|
=
\mathrm{O}(\rho_1^{m+1}).
\end{equation}
We can therefore conclude the proof using Lemma \ref{lem_decayratelemma}.

\paragraph*{Smoothness of $\Ab_j(t).$} Combining \eqref{eq_sys1} with (\ref{eq_hereandthere}), we find that when $m \ll \sqrt{n}$
\begin{equation}\label{eq_truncated_coefficient_formula}
\Ab^{(m)}(t)
=
\gamma^{(m)}(t)
\left(\Gamma^{(m)}(t)\right)^{-1}.
\end{equation}

For fixed $m$, every entry of $\Gamma^{(m)}(t)$ and
$\gamma^{(m)}(t)$ is of the form $\gamma_{\alpha,\beta}(t,h)$ for
some $h\in\{-m+1,\ldots,m\}$.  By (2) of Assumption 2.1, these entries belong to $C^d([0,1])$.
Consequently,
\[
\Gamma^{(m)}(\cdot)
\in
\bigl(C^d([0,1])\bigr)^{rm\times rm},
\qquad
\gamma^{(m)}(\cdot)
\in
\bigl(C^d([0,1])\bigr)^{r\times rm}.
\]

Moreover, matrix inversion is a smooth mapping on the set of
invertible matrices.  More explicitly, differentiating the identity
\[
\Gamma^{(m)}(t)
\left(\Gamma^{(m)}(t)\right)^{-1}
=
I_{rm}
\]
gives
\[
\frac{\mathrm d}{\mathrm dt}
\left(\Gamma^{(m)}(t)\right)^{-1}
=
-
\left(\Gamma^{(m)}(t)\right)^{-1}
\frac{\mathrm d}{\mathrm dt}\Gamma^{(m)}(t)
\left(\Gamma^{(m)}(t)\right)^{-1}.
\]
Since $\Gamma^{(m)}(\cdot)\in C^d([0,1])$ and remains invertible on
$[0,1]$, repeated differentiation shows that
\[
\left(\Gamma^{(m)}(\cdot)\right)^{-1}
\in
\bigl(C^d([0,1])\bigr)^{rm\times rm}.
\]
It now follows from \eqref{eq_truncated_coefficient_formula} that
\[
\Ab^{(m)}(\cdot)
\in
\bigl(C^d([0,1])\bigr)^{r\times rm}.
\]
Therefore, each block coefficient satisfies
\[
\Ab_j^{(m)}(\cdot)
\in
\bigl(C^d([0,1])\bigr)^{r\times r},
\qquad
1\leq j\leq m.
\]

\paragraph*{Proof of (2.8).} For large $i>m,$ we consider an approximation to (\ref{eq_truncationlevelfinite}) that
\begin{equation}\label{eq_hehe2}
    \sum_{j=1}^{m}\Ab^{(m)}_{ji}
    \operatorname{Cov}(\xb_{i-j},\xb_{i-k})
    =
    \operatorname{Cov}(\xb_i,\xb_{i-k}), \ 1\leq k\le m.
\end{equation}
We next control the term $\|\Ab_{ji}^{(m)}-\Ab_j(t_i)\|, \ t_i:=i/n.$ Recall (\ref{eq_simplicationnotations}) and denote
\[
\mathcal A_i^{(m)}:=(\Ab_{1i}^{(m)},\ldots,\Ab_{mi}^{(m)}).
\]
In addition, recall (\ref{eq_simplications2}) and define
\[
\Gamma_i^{(m)}
:=
\bigl(\Cov(\xb_{i-j},\xb_{i-k})\bigr)_{1\le k,j\le m},
\qquad
\gamma_i^{(m)}
:=
\bigl(\Cov(\xb_i,\xb_{i-1}),\ldots,\Cov(\xb_i,\xb_{i-m})\bigr).
\]
Similar to (\ref{eq_sys1}), we can write
\begin{equation}\label{eq_Yulewaklerhere}
\mathcal A_i^{(m)}\Gamma_i^{(m)}=\gamma_i^{(m)},
\qquad
\mathcal A^{(m)}(t_i)\Gamma^{(m)}(t_i)=\gamma^{(m)}(t_i).
\end{equation}
Subtracting the two equations yields
\[
\bigl(\mathcal A_i^{(m)}-\mathcal A^{(m)}(t_i)\bigr)\Gamma^{(m)}(t_i)
=
\gamma_i^{(m)}-\gamma^{(m)}(t_i)
-
\mathcal A_i^{(m)}\bigl(\Gamma_i^{(m)}-\Gamma^{(m)}(t_i)\bigr).
\]
Hence
\begin{equation}\label{eq_righthandside56}
\mathcal A_i^{(m)}-\mathcal A^{(m)}(t_i)
=
\Bigl[
\gamma_i^{(m)}-\gamma^{(m)}(t_i)
-
\mathcal A_i^{(m)}\bigl(\Gamma_i^{(m)}-\Gamma^{(m)}(t_i)\bigr)
\Bigr]
\bigl(\Gamma^{(m)}(t_i)\bigr)^{-1}.
\end{equation}
By (\ref{eq_hereandthere}), when $m=\mathrm{o}(n^{1/2}),$ $\|(\Gamma^{(m)}(t_i))^{-1}\|=\rO(1)$ uniformly in
$i$. Similar to  (\ref{eq_hahahahahahahhahahahaha}), for $1 \leq k, j \leq m,$ we have
\[
\Cov(\xb_{i-j},\xb_{i-k})
=
\Gamma(t_i,k-j)+\rO\!\left(\frac{m}{n}\right),
\qquad
\Cov(\xb_i,\xb_{i-j})
=
\Gamma(t_i,j)+\rO\!\left(\frac{m}{n}\right).
\]
Consequently, we have that
\[
\|\Gamma_i^{(m)}-\Gamma^{(m)}(t_i)\|
=
\rO\!\left(\frac{m^2}{n}\right),
\qquad
\|\gamma_i^{(m)}-\gamma^{(m)}(t_i)\|
=
\rO\!\left(\frac{m^{3/2}}{n}\right).
\]
Using (\ref{eq_Yulewaklerhere}), (3) of Assumption 2.1 and (\ref{eq_deayratecovariace}),  we can obtain that
$$\|\mathcal A_i^{(m)}\|=\rO(1).$$

Inserting all the above controls into the right-hand side of (\ref{eq_righthandside56}), we find that
\begin{equation}\label{bound2}
\|\Ab_{ji}^{(m)}-\Ab_j(t_i)\|
=\rO\!\left(\frac{m^2}{n}\right),
\qquad 1\le j\le m.
\end{equation}

Next, we bound the difference between the coefficients of
the full and truncated linear predictors. The key observation
is that, by (\ref{eq_decayboundfinite}), the contribution of the omitted lags
decays exponentially with the truncation order $m$.

For notational convenience, let
\[
\bm{X}_{i,m}
:=
\left(
\xb_{i-1}^{\top},\ldots,\xb_{i-m}^{\top}
\right)^{\top}
\]
and define
\[
\bm{\Delta}_i^{(m)}
:=
\left(
\Ab_{1i}-\Ab_{1i}^{(m)},\ldots,
\Ab_{mi}-\Ab_{mi}^{(m)}
\right).
\]
Recall that
$\Gamma_i^{(m)}=\operatorname{Cov}(\bm{X}_{i,m})$.
Subtracting (\ref{eq_hehe2}) from the first $m$ equations in (\ref{eq_truncationlevelfinite})
and collecting the resulting equations in matrix form,
we obtain
\[
\bm{\Delta}_i^{(m)}\Gamma_i^{(m)}
=
-\sum_{j=m+1}^{i-1}
\Ab_{ji}
\operatorname{Cov}(\xb_{i-j},\bm{X}_{i,m}).
\]
Since $\Gamma_i^{(m)}$ is a principal submatrix of
$\Sigma_i$, it follows from (\ref{eq_sigma_lower_bound}) that
\[
\left\|(\Gamma_i^{(m)})^{-1}\right\|
\leq \kappa^{-1}.
\]
Moreover, since
$\operatorname{Cov}(\xb_{i-j},\bm{X}_{i,m})$
is a submatrix of $\Sigma_i$, by (\ref{eq_sigma_spectral_bounds}), we have
\[
\left\|
\operatorname{Cov}(\xb_{i-j},\bm{X}_{i,m})
\right\|
\leq \|\Sigma_i\|\leq M.
\]
Consequently, combining the above bounds with (\ref{eq_decayboundfinite})
yields
\begin{align*}
\|\bm{\Delta}_i^{(m)}\|
&\leq
\left\|(\Gamma_i^{(m)})^{-1}\right\|
\sum_{j=m+1}^{i-1}
\|\Ab_{ji}\|
\left\|
\operatorname{Cov}(\xb_{i-j},\bm{X}_{i,m})
\right\|\\
&\leq
C\sum_{j=m+1}^{\infty}\rho_2^j\\
&=O(\rho_2^m),
\end{align*}
uniformly over $m+1\leq i\leq n$.
In particular, we obtain
\begin{equation}
\label{bound3}
\sup_{m+1\leq i\leq n}
\max_{1\leq j\leq m}
\left\|
\Ab_{ji}-\Ab_{ji}^{(m)}
\right\|
=
O(\rho_2^m).
\end{equation}

Combining (\ref{bound2}) and (\ref{bound3}) with the triangle inequality,
we obtain
\[
\begin{aligned}
\|\Ab_{ji}-\Ab_j(t_i)\|
&\leq
\|\Ab_{ji}-\Ab_{ji}^{(m)}\|
+
\|\Ab_{ji}^{(m)}-\Ab_j(t_i)\|\\
&=
\mathrm{O}\left(\rho_2^m+\frac{m^2}{n}\right).
\end{aligned}
\]
Choosing $m=\lfloor C\log n\rfloor$ for a sufficiently
large constant $C>0$ such that $\rho_2^m=O(n^{-1})$,
we conclude that
\begin{equation}
\label{eq:coefficient-local-approximation}
\sup_{m+1\leq i\leq n}
\max_{1\leq j\leq m}
\left\|
\Ab_{ji}-\Ab_j(i/n)
\right\|
=
\mathrm{O}\left(\frac{\log^2 n}{n}\right).
\end{equation}

With the above preparation, we proceed to conclude the proof of (2.8). Based on (\ref{eq_allequation}), it suffices to prove when $i>\lfloor \sfC \log n \rfloor.$ Combining  (\ref{eq_allequation}) and (\ref{eq_decayboundfinite}), under the assumption of (2.2), when $\mathsf{C}>0$ is large enough,  we have that for some large constant $\mathsf{D>0}$
\begin{equation*}
\xb_i=\sum_{j=1}^{\lfloor \sfC \log n \rfloor} \Ab_{ji} \xb_{i-j}+\bm{\epsilon}_i+\rO_{\mathbb{P}}(n^{-\mathsf{D}}).
\end{equation*}
We can then complete the proof using (\ref{eq:coefficient-local-approximation}).

\end{proof}

\section{Proof of Theorem 3.1}\label{sec_proof31}

\subsection{Some Technical Preparation}

In this section, we establish several technical results that will be used in the proof presented in the next subsection. We first verify that the additional smoothness condition
in Section~3.1 guarantees the uniform smoothness of the
VAR coefficient functions. Recall the matrix-valued
Yule--Walker equations in \eqref{eq_sys1}. For notational
convenience, write $\partial_t^s$ for the $s$th derivative
with respect to $t$.

By Lemma~\ref{lem_covariancedecay}, the additional
summability condition on the $d$th derivatives of the
local covariance matrices, and the block Toeplitz structure
in \eqref{eq_simplications2}, we have
\[
\sup_{m\geq1}\sup_{t\in[0,1]}
\left\{
\|\partial_t^s\Gamma^{(m)}(t)\|
+
\|\partial_t^s\gamma^{(m)}(t)\|
\right\}<\infty,
\qquad s=0,d.
\]
The same bounds hold for $1\leq s<d$ by the standard
interpolation inequality for derivatives on a compact
interval, applied to the scalar bilinear forms of the
corresponding matrices.

Differentiating \eqref{eq_sys1} $s$ times and applying
the Leibniz rule, we obtain
\begin{align*}
\partial_t^s\mathcal A^{(m)}(t)
&=
\Bigg\{
\partial_t^s\gamma^{(m)}(t)
-
\sum_{\ell=1}^{s}
\binom{s}{\ell}
\partial_t^{s-\ell}\mathcal A^{(m)}(t)
\partial_t^\ell\Gamma^{(m)}(t)
\Bigg\}\\
&\quad\times
\left(\Gamma^{(m)}(t)\right)^{-1}.
\end{align*}
Consequently, by \eqref{eq_hereandthere},
\eqref{eq_truncated_coefficient_formula}, and induction
on $s$, we conclude that, for $m=\lfloor C\log n\rfloor$,
\[
\max_{1\leq j\leq m}
\sup_{t\in[0,1]}
\|\partial_t^s\Ab_j^{(m)}(t)\|
=O(1),
\qquad 0\leq s\leq d.
\]
The desired uniform sieve approximation rate then follows
by applying the standard approximation results in
\citet[Section~2.3.1]{CXH} entrywise, noting that $r$ is
fixed.

We next establish a bound for the empirical cross-product between
the design matrix and the regression error.

\begin{lemma}\label{lem_score_bound}
Suppose that Assumption~2.1 and the additional smoothness
and sieve approximation conditions in Section~3.1 of the
main manuscript hold. For the regression equation ({3.7}), we have
\[
\left\|\frac{1}{n} \bm{Z}^\top \bm{E} \right\|_{\rF}
=\rO_{\mathbb{P}}\left(
\zeta_c \sqrt{\frac{\log n}{n}}
+
\zeta_c \sqrt{\log n}\, r_n
\right),
\]
where we recall ({3.13}) and used the short-hand notation that
\begin{equation}\label{eq_importantnotations}
r_n := (\log n)c^{-d} + (\log^3 n)n^{-1}.
\end{equation}
\end{lemma}

\begin{proof}
In terms of ({3.3}), we write
\[
\bm{E} = \bm{U} + \bm{O},
\]
where $\bm{U}$ is the matrix whose rows are the transposes
of the one-step-ahead linear prediction errors
$\bm{\epsilon}_i$, and $\bm{O}$ is the matrix whose rows
are the transposes of the corresponding approximation errors
$\bm{O}_i$ in (3.3), for $b+1\leq i\leq n$. We now write
\begin{equation}\label{eq_errordecomposition}
\frac{1}{n} \bm{Z}^\top \bm{E}
=
\frac{1}{n} \bm{Z}^\top \bm{U}
+
\frac{1}{n} \bm{Z}^\top \bm{O}.
\end{equation}

In what follows, we control the two terms on the right-hand side of \eqref{eq_errordecomposition}. For the first term, using ({3.6}), we have that
\begin{equation*}
\frac{1}{n} \bm{Z}^\top \bm{U}
=
\frac{1}{n} \sum_{i=b+1}^n \bm{Z}_i \bm{\epsilon}_i^\top.
\end{equation*}
To control this term, we first establish the physical dependence
decay of the linear prediction errors. Recall from (\ref{eq_allequation}) that
\[
\bm{\epsilon}_i
=
\xb_i-\sum_{j=1}^{i-1}\Ab_{ji}\xb_{i-j}.
\]
It follows from (2.2) and (\ref{eq_decayboundfinite}) that
$\sup_i\|\bm{\epsilon}_i\|_q<\infty$.
For a random variable or vector $\bm{\xi}_i$ measurable with respect
to $\mathcal F_i$, denote by $\bm{\xi}_i^{(i-h)}$ its coupled version
obtained by replacing $\varepsilon_{i-h}$ with an independent
copy, where $h\geq 0$. By the triangle inequality, (2.4), and
(\ref{eq_decayboundfinite}), we have
\begin{align*}
\|\bm{\epsilon}_i-\bm{\epsilon}_i^{(i-h)}\|_q
&\leq
\delta_q(h)
+\sum_{j=1}^{\min\{h,i-1\}}
\|\Ab_{ji}\|\delta_q(h-j)\\
&\leq
C\rho^h+C\sum_{j=1}^{h}\rho_2^j\rho^{h-j}
\leq C\rho_3^h,
\end{align*}
where $\max\{\rho,\rho_2\}<\rho_3<1$.
Thus, the linear prediction errors inherit the exponential
physical dependence decay of the original process.

For each $1\leq j\leq b$, define
\[
\bm{H}_{i,j}
=
\bigl\{\Phi(i/n)\otimes\xb_{i-j}\bigr\}
\bm{\epsilon}_i^\top.
\]
By the orthogonality property of the best linear predictor,
$\mathbb{E}\bm{H}_{i,j}=\bm{0}$.
For a random matrix $\bm{M}$, write
$\|\bm{M}\|_{2,\mathrm{F}}:=(\mathbb{E}\|\bm{M}\|_\mathrm{F}^2)^{1/2}$.
Since $q>4$, by H\"older's inequality, ({3.13}), and the
preceding dependence bound, we obtain
\begin{equation}\label{eq:product-dependence}
\begin{aligned}
&\|\bm{H}_{i,j}-\bm{H}_{i,j}^{(i-h)}\|_{2,F}\\
&\quad\leq
C\zeta_c\bigl(
\|\xb_{i-j}-\xb_{i-j}^{(i-h)}\|_4
\|\bm{\epsilon}_i\|_4
+
\|\xb_{i-j}^{(i-h)}\|_4
\|\bm{\epsilon}_i-\bm{\epsilon}_i^{(i-h)}\|_4
\bigr)\\
&\quad\leq
C\zeta_c\left\{
\mathbf{1}(h\geq j)\rho^{h-j}+\rho_3^h
\right\}.
\end{aligned}
\end{equation}
Here, the first term vanishes when $h<j$ because replacing
$\varepsilon_{i-h}$ does not affect $\xb_{i-j}$.
Importantly, the dependence bounds are summable uniformly
over the lag index $j$, since
\[
\sup_{1\leq j\leq b}
\sum_{h=0}^{\infty}
\left\{\mathbf{1}(h\geq j)\rho^{h-j}+\rho_3^h\right\}
\leq
\frac{1}{1-\rho}+\frac{1}{1-\rho_3}<\infty.
\]

We next introduce the martingale projection operator
\[
\mathcal P_k(\cdot)
=
\mathbb{E}(\cdot\mid\mathcal F_k)
-
\mathbb{E}(\cdot\mid\mathcal F_{k-1}).
\]
Since $\bm{H}_{i,j}$ is centered and causal, it admits the
following decomposition in $L^2$:
\[
\bm{H}_{i,j}
=
\sum_{h=0}^{\infty}\mathcal P_{i-h}\bm{H}_{i,j}.
\]
Moreover, by the coupling construction and Jensen's inequality,
\[
\|\mathcal P_{i-h}\bm{H}_{i,j}\|_{2,F}
\leq
\|\bm{H}_{i,j}-\bm{H}_{i,j}^{(i-h)}\|_{2,F}.
\]
Consequently, by Minkowski's inequality, the orthogonality
of martingale projections, and
\eqref{eq:product-dependence}, we obtain
\begin{align*}
\left\|\sum_{i=b+1}^{n}\bm{H}_{i,j}\right\|_{2,F}
&\leq
\sum_{h=0}^{\infty}
\left\|\sum_{i=b+1}^{n}
\mathcal P_{i-h}\bm{H}_{i,j}\right\|_{2,F}\\
&=
\sum_{h=0}^{\infty}
\left\{
\sum_{i=b+1}^{n}
\|\mathcal P_{i-h}\bm{H}_{i,j}\|_{2,F}^2
\right\}^{1/2}\\
&\leq
C\sqrt{n}\zeta_c
\sum_{h=0}^{\infty}
\left\{\mathbf{1}(h\geq j)\rho^{h-j}+\rho_3^h\right\}\\
&\leq C\sqrt{n}\zeta_c,
\end{align*}
uniformly over $1\leq j\leq b$.

For later use, we also note that, by ({3.5}), ({3.13}), and
Assumption~2.1,
\begin{equation}\label{eq:regressor-second-moment}
\mathbb{E}\|\bm{Z}_i\|_2^2
\leq
\zeta_c^2\sum_{j=1}^{b}\mathbb{E}\|\xb_{i-j}\|_2^2
=
\mathrm{O}(b\zeta_c^2)
=
\mathrm{O}(\zeta_c^2\log n).
\end{equation}
Finally, by the block structure of $\bm{Z}_i$ in ({3.5}),
\begin{align*}
\mathbb{E}\left\|
\frac{1}{n}\bm{Z}^{\top}\bm{U}
\right\|_F^2
&=
\frac{1}{n^2}
\sum_{j=1}^{b}
\left\|\sum_{i=b+1}^{n}\bm{H}_{i,j}\right\|_{2,F}^2\\
&\leq
\frac{Cb\zeta_c^2}{n}
=
O\left(\frac{\zeta_c^2\log n}{n}\right).
\end{align*}
Applying Markov's inequality yields
\begin{equation}\label{eq:linear-prediction-score}
\left\|\frac{1}{n}\bm{Z}^{\top}\bm{U}\right\|_F
=
\mathrm{O}_{\mathbb{P}}\left(
\zeta_c\sqrt{\frac{\log n}{n}}
\right).
\end{equation}

For the second term on the right-hand side of (\ref{eq_errordecomposition}), we write
\[
\frac{1}{n}\bm{Z}^{\top}\bm{O}
=
\frac{1}{n}\sum_{i=b+1}^{n}\bm{Z}_i\bm{O}_i^{\top}.
\]
Recall from (\ref{eq_allequation}) and ({3.3}) that the approximation error
$\bm{O}_i$ can be decomposed as
\begin{align*}
\bm{O}_i
&=
\sum_{j=1}^{b}
\left\{\Ab_{ji}-\Ab_j(i/n)\right\}\xb_{i-j}\\
&\quad+
\sum_{j=1}^{b}
\left\{\Ab_j(i/n)-\Ab_{j,c}(i/n)\right\}\xb_{i-j}
+
\sum_{j=b+1}^{i-1}\Ab_{ji}\xb_{i-j}.
\end{align*}
The three terms correspond to the local approximation error,
the sieve approximation error, and the lag truncation error,
respectively.

By Minkowski's inequality, (2.2), ({3.2}), (\ref{eq_decayboundfinite}), and (\ref{eq:coefficient-local-approximation}),
we obtain
\begin{align*}
\sup_{b+1\leq i\leq n}\|\bm{O}_i\|_2
&\leq
C\left\{
\frac{b\log^2 n}{n}
+bc^{-d}
+\sum_{j=b+1}^{\infty}\rho_2^j
\right\}\\
&=
\mathrm{O}\left(
\frac{\log^3 n}{n}
+(\log n)c^{-d}
+\rho_2^b
\right)\\
&=\mathrm{O}(r_n),
\end{align*}
where the last equality follows from the definition of $r_n$
in (\ref{eq_importantnotations}) and the choice $b=\lfloor C\log n\rfloor$
for a sufficiently large constant $C>0$.

Consequently, by the triangle inequality, the
Cauchy--Schwarz inequality, and (\ref{eq:regressor-second-moment}), we have
\begin{align*}
\mathbb{E}\left\|
\frac{1}{n}\bm{Z}^{\top}\bm{O}
\right\|_F
&\leq
\frac{1}{n}\sum_{i=b+1}^{n}
\mathbb{E}\left(
|\bm{Z}_i|_2|\bm{O}_i|_2
\right)\\
&\leq
\frac{1}{n}\sum_{i=b+1}^{n}
\left(\mathbb{E}|\bm{Z}_i|_2^2\right)^{1/2}
\left(\mathbb{E}|\bm{O}_i|_2^2\right)^{1/2}\\
&=
O\left(\zeta_c\sqrt{\log n}\,r_n\right).
\end{align*}
Applying Markov's inequality yields
\begin{equation}
\label{eq:approximation-error-bound}
\left\|
\frac{1}{n}\bm{Z}^{\top}\bm{O}
\right\|_F
=
O_{\mathbb{P}}\left(
\zeta_c\sqrt{\log n}\,r_n
\right).
\end{equation}
Combining (\ref{eq_errordecomposition}), (\ref{eq:linear-prediction-score}), and (\ref{eq:approximation-error-bound}) completes the proof.
\end{proof}

We next establish that the empirical Gram matrix is uniformly well
conditioned with high probability.
\begin{lemma}\label{lem_lowerbound}
Suppose Assumption 2.1 and the assumption of (3.14) hold. Recall $\bm{Z}$ from (3.6). We have that there exists some constant $\varsigma>0$ that with high probability, when $n$ is sufficiently large
\begin{equation*}
\lambda_{\min}(n^{-1} \bm{Z}^\top \bm{Z}) \geq \varsigma>0.
\end{equation*}
\end{lemma}
\begin{proof}
For {notational} simplicity, we denote
\[
G_n := \frac{1}{n}\bm{Z}^\top \bm{Z},
\
\Sigma_n := \mathbb{E} G_n.
\]
We first establish a lower bound for $\lambda_{\min}(\Sigma_n)$. Recall ({3.5}). For any deterministic vector $\ub \in \mathbb{R}^{rbc}$ with $\|\ub\|=1$, we write
\[
\ub^\top \Sigma_n \ub
=
\mathbb{E}\left[
\frac{1}{n}\sum_{i=b+1}^n (\ub^\top \bm{Z}_i)^2
\right].
\]
We decompose $\ub$ into $b$ blocks as in (\ref{eq_decomposevector}). We further suppose that for each block $1 \leq \ell \leq b$, we have
\begin{equation}\label{eq_basicdefinition}
\ub_\ell=\operatorname{vec}(\bm \Ub_\ell), \  \ \text{for some matrix} \ \
\Ub_\ell\in\mathbb R^{r\times c}.
\end{equation}
Then we can  write
\[
\ub_\ell^\top
\bigl(
\Phi(i/n)\otimes \xb_{i-\ell}
\bigr)
=
\xb_{i-\ell}^\top \Ub_\ell \Phi(i/n).
\]
Based on the above conventions, we can further  write
\[
\ub^\top \bm{Z}_i
=
\sum_{\ell=1}^b \ub_\ell^\top [\Phi(i/n)\otimes \xb_{i-\ell}] \equiv \bm{B}_i(\ub)^\top \bm{X}_{i},
\]
where we denote
\begin{equation}\label{eq_BIdefinition}
\bm{X}_i:=(\xb_{i-1}^\top,\ldots,\xb_{i-b}^\top)^\top, \ \  \bm B_i(\ub)
=
\bigl(
(\Ub_1 \Phi(i/n))^\top,
\ldots,
(\Ub_b \Phi(i/n))^\top
\bigr)^\top.
\end{equation}
Consequently, we can further write
\[
\mathbb{E}(\ub^\top \bm{Z}_i)^2
=
\bm{B}_i(\ub)^\top \Xi_i^{(b)} \bm{B}_i(\ub),
\quad
\Xi_i^{(b)} := \operatorname{Cov}(\bm{X}_i, \bm{X}_i).
\]
By (3) of Assumption 2.1, we have that when $n$ is sufficiently large,
\[
\bm{B}_i(\ub)^\top \Xi_i^{(b)} \bm{B}_i(\ub)
\geq \frac{\kappa}{2}\|\bm{B}_i(\ub)\|^2.
\]
Consequently, we have that
\[
\ub^\top \Sigma_n \ub
=
\frac{1}{n}\sum_{i=b+1}^n \bm{B}_i(\ub)^\top \Xi_i^{(b)} \bm{B}_i(\ub)
\geq \frac{\kappa}{2} \frac{1}{n}\sum_{i=b+1}^n \|\bm{B}_i(\ub)\|^2.
\]

Recall (\ref{eq_BIdefinition}). We have that
\begin{align}\label{eq_hahahahahahahahahaensk}
\frac1n\sum_{i=b+1}^n \|\bm{B}_i(\mathbf u)\|^2
& =
\sum_{\ell=1}^b
\frac1n\sum_{i=b+1}^n
\|\Ub_\ell \Phi(i/n)\|^2 \nonumber \\
& =\sum_{\ell=1}^b \operatorname{tr}\left[
\Ub_\ell^\top \Ub_\ell
\left\{
\frac1n\sum_{i=b+1}^n
\Phi(i/n)\Phi(i/n)^\top
\right\}
\right].
\end{align}

Let
\[
F_n:=\frac1n\sum_{i=1}^n \Phi(i/n)\Phi(i/n)^\top,
\ \ \text{where} \ \
\Phi(t):=(\phi_1(t),\ldots,\phi_c(t))^\top.
\]
For each $1\le k,k'\le c$, the $(k,k')$ entry of $F_n-I_c$ is
\[
(F_n-I_c)_{kk'}
=
\frac1n\sum_{i=1}^n \phi_k(i/n)\phi_{k'}(i/n)
-
\int_0^1 \phi_k(t)\phi_{k'}(t)\,\mathrm{d}t,
\]
where we used the orthonormality relation $\int_0^1 \phi_k(t)\phi_{k'}(t)\,\mathrm{d}t=\delta_{kk'}.$
Define $g_{kk'}(t):=\phi_k(t)\phi_{k'}(t)$. According to the Euler--Maclaurin formula for Riemann integration, we have
\[
|(F_n-I_c)_{kk'}|
=
\left|
\frac1n\sum_{i=1}^n g_{kk'}(i/n)-\int_0^1 g_{kk'}(t)\,dt
\right|=\mathrm{O}
\left( n^{-1}\|g_{kk'}'\|_\infty \right).
\]
Recall ({3.13}). We have that for $1 \leq k, k' \leq c,$
\[
\|g_{kk'}'\|_\infty
\le
\|\phi_k'\|_\infty\|\phi_{k'}\|_\infty
+
\|\phi_k\|_\infty\|\phi_{k'}'\|_\infty
\le 2 \xi_c \varsigma_c.
\]
This yields that
\[
\max_{1\le k,k'\le c}|(F_n-I_c)_{kk'}|=\mathrm{O}\left(\xi_c \varsigma_c n^{-1} \right).
\]
Therefore, according to Gershgorin Circle theorem, we have that
\[
\left\|
\frac1n\sum_{i=1}^n \Phi(i/n)\Phi(i/n)^\top-I_c
\right\|
=
\|F_n-I_c\|=\mathrm{O} \left(
c\max_{1\le k,k'\le c}|(F_n-I_c)_{kk'}| \right)
=\mathrm{O}\left( \frac{c\xi_c \varsigma_c}{n} \right).
\]
Moreover, since $b\asymp\log n$, by (3.13) and (3.14),
\[
\left\|
\frac{1}{n}\sum_{i=1}^{b}
\Phi(i/n)\Phi(i/n)^\top
\right\|
\leq \frac{b\zeta_c^2}{n}
\leq \frac{bc\xi_c^2}{n}
=\mathrm{o}(1).
\]
Combining the above bounds with (3.14) and applying the
triangle inequality, we obtain
\[
\left\|
\frac{1}{n}\sum_{i=b+1}^{n}
\Phi(i/n)\Phi(i/n)^\top-I_c
\right\|=\mathrm{o}(1).
\]
Consequently, for sufficiently large $n$, we have

\[
\operatorname{tr}\left[
\Ub_\ell^\top \Ub_\ell
\left\{
\frac1n\sum_{i=b+1}^n
\Phi(i/n)\Phi(i/n)^\top
\right\}
\right]
\geq \frac{1}{2}\operatorname{tr}(\Ub_\ell^\top \Ub_\ell)
\geq  \frac{1}{2}\|\Ub_\ell\|_F^2=\frac{1}{2}\|\mathbf u_\ell\|^2,
\]
where in the last step we used the definition in (\ref{eq_basicdefinition}). Since $\ub$ is a unit vector, together with (\ref{eq_hahahahahahahahahaensk}), we have that
\begin{equation*}
\frac1n\sum_{i=b+1}^n \|\bm{B}_i(\mathbf u)\|^2 \geq \frac{1}{2} \sum_{\ell=1}^b \|\mathbf u_\ell\|^2=\frac{1}{2}.
\end{equation*}
Combining all the above discussion, we conclude that when $n$ is sufficiently large
\begin{equation}\label{eq_sigmanlowerbound}
\lambda_{\min}(\Sigma_n) \geq \frac{\kappa}{4}>0.
\end{equation}

Then we control $\| G_n-\Sigma_n \|.$ Note that
\[
G_n - \Sigma_n
=
\frac{1}{n}\sum_{i=b+1}^n
\left( \bm{Z}_i \bm{Z}_i^\top - \mathbb{E} \bm{Z}_i \bm{Z}^\top_i\right).
\]
We now control the above matrix entry by entry. For any $1\le \ell,\ell'\le rbc$, we denote that
\begin{equation*}
F_i^{\ell\ell'}
:=
\bm{Z}_{i,\ell} \bm{Z}_{i,\ell'}
-
\mathbb E\bigl(\bm{Z}_{i,\ell}\bm{Z}_{i,\ell'}\bigr).
\end{equation*}
Then we can write
\begin{equation*}
(G_n-\Sigma_n)_{\ell\ell'}
=
\frac1n\sum_{i=b+1}^n F_i^{\ell\ell'}.
\end{equation*}
For each coordinate $\ell \in \{1,\ldots,rbc\}$, there exists a unique triple
$(j,k,p) \in \{1,\ldots,b\}\times \{1,\ldots,c\}\times \{1,\ldots,r\}$
such that $\ell=(j-1)rc+(k-1)r+p.$ With this indexing convention, the $\ell$-th coordinate of $\bm Z_i$ is $\bm Z_{i,\ell}
=\phi_k(i/n) \xb_{i-j,p}.$
Similarly, for $\ell'=(j'-1)rc+(k'-1)r+p'$, we have
$\bm Z_{i,\ell'}=\phi_{k'}(i/n) \xb_{i-j',p'}.$
Therefore, with the above preparation, we can write
\[
F_i^{\ell,\ell'}
=
\phi_k(i/n)\phi_{k'}(i/n)\,Y_i^{j,j',p,p'},
\]
where
\begin{equation}
Y_i \equiv Y_i^{j,j',p,p'}
:=
\xb_{i-j,p}\xb_{i-j',p'}
-
\mathbb{E}[\xb_{i-j,p}\xb_{i-j',p'}],
\label{eq_product_process}
\end{equation}

Since $\xb_i=\Gb(i/n,\mathcal F_i)$ as in (2.1), the process $\{Y_i\}$ also admits a physical
representation. Let $Y_{i,h}^*$ denote the coupled version obtained by replacing
$\varepsilon_{i-h}$ by its i.i.d. copy in the sense of Definition 2.1. Then
\[
Y_i-Y_{i,h}^*
=
(\xb_{i-j,p}-\xb_{i-j,p}^*)\xb_{i-j',p'}
+
\xb_{i-j,p}^*(\xb_{i-j',p'}-\xb_{i-j',p'}^*).
\]
Hence, by Hölder's inequality,
\begin{align*}
\|Y_i-Y_{i,h}^*\|_2
&\le
\|(\xb_{i-j,p}-\xb_{i-j,p}^*)\xb_{i-j',p'}\|_2
+
\|\xb_{i-j,p}^*(\xb_{i-j',p'}-\xb_{i-j',p'}^*)\|_2 \\
&\le
\|\xb_{i-j,p}-\xb_{i-j,p}^*\|_4\,\|\xb_{i-j',p'}\|_4
+
\|\xb_{i-j,p}^*\|_4\,\|\xb_{i-j',p'}-\xb_{i-j',p'}^*\|_4.
\end{align*}

By (1) of Assumption~2.1 and the definition of the physical
dependence measure in (2.3), the preceding inequality yields
\begin{align*}
\|Y_i-Y_{i,h}^{*}\|_2
&\leq C\{\delta_q(h-j)+\delta_q(h-j')\}\\
&\leq C\left\{
\mathbf{1}(h\geq j)\rho^{h-j}
+
\mathbf{1}(h\geq j')\rho^{h-j'}
\right\},
\end{align*}
where we recall the convention that $\delta_q(h)=0$ for
$h<0$. Although the dependence bound depends on the lag
indices $j$ and $j'$, it is summable uniformly over these
indices. Indeed,
\[
\sup_{1\leq j,j'\leq b}
\sum_{h=0}^{\infty}
\left\{
\mathbf{1}(h\geq j)\rho^{h-j}
+
\mathbf{1}(h\geq j')\rho^{h-j'}
\right\}
\leq \frac{2}{1-\rho}<\infty.
\]

We now apply the martingale projection argument used in
the proof of Lemma~\ref{lem_score_bound}. Recall that
\[
F_i^{\ell,\ell'}
=
\phi_k(i/n)\phi_{k'}(i/n)Y_i.
\]
By ({3.13}), the coupling construction, and Jensen's inequality,
we have
\begin{align*}
\|\mathcal P_{i-h}F_i^{\ell,\ell'}\|_2
&\leq
\xi_c^2\|Y_i-Y_{i,h}^{*}\|_2\\
&\leq C\xi_c^2\left\{
\mathbf{1}(h\geq j)\rho^{h-j}
+
\mathbf{1}(h\geq j')\rho^{h-j'}
\right\}.
\end{align*}
Since $F_i^{\ell,\ell'}$ is centered and causal, by
Minkowski's inequality and the orthogonality of martingale
projections, we obtain
\begin{align*}
\left\|\sum_{i=b+1}^{n}F_i^{\ell,\ell'}\right\|_2
&\leq
\sum_{h=0}^{\infty}
\left\|
\sum_{i=b+1}^{n}
\mathcal P_{i-h}F_i^{\ell,\ell'}
\right\|_2\\
&=
\sum_{h=0}^{\infty}
\left\{
\sum_{i=b+1}^{n}
\|\mathcal P_{i-h}F_i^{\ell,\ell'}\|_2^2
\right\}^{1/2}\\
&\leq C\sqrt{n}\xi_c^2,
\end{align*}
uniformly over $1\leq\ell,\ell'\leq rbc$.
Consequently,
\[
\operatorname{Var}\left(
\frac{1}{n}\sum_{i=b+1}^{n}F_i^{\ell,\ell'}
\right)
=
\frac{1}{n^2}
\left\|\sum_{i=b+1}^{n}F_i^{\ell,\ell'}\right\|_2^2
=
\mathrm{O}\left(\frac{\xi_c^4}{n}\right).
\]
Hence, by Chebyshev's inequality, we have
\[
(G_n-\Sigma_n)_{\ell\ell'}
=
\mathrm{O}_{\mathbb P}\!\left(\xi_c^2n^{-1/2},\right)
\]
uniformly over $1\le \ell,\ell'\le rbc$. Applying a union bound over all
$(rbc)^2$ entries yields
\begin{equation}
\max_{1\le \ell,\ell'\le rbc}
\left|
(G_n-\Sigma_n)_{\ell\ell'}
\right|
=
\mathrm{O}_{\mathbb P}
\left(
\xi_c^2\sqrt{\frac{r^2b^2c^2}{n}}
\right).
\label{eq_entrywise_bound_Gn}
\end{equation}
Therefore, since $r$ is finite and $b \asymp \log n,$ we have that
\begin{equation}
\|G_n-\Sigma_n\|
\le
rbc\,
\max_{1\le \ell,\ell'\le rbc}
\left|
(G_n-\Sigma_n)_{\ell\ell'}
\right|
=
\mathrm{O}_{\mathbb P}
\left(
\log^3 n c^2\xi_c^2 n^{-1/2}
\right).
\label{eq_operator_bound_Gn}
\end{equation}
Therefore, when $n$ is sufficiently large, under the assumption of (3.14), we have that
\begin{equation}\label{eq_steptwp}
\|G_n-\Sigma_n\|=\ro_{\mathbb P}(1).
\end{equation}

Finally, by Weyl's inequality,
\[
\lambda_{\min}(G_n)
\ge
\lambda_{\min}(\Sigma_n)
-
\|G_n-\Sigma_n\|.
\]
We can therefore conclude the proof using (\ref{eq_sigmanlowerbound}) and (\ref{eq_steptwp}).

\end{proof}

\subsection{Proof of the Main Result}

\begin{proof}[\bf Proof of Theorem 3.1]
Due to the similarity of the arguments, we focus on the OLS estimator and briefly discuss the ridge estimator. Recall (3.2). By the triangle inequality, we have
\[
\sup_{t\in[0,1]}\|\widehat{\Ab}_j(t)-\Ab_j(t)\|
\le
\sup_{t\in[0,1]}\|\widehat{\Ab}_j(t)-\Ab_{j,c}(t)\|
+
\sup_{t\in[0,1]}\|\Ab_{j,c}(t)-\Ab_j(t)\|.
\]
The second term on the right-hand side can be bounded using (3.2). It therefore suffices to control the first term. Recall (3.9) and (3.13).  By the Cauchy--Schwarz inequality, we have that
\begin{align}\label{eq_expansionaaa}
\|\widehat{\Ab}_j(t)-\Ab_{j,c}(t)\|
&\le
\left(\sum_{k=1}^c |\phi_k(t)|^2\right)^{1/2}
\left(\sum_{k=1}^c \|\widehat{\Cb}_{j,k}-\Cb_{j,k}\|^2\right)^{1/2} \nonumber \\
&\leq
\zeta_c\,\|\widehat{\bm B}-\bm B\|_{\mathrm{F}}.
\end{align}
Consequently, it suffices to control $\|\widehat{\bm B}-\bm B\|_{\mathrm{F}}.$ According to (3.7) and (3.9), we have that
\begin{equation}\label{eq_hereasdasdsadasdsadasd}
\widehat{\bm B}^{\top}-\bm B^\top
=
(\bm Z^\top \bm Z)^{-1}\bm Z^\top \bm E.
\end{equation}
This yields that
\[
\|\widehat{\bm B}-\bm B\|_{\mathrm{F}}
\le
\left\|
\left(\frac1n\bm Z^\top \bm Z\right)^{-1}
\right\|
\left\|
\frac1n\bm Z^\top \bm E
\right\|_{\mathrm{F}}.
\]
According to Lemma \ref{lem_lowerbound}, we find that with high probability,
\[
\left\|
\left(\frac1n\bm Z^\top \bm Z\right)^{-1}
\right\|=\mathrm{O}(1).
\]
Combining this with Lemma~\ref{lem_score_bound}, we obtain
\[
\|\widehat{\bm B}-\bm B\|_{\mathrm{F}}
=
\mathrm{O}_{\mathbb P}\!\left(
\zeta_c \sqrt{\frac{\log n}{n}}
+
\zeta_c \sqrt{\log n}\, r_n
\right),
\]
where $r_n$ is defined in (\ref{eq_importantnotations}). Therefore, we can obtain from (\ref{eq_expansionaaa}) that
\begin{equation*}
\|\widehat{\Ab}_j(t)-\Ab_{j,c}(t)\|=\mathrm{O}_{\mathbb{P}}\left(\zeta_c^2 \sqrt{\frac{\log n}{n}}
+
\zeta_c^2 \sqrt{\log n}\, r_n \right).
\end{equation*}
We can then complete the proof using (3.2).

\quad \quad Then we briefly outline the proof for the ridge estimator. As discussed above, the key step is to control $\|\widehat{\bm B}_{\mathrm{ridge}} - \bm B\|_{\mathrm{F}}$. Using (3.11), we have that
\begin{align*}
\widehat{\bm B}_{\mathrm{ridge}}^{\top}
&=
(\bm Z^\top \bm Z+\lambda_n I)^{-1}\bm Z^\top \bm Y\\
&=
(\bm Z^\top \bm Z+\lambda_n I)^{-1}\bm Z^\top(\bm Z\bm B^\top+\bm E)\\
&=
(\bm Z^\top \bm Z+\lambda_n I)^{-1}\bm Z^\top\bm Z\,\bm B^\top
+
(\bm Z^\top \bm Z+\lambda_n I)^{-1}\bm Z^\top \bm E.
\end{align*}
Together with the identity,
\[
(\bm Z^\top \bm Z+\lambda_n I)^{-1}\bm Z^\top\bm Z
=
I-\lambda_n(\bm Z^\top \bm Z+\lambda_n I)^{-1},
\]
similar to (\ref{eq_hereasdasdsadasdsadasd}), we obtain
\[
\widehat{\bm B}_{\mathrm{ridge}}^{\top}-\bm B^\top
=
-\lambda_n(\bm Z^\top \bm Z+\lambda_n I)^{-1}\bm B^\top
+
(\bm Z^\top \bm Z+\lambda_n I)^{-1}\bm Z^\top \bm E.
\]
Hence, by the triangle inequality,
\begin{align*}
\|\widehat{\bm B}_{\mathrm{ridge}}-\bm B\|_{\mathrm{F}}
&\le
\lambda_n\|(\bm Z^\top \bm Z+\lambda_n I)^{-1}\|\,\|\bm B\|_{\mathrm{F}}
+
\|(\bm Z^\top \bm Z+\lambda_n I)^{-1}\|\,\|\bm Z^\top \bm E\|_{\mathrm{F}}.
\end{align*}
The remainder of the proof follows the same arguments as for the OLS estimator, except that we need to control the first term. Using Lemma \ref{lem_lowerbound}, we obtain
\[
\lambda_n \|(\bm Z^\top \bm Z + \lambda_n I)^{-1}\| \, \|\bm B\|_{\mathrm{F}}
= \mathrm{O}_{\mathbb{P}}\!\left( \frac{\lambda_n}{n} \|\bm B\|_{\mathrm{F}} \right).
\]
This completes the proof.
\end{proof}

\par\medskip
\pdfbookmark[0]{References}{combined-references}
\begingroup
\small
\spacingset{1.1}
\setlength{\bibsep}{2pt}
\bibliography{ref-ts}
\endgroup

\end{document}